%% file: manuscript.tex
\documentclass[pdflatex,sn-basic]{sn-jnl}
\gdef\orcidlogo{\includegraphics[height=1.8ex]{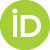}}
\usepackage{graphicx}
\usepackage{multirow}
\usepackage{amsmath,amssymb,amsfonts}
\usepackage{amsthm}
\usepackage[title]{appendix}
\usepackage{xcolor}
\usepackage{textcomp}
\usepackage{manyfoot}
\usepackage{booktabs}
\usepackage{algorithm}
\usepackage{algorithmicx}
\usepackage{algpseudocode}
\usepackage{listings}
\usepackage{tikz}
\usepackage[caption=false]{subfig}
\usepackage{verbatim}
\usepackage{colortbl}

\graphicspath{{./}{./images/}{./supplement_figures/}}

\newtheoremstyle{kadthm}%
{\topsep}{\topsep}
{\normalsize\itshape}
{}
{\normalsize\bfseries}
{.}{.5em}{}
\theoremstyle{kadthm}
\newtheorem{theorem}{Theorem}
\newtheorem{proposition}[theorem]{Proposition}

\theoremstyle{thmstyletwo}

\theoremstyle{thmstylethree}

\usepackage{longtable}
\usepackage{pdflscape}
\newcommand{\KAD}{\texttt{KAD}}
\newcommand{\DL}{\mathcal{D}_L}
\usepackage{bookmark}
\begin{document}
	
	\title[A Convolutional Framework for Resistant Time Series Distances]{A Convolutional Framework for Outlier-Resistant Time Series Distance Measures}
	
	\author*[1,2,3]{\fnm{Andr\'e M.} \sur{Brito} \orcid{0009-0006-1345-816X}}\email{anm.brito@campus.fct.unl.pt}
	\author[4]{\fnm{Nathan} \sur{Kirk} \orcid{0000-0002-7989-809X}} 
	\author[1,2]{\fnm{Paula} \sur{Patr\'icio} \orcid{0000-0001-6766-4336}}
	\author[1,2,5]{\fnm{Regina} \sur{Bispo} \orcid{0000-0002-6723-2557}}
	
	\affil*[1]{\orgdiv{Department of Mathematics}, \orgname{NOVA School of Science and Technology (NOVA FCT)}, \orgaddress{\city{Lisbon}, \country{Portugal}}}
	
	\affil[2]{\orgdiv{Center for Mathematics and Applications (NOVA Math)}, \orgname{NOVA School of Science and Technology (NOVA FCT)}, \orgaddress{\city{Lisbon}, \country{Portugal}}}
	
	\affil[3]{\orgdiv{Department of Epidemiology}, \orgname{National Institute of Health Dr. Ricardo Jorge}, \orgaddress{\city{Lisbon}, \country{Portugal}}}
	
	\affil[4]{\orgdiv{School of Mathematics and Statistics}, \orgname{University of St. Andrews}, \orgaddress{\city{St. Andrews}, \country{UK}}}
	
	\affil[5]{\orgdiv{Centre for Research into Ecological and Environmental Modelling (CREEM)}, \orgname{University of St. Andrews}, \orgaddress{\city{St. Andrews}, \country{UK}}}
	
	\abstract{Transient outliers, such as sensor faults or transmission errors, can distort the distance between two time series out of proportion to their duration. Lock-step measures such as the Euclidean distance magnify every such discrepancy, while elastic measures such as Dynamic Time Warping (DTW) may absorb it by aligning unrelated segments. We propose the Convolutional Proximity Framework (CPF), which slides a lag-dependent kernel along the main diagonal of the cross-comparison matrix between two series, scoring each time index by the agreement of its temporal neighbourhood rather than by a single pointwise comparison or alignment. We state when measures built on CPF are valid, symmetric dissimilarities, show that they are computable in time linear in the series length, and handle missing data without imputation. We instantiate CPF as the Kernel Attraction Distance (KAD), which recovers the Euclidean and Manhattan distances as its zero-window case, and prove that it attenuates an isolated spike by a factor of order of the window size. On all 128 UCR datasets, against eight measures and two smoothing baselines, the absolute-base KAD was more resistant than every lock-step and elastic measure: its distance grew with a single outlier at a third of the Manhattan distance's rate, and its nearest-neighbour classification accuracy did not fall with up to 20\% of each test series contaminated, whereas DTW lost 39\%. Threshold-based measures were more resistant at the distance level, smoothing with a moving median resisted isolated outliers but not in classification, and KAD's clean accuracy stayed below that of elastic measures.}
	
	
	\maketitle
	\noindent{\small\itshape Preprint. Under review at \emph{Data Mining and Knowledge Discovery}. The Supplementary Material is appended after the references.}\par\medskip
	
	\section{Introduction}\label{sec:introduction}
	
	Quantifying the distance between two time series is a foundational operation in temporal data analysis, underpinning many common data analysis objectives such as, e.g., clustering, classification, indexing, and anomaly detection. Because time series are ordered observations indexed in time, a distance measure must account not only for differences in magnitude but also for temporal alignment and structural dynamics. Among the disturbances that may complicate this measurement, \emph{transient outliers} are particularly damaging as they perturb a distance out of proportion to their duration. We take an outlier in the classical sense of Hawkins \citeyearpar{Hawkins1980}, as adopted for time series by \citet{Blazquez2021}: \emph{an observation which deviates so much from other observations as to arouse suspicion that it was generated by a different mechanism}. A transient outlier, in this taxonomy, is typically a \emph{point outlier}, a single anomalous instant produced by a sensor fault, a transmission error, or a rare exogenous shock, though a short run of a few such instants constitutes a \emph{subsequence outlier} instead. Both are brief relative to the series and distinct from a sustained departure spanning a large fraction of it.
	
	In this work, we distinguish \emph{resistance}, an insensitivity to a small number of arbitrarily large, localized gross errors \citep{Mosteller1977}, from the broader notion of distributional \emph{robustness}, insensitivity to diffuse departures from an assumed model \citep{Hoaglin1983, Huber2009, Hampel1986}. A transient outlier as defined earlier is a localized gross error, so it calls for resistance, i.e., a brief anomalous excursion should register as a minor local effect, rather than dominate the comparison, without masking genuine structural divergence. This localized reading is itself a choice of context: \citet{Blazquez2021} distinguish a \emph{global} outlier, judged against the entire series, from a \emph{local} one, judged only against a surrounding window. Resistance, in the sense used here, is precisely the requirement for a distance measure to treat a transient outlier as a local phenomenon rather than let it dominate a comparison made at the scale of the whole series. We use \emph{resistance} in this localized sense throughout and reserve \emph{robustness} for diffuse disturbances such as sustained noise.
	
	Time series distance measures are usually organised by what they compare. \citet{Esling2012} group them into four families: \emph{shape-based} measures compare raw values directly, \emph{edit-based} measures count the operations needed to transform one series into another, \emph{feature-based} measures compare extracted descriptors such as Fourier or wavelet coefficients, and \emph{structure-based} measures compare fitted models or compressed representations. Shape-based measures split further into \emph{lock-step} comparisons, which align the $i$-th observation of each series, and \emph{elastic} comparisons, which permit one-to-many correspondences through an explicit warping path \citep{Keogh2003} with Dynamic Time Warping (\texttt{DTW}) and Move-Split-Merge (\texttt{MSM}) being the paradigmatic instances of the latter. The \textsf{TSdist} package \citep{Mori2016} adopts the same four-family scheme. A more recent survey refines this scheme into seven families, folding edit-based measures into elastic and introducing \emph{sliding}, \emph{kernel}, and \emph{embedding} families alongside the carried-over lock-step, elastic, feature-based, and model-based ones \citep{Paparrizos2024}.
	
	The measures compared in this paper span these families. The lock-step Euclidean Distance (\texttt{ED}) and Manhattan distance sum the squared and the absolute pointwise differences, so a deviation enters the first quadratically and the second linearly. \texttt{DTW} minimises the cumulative cost over monotone alignments that may match one point to several \citep{Keogh2003}, and constrained Dynamic Time Warping (\texttt{cDTW}) restricts the alignment to a Sakoe--Chiba band around the diagonal \citep{Sakoe1978}. The edit-based measures transform one series into the other through costed operations: Edit distance with Real Penalty (\texttt{ERP}) charges gaps against a reference value $g$ \citep{ChenNg2004} and \texttt{MSM} charges a cost $c$ to split or merge values \citep{Stefan2013}. The threshold-based Longest Common SubSequence (\texttt{LCSS}) and Edit Distance on Real sequences (\texttt{EDR}) only ask whether two values lie within a tolerance $\tau$, counting matched pairs or edit operations \citep{Vlachos2002, Chen2005}. A single anomalous observation therefore enters these distances in full and quadratically (\texttt{ED}), in full and linearly (Manhattan, \texttt{ERP}, \texttt{MSM}), possibly more than once (\texttt{DTW}), or as a single mismatch whatever its size (\texttt{LCSS}, \texttt{EDR}). We also compare two smoothing baselines, the Euclidean distance after a moving median or a moving mean, to test whether resistance needs more than smoothing the series before a lock-step comparison.
	
	None of these families is organised around resistance to transient outliers, since each targets a different invariance, such as warping, scale or global structure. Lock-step measures magnify every transient discrepancy, while elastic measures may absorb it by stretching a single point to match an entire subsequence, the \emph{singularity problem} \citep{Keogh2001, Ratanamahatana2004}, which forces correspondences between unrelated regions of the two series \citep{Paparrizos2020}.
	
	To address this gap, we propose the \emph{Convolutional Proximity Framework} (CPF), a framework for time series proximity measures based on the \emph{local agreement} between series. Rather than relying on strict pointwise comparison or a single global alignment, the framework evaluates agreement within temporal neighbourhoods: pairwise distances between nearby observations are computed and aggregated through a lag-dependent weighting kernel, so that two series are judged close around a given time if enough nearby pairs are close, even under mild misalignment or some transient deviation. Structurally, this construction is a form of \emph{constrained convolution}. A kernel-weighted mask slides along the main diagonal of the cross-distance surface between the two series, aggregating nearby comparisons while down-weighting temporally distant ones. This mirrors how a convolutional layer in a Convolutional Neural Network aggregates local structure through a sliding weighted kernel \citep{lecun1998gradient}.
	
	According to the taxonomy defined by \citet{Esling2012}, CPF occupies a position within the shape-based family, native to neither of its two canonical subtypes. Similarly to elastic measures, it tolerates local misalignment by considering more than the single reference pair $(x_t,y_t)$, yet unlike them it commits to no explicit alignment path, aggregating the neighbourhood through a fixed kernel-weighted sum. In the finer-grained scheme of \citet{Paparrizos2024} it sits as a hybrid of the \emph{kernel} and \emph{sliding-window} families, which is the more precise home for the proposed construction.
	
	By considering a neighbourhood rather than a single index or a single optimal path, CPF damps the influence of isolated outliers without the excessive flexibility of unconstrained warping. Two features of the construction are jointly responsible: the neighbourhood is aggregated rather than reduced to a single reference pair, and it is \emph{averaged} rather than searched for a best local match, so a lone spike is diluted across the window rather than passing through undamped or being explained away by a coincidental alignment.
	
	The paper makes three contributions, presented in this order:
	\begin{itemize}
		\item the Convolutional Proximity Framework (Section~\ref{sec:framework}), a general construction whose building blocks, the misalignment mapping, kernel, aggregation operator and dampening function, are free design choices, together with the conditions under which the resulting measure is a valid, symmetric dissimilarity (Section~\ref{sec:properties}), computable in time linear in the series length (Section~\ref{sec:complexity}), with boundaries and missing observations handled without padding or imputation;
		\item the Kernel Attraction Distance (Section~\ref{sec:method}), an instance of the framework that generalises the Euclidean and Manhattan distances, with a closed-form guarantee that it attenuates an isolated outlier by a factor of order of the window size;
		\item an evaluation on all $128$ datasets of the UCR archive against eight lock-step, elastic and threshold-based measures and two smoothing baselines (Section~\ref{sec:resistance}), in three controlled outlier scenarios and in 1-NN classification under four types of contamination, that locates \texttt{KAD} among the existing measures.
	\end{itemize}
	Sections~\ref{sec:discussion} and~\ref{sec:conclusions} discuss the results and conclude, and Appendix~\ref{app:propb} proves Proposition~\ref{prop:resistance}(b).
	
	\section{The Convolutional Proximity Framework (CPF)}\label{sec:framework}
	Let $\mathbf{x} = \{x_1, \dots, x_n\}$ and $\mathbf{y} = \{y_1, \dots, y_n\}$ be two real-valued time series of equal length $n$, observed at the same sampling frequency. The starting point of the proposed framework is a pairwise cross-\textit{comparison} matrix
	\begin{equation}
		D = \left[d_{kq}\right]_{k,q=1,\dots,n},
	\end{equation}
	where each entry $d_{kq}$ quantifies the relationship between observation $x_k\!$ from the first series and observation $y_q$ from the second. The specific form of $d_{kq}$ depends on the type of measure being constructed. For dissimilarity measures, $d_{kq}$ is a non-negative, non-decreasing function of $|x_k - y_q|$, so that larger values indicate greater local divergence. Throughout this paper the base is one of the two $L_p$ powers $d_{kq} = |x_k - y_q|^p$ with $p \in \{1, 2\}$. The main diagonal of $D$ (i.e., $k = q$) corresponds to strict temporal alignment and recovers the classical pointwise comparison between the series. The off-diagonal elements ($k \neq q$) represent comparisons across different time indices and therefore encode lagged comparisons between the series.
	
	\subsection{Lag-Dependent Weighting Kernel}\label{sec:kernel}
	
	The cross-comparison matrix $D$ contains information about all pairwise relationships between the two series, but not all of these relationships are equally relevant for quantifying local temporal proximity, and how relevant depends on the application. In many settings, comparisons between observations that are far apart in time carry little information about the local agreement around a given time index and should contribute less to the proximity measure, while in others a moderate lag is entirely tolerable and such comparisons should contribute just as much as a perfectly aligned pair. To formalize this intuition, we introduce a lag-dependent weighting kernel that assigns non-negative weights to pairs of time indices based on their temporal distance from a reference point, general enough to express either behaviour.
	
	Let $L \in \mathbb{N}_0$ be a fixed temporal window parameter. We define a \textit{misalignment mapping}
	\begin{equation}
		\phi: \mathcal{D}_L \subseteq \{-L, \dots, 0 ,\dots, L\}^2 \to \mathbb{R},
	\end{equation}
	where $\mathcal{D}_L$ denotes the domain of admissible index pairs. $\phi(i,j)$ quantifies the temporal misalignment of the pair $(x_{t+i}, y_{t+j})$ relative to the reference pair $(x_t, y_t)$.
	
	Given $\phi$, we define a \textit{lag-dependent kernel function}
	\begin{equation}
		\kappa_L: \mathbb{R} \to \mathbb{R}_{\geq 0},
	\end{equation}
	which assigns a non-negative weight to each value of the misalignment $\phi(i,j)$. The kernel function $\kappa_L\!$ is assumed to be non-increasing, so that pairs with larger misalignment receive smaller weights. The corresponding \textit{kernel matrix} $K_L \in \mathbb{R}^{(2L+1) \times (2L+1)}$ is then defined entry-wise as
	\begin{equation}\label{eq:kernel}
		[K_L]_{ij} =
		\begin{cases}
			\kappa_L\bigl(\phi(i,j)\bigr), & \text{if } (i,j) \in \mathcal{D}_L, \\
			0, & \text{otherwise},
		\end{cases}
	\end{equation}
	for $i,j \in \{-L, \dots, L\}$. Entries outside $\mathcal{D}_L$ are assigned zero weight and therefore excluded from the aggregation. The matrix $K_L$ thus translates, in a single structure, both the shape of the admissible neighbourhood and the relative importance of each pair within it.
	
	The choice of $\phi$ and $\kappa_L$ together determine the weighting structure of the kernel, and different combinations give rise to kernels with meaningfully different properties. The mapping $\phi$ encodes structural assumptions about the lag relationship between the two series, for instance, whether past and future lags are treated symmetrically, or whether one series is expected to lead the other. The kernel function $\kappa_L$ then determines how steeply the weights decay as misalignment increases. This distinction between \emph{causal} and \emph{non-causal} kernels is worth making explicit: should $\phi(i,j)$ depend on both past and future indices, $K_L$ will be a \emph{non-causal kernel}, while if $\mathcal{D}_L$ is restricted to past and present indices only $K_L$ is a \emph{causal kernel}, ensuring that no future information enters the proximity measure.
	
	\vspace{5pt}
	Table~\ref{tab:phi_mappings} lists representative misalignment mappings, and Table~\ref{tab:kernels} lists the kernel functions used throughout this paper. The proposed measure adopts the symmetric cumulative mapping $\phi(i,j) = |i|+|j|$ with diamond-shaped support $\mathcal{D}_L = \{(i,j): |i|+|j| \leq L\}$, restricting attention to pairs whose cumulative lag does not exceed $L$, as illustrated in Figure~\ref{fig:kernel_matrix_diamond} for the Gaussian kernel. A further restriction of this same symmetric mapping gives the \emph{cross-shaped} support with $\mathcal{D}_L = \{(i,j) : i=0 \text{ or } j=0\}$, shown in Figure~\ref{fig:kernel_matrix_cross}: only pairs in which a single series is lagged while the other is held fixed at the reference index are admitted, excluding the diamond's interior where both series are lagged simultaneously. 
	
	\begin{table}[ht]
		\centering
		\caption{Representative misalignment mappings $\phi$.\label{tab:phi_mappings}}
		\begin{tabular*}{\linewidth}{@{\extracolsep\fill}llll@{\extracolsep\fill}}
			\toprule
			Name & $\phi(i,j)$ & $\mathcal{D}_L$ & Role \\
			\midrule
			Symmetric & $|i|+|j|$ & $|i|+|j| \leq L$ & Equal weight, past/future \\
			Weighted & $a|i|+b|j|$ & $|i|+|j| \leq L$  & Asymmetric response \\
			Cross & $|i|+|j|$ & $i=0 \text{ or } j=0$ & Axis-restricted, single-series lag only \\
			Retrospective & $-i-j$ & $i,j \leq 0$ & Past observations only \\
			Prospective & $i+j$ & $i,j \geq 0$ & Future observations only \\
			Unilateral & $-i$ & $i \leq 0,\ j=0$ & Only $\mathbf{x}$'s past, $\mathbf{y}$ anchored \\
			\bottomrule
		\end{tabular*}
	\end{table}
	
	\begin{table}[ht]
		\centering
		\caption{Kernel weight functions used throughout, where $\ell = \phi(i,j)$. The Gaussian bandwidth is $\sigma = L/2$, so that the weight at the edge of the window ($\ell = L$) is $e^{-2} \approx 0.14$.\label{tab:kernels}}
		\begin{tabular*}{\linewidth}{@{\extracolsep\fill}lll@{\extracolsep\fill}}
			\toprule
			Kernel & $\kappa_L(\ell)$ & Effect \\
			\midrule
			Equal & $1$ & Uniform weight \\
			Linear & $1 - \ell/(L+1)$ & Proportional down-weighting \\
			Gaussian & $\exp(-\ell^2/2\sigma^2)$ & Rapid decay \\
			\bottomrule
		\end{tabular*}
	\end{table}
	
	\begin{figure}[!ht]
		\centering
		\subfloat[Diamond support $\mathcal{D}_L = \{(i,j) : |i|+|j| \leq L\}$: both series may be lagged simultaneously.]{%
			\begin{tikzpicture}[scale=0.6]
				\def\M{3}
				\def\sigmaSq{4}
				\def\L{3}
				\def\Threshold{0.01}
				
				\foreach \p in {-\M,...,\M}{
					\foreach \q in {-\M,...,\M}{
						\pgfmathparse{(abs(\p) + abs(\q)) <= \L ? exp(-((abs(\p) + abs(\q))^2)/(2*\sigmaSq)) : 0}
						\let\weight\pgfmathresult
						\ifdim \weight pt > \Threshold pt
						\pgfmathsetmacro{\grayPercentage}{\weight * 100}
						\fill[black!\grayPercentage, opacity=1.0] (\p,\q) rectangle ++(1,1);
						\pgfmathsetmacro{\textColor}{
							\grayPercentage > 50 ? "white" : "black!80"
						}
						\node[font=\tiny\sffamily, text=\textColor] at (\p+0.5, \q+0.5) {
							\pgfmathprintnumber[fixed,precision=2,fixed zerofill]{\weight}
						};
						\fi
					}
				}
				\draw[step=1cm, black!20, very thin] (-\M,-\M) grid (\M+1,\M+1);
				\draw[thick] (-\M,-\M) rectangle (\M+1,\M+1);
				\foreach \i [count=\c from 0] in {\M,...,-\M}{
					\node[left, font=\scriptsize] at (-\M, -\M + \c + 0.5) {\i};
				}
				\foreach \idx in {-\M,...,\M}{
					\node[below, font=\scriptsize] at (\idx+0.5, \M+1.75) {\idx};
				}
			\end{tikzpicture}
			\label{fig:kernel_matrix_diamond}
		}
		\hfill
		\subfloat[Cross support $\mathcal{D}_L = \{(i,j) : i=0 \text{ or } j=0\}$: only one series is ever lagged at a time.]{%
			\begin{tikzpicture}[scale=0.6]
				\def\M{3}
				\def\sigmaSq{4}
				\def\L{3}
				\def\Threshold{0.01}
				
				\foreach \p in {-\M,...,\M}{
					\foreach \q in {-\M,...,\M}{
						\pgfmathparse{(\p == 0 || \q == 0) ? 1 : 0}
						\let\weight\pgfmathresult
						\ifdim \weight pt > \Threshold pt
						\pgfmathsetmacro{\grayPercentage}{\weight * 100}
						\fill[black!\grayPercentage, opacity=1.0] (\p,\q) rectangle ++(1,1);
						\pgfmathsetmacro{\textColor}{
							\grayPercentage > 50 ? "white" : "black!80"
						}
						\node[font=\tiny\sffamily, text=\textColor] at (\p+0.5, \q+0.5) {
							\pgfmathprintnumber[fixed,precision=2,fixed zerofill]{\weight}
						};
						\fi
					}
				}
				\draw[step=1cm, black!20, very thin] (-\M,-\M) grid (\M+1,\M+1);
				\draw[thick] (-\M,-\M) rectangle (\M+1,\M+1);
				\foreach \i [count=\c from 0] in {\M,...,-\M}{
					\node[left, font=\scriptsize] at (-\M, -\M + \c + 0.5) {\i};
				}
				\foreach \idx in {-\M,...,\M}{
					\node[below, font=\scriptsize] at (\idx+0.5, \M+1.75) {\idx};
				}
			\end{tikzpicture}
			\label{fig:kernel_matrix_cross}
		}
		\caption{Illustration of the kernel matrix $K_L$ for $L=3$, for two choices of support $\mathcal{D}_L$. Cells outside the support receive zero weight and are left blank. Panel (a) is the diamond-shaped support, shown here under a Gaussian kernel $\kappa_L$ with symmetric cumulative misalignment $\phi(i,j) = |i|+|j|$. The numbers inside the cells are the weights resulting from the defined kernel and cumulative misalignment, representing the relative contribution of each location. Panel (b) is the axis-restricted cross support shown under an equal (box) kernel, so every admissible cell along the row and column receives the same weight. In this case, the weights are equal for each position within the support.}
		\label{fig:kernel_matrix_cumulative}
	\end{figure}
	
	An important practical consideration arises at the boundaries of the time series. When the reference index $t$ is close to either end of the observed domain $\{1, \dots, n\}$, parts of the kernel support extend beyond the available data. In such cases, the kernel is implicitly truncated, with entries corresponding to out-of-bounds indices being excluded from the aggregation.

	\subsection{Diagonal Convolution and Local Aggregation}\label{sec:conv}
	
	Having defined the cross-comparison matrix $D$ and the kernel matrix $K_L$, we now describe how these two objects are combined to produce a proximity measure. The key idea is to slide the kernel along the main diagonal of $D$, aggregating local pairwise comparisons within a temporally localized window at each time index. This operation is analogous to a one-dimensional convolution, but rather than translating freely across the full matrix, the kernel is constrained to move exclusively along the diagonal trajectory, enforcing a structured and temporally aligned form of aggregation. Next we formally define the concept of \textit{local submatrix} of $D$ and the subsequent \textit{kernel-weighted aggregation}.
	
	\vspace{5pt}
	\noindent\textbf{Local submatrix.} For each time index $t \in \{1, \dots, n\}$, we extract a local submatrix $D^{(t)}$ of $D$ centred at the main diagonal entry $(t, t)$, defined entry-wise as
	\begin{equation}
		\left[D^{(t)}\right]_{ij} = d_{t+i,\, t+j}, \quad i,j \in \{-L, \dots, L\},
	\end{equation}
	where $i$ and $j$ are offsets relative to the reference index $t$. The entry $[D^{(t)}]_{ij}$ therefore captures the comparison between $x_{t+i}$ and $y_{t+j}$. An entry $[D^{(t)}]_{ij}$ is \emph{admissible} only if both shifted indices $t+i$ and $t+j$ lie within the set $\{1,\dots,n\}$ and the corresponding observations are non-missing. Inadmissible entries are omitted, which near the boundaries narrows $\mathcal{D}_L$ to its intersection with the valid domain, and elsewhere handles missing data without imputation. Correspondingly, the \emph{effective kernel} at time $t$ is given by 
	\begin{equation}\label{eq:kernel_t}
		\left[K_L^{(t)}\right]_{ij} = 	\begin{cases} 		[K_L]_{ij}, & \text{if } [D^{(t)}]_{ij} \text{ is admissible}, \\ 		0, & \text{otherwise}, 	\end{cases} 
	\end{equation} so that $K_L^{(t)} = K_L$ away from the boundaries and in the absence of missing data.
	
	\vspace{5pt}
	\noindent\textbf{Kernel-Weighted Aggregation.} Once the local submatrix $D^{(t)}$ has been extracted, the next step is to aggregate its entries into a scalar summary $d^{(t)}$ that captures the degree of local agreement (or disagreement) between the two series at time $t$. This aggregation is performed through an operator $\mathcal{A}$ that acts simultaneously on the effective kernel $K_L^{(t)}$ and on the local submatrix $D^{(t)}$, i.e.,
	\begin{equation}\label{eq:conv}
		d^{(t)} = \mathcal{A}\!\left(K_L^{(t)},\, D^{(t)}\right).
	\end{equation}
	The case considered here is the \emph{weighted sum}, defined as the inner product between $K_L^{(t)}$ and $D^{(t)}$,
	\begin{equation}
		\mathcal{A}_{\Sigma}\!\left(K_L^{(t)}, D^{(t)}\right) = \langle K_L^{(t)},\, D^{(t)} \rangle = \sum_{(i,j)\, \in\, \mathcal{D}_L} \left[K_L^{(t)}\right]_{ij} \left[D^{(t)}\right]_{ij},
	\end{equation}
	where the sum is restricted to the valid domain. This operator accumulates all kernel-weighted pairwise comparisons within the window, giving a summary that is sensitive to the aggregate level of agreement or divergence across the full neighbourhood.
	
	\vspace{5pt}
	Sliding $K_L$ along the main diagonal of $D$ and applying $\mathcal{A}$ at each position is a form of \emph{constrained convolution}. Like a standard convolutional filter, $K_L$ is translated across the domain and combined with the underlying surface via a weighted aggregation at each position. Unlike a standard two-dimensional convolution, the kernel is restricted to a one-dimensional trajectory along the main diagonal rather than translating freely across the full matrix, which enforces a temporally-aligned form of aggregation. As in a \emph{valid} (non-padded) convolutional layer, positions near the boundary whose support would extend past the domain are not zero-padded or otherwise substituted, they are simply excluded from the aggregation, narrowing the effective kernel to its intersection with the available data \citep{Goodfellow2016, dumoulin2018}. The operator $\mathcal{A}$ itself is not fixed by the framework but is a design choice that reflects the analytical purpose of the measure.
	
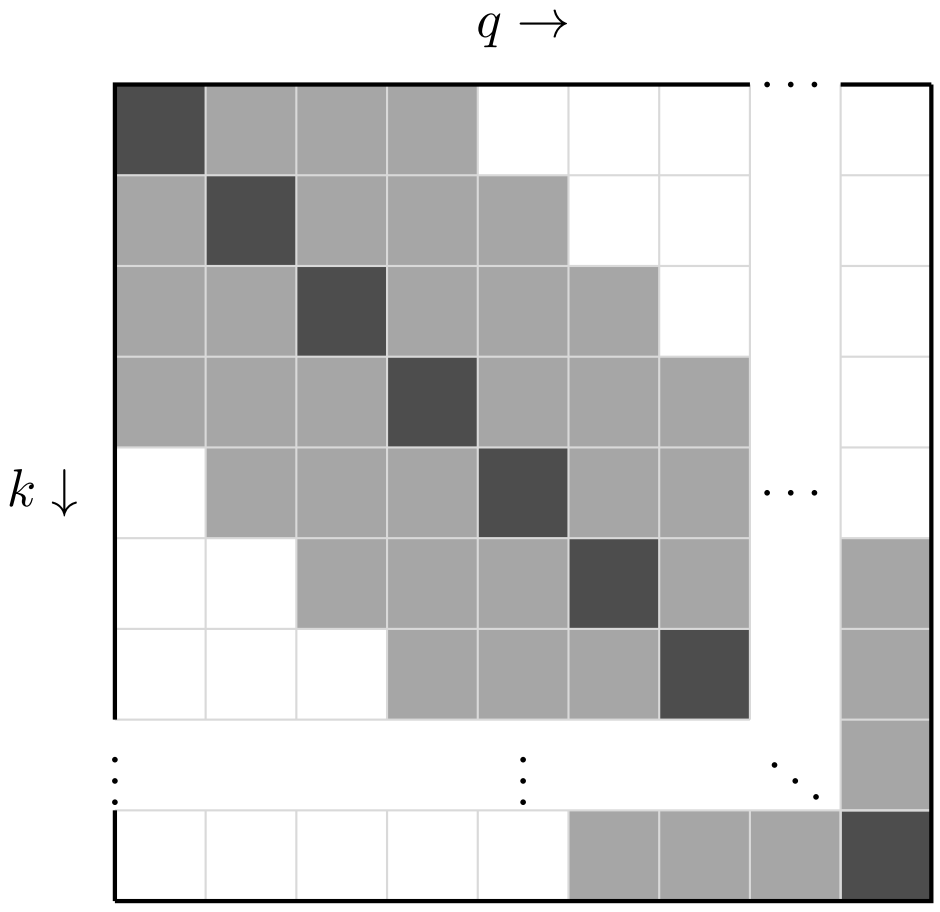
\begin{figure}[!ht]
		\centering
		\begin{tikzpicture}[scale=0.6]
			\def\N{7}
			\def\L{3}
			
			\foreach \p in {0,...,\numexpr\N-1\relax} {
				\foreach \q in {0,...,\numexpr\N-1\relax} {
					\pgfmathsetmacro{\lag}{abs(\p-\q)}
					\pgfmathsetmacro{\fillcolor}{
						\lag == 0 ? "black!70" : (\lag <= \L ? "black!35" : "black!0")
					}
					\fill[\fillcolor] (\q,-\p) rectangle ++(1,-1);
				}
			}
			\foreach \x in {0,...,\N} {
				\draw[gray!30, thin] (\x, 0) -- (\x, -\N);
			}
			\foreach \y in {0,...,\N} {
				\draw[gray!30, thin] (0, -\y) -- (\N, -\y);
			}
			\draw[thick] (0,-\N) -- (0,0) -- (\N,0);
			\node at (\N+0.5, -\N/2-1) {$\dots$};
			\node at (\N/2+1, -\N-0.5) {$\vdots$};
			\node at (\N+0.5, -\N-0.5) {$\ddots$};
			\node at (\N+0.5, 0) {$\dots$};
			\node at (0, -\N-0.5) {$\vdots$};
			\foreach \x in {\numexpr\N-\L+1\relax,...,\numexpr\N+1\relax} {
				\fill[black!35] (\x,-\N-1) rectangle ++(1,-1);
			}
			\foreach \x in {\numexpr\N-\L+1\relax,...,\numexpr\N+1\relax} {
				\fill[black!35] (\N+1,-\x) rectangle ++(1,-1);
			}
			\fill[black!70] (\N+1,-\N-1) rectangle ++(1,-1);
			\foreach \x in {0,...,\numexpr\N+1\relax} {
				\draw[gray!30, thin] (\x, -\N-1) -- (\x, -\numexpr\N+2\relax);
			}
			\draw[gray!30, thin] (\N+1, 0) -- (\N+1, -\N-2);
			\foreach \x in {0,...,\numexpr\N+1\relax} {
				\draw[gray!30, thin] (\N+1, -\x) -- (\N+2, -\x);
			}
			\draw[gray!30, thin] (0, -\N-1) -- (\N+2, -\N-1);
			\draw[thick] (\N+1,0) -- (\N+2,0);
			\draw[thick] (0,-\N-1) -- (0,-\N-2);
			\draw[thick] (\N+2,0) -- (\N+2,-\N-2) -- (0,-\N-2);
			\node[left=12pt] at (0.5, -\N/2 -1) {$k \downarrow$};
			\node[above=12pt] at (\N/2+1, -0.5) {$q \rightarrow$};
		\end{tikzpicture}
		\caption{Illustration of the diagonal band $\mathcal{B}_L$ over the distance matrix $D$ for $L=3$. The darkest cells mark the main diagonal ($k=q$), the medium-gray band marks locally lagged comparisons ($|k-q|\leq L$) and the white region marks pairs excluded from the aggregation.}
		\label{fig:band_mask}
	\end{figure}

	\vspace{5pt}
	Considering a diamond-shaped support $\mathcal{D}_L = \{(i,j): |i|+|j| \leq L\}$ for the kernel matrix restricts the information considered in the aggregation step to the band extending $L$ positions to either side of the main diagonal of $D$ with a total width of $2L+1$. This support corresponds to the set
	\begin{equation}
		\mathcal{B}_L = \left\{(k,q) \in \{1,\dots,n\}^2 : |k-q| \leq L\right\},
	\end{equation}
	a band of half-width $L$ centred on the main diagonal, illustrated in Figure~\ref{fig:band_mask}, matching the Sakoe-Chiba Band structure in the constrained Dynamic Time Warping \citep{Sakoe1978}.
	
	\subsection{Local Scoring and Global Aggregation}\label{sec:scoring}
	
	\vspace{5pt}
	\noindent\textbf{Normalization.} The raw aggregated score $d^{(t)}$ is normalized to produce the local neighbourhood score $r(t)$,
	\begin{equation}
		r(t) = \frac{d^{(t)}}{f\!\left(K_L^{(t)}\right)},
	\end{equation}
	where $K_L^{(t)}$ is the effective kernel from Equation \ref{eq:kernel_t} and $f(\cdot)$ is a normalization function whose form depends on the aggregation operator employed. For the weighted sum operator $\mathcal{A}_\Sigma$, normalization by the $L_1$-norm of the effective kernel, $f(K_L^{(t)}) = \|K_L^{(t)}\|_1$, ensures that $r(t)$ corresponds to a weighted average of local pairwise comparisons and is invariant to the effective window size.
	
	\vspace{5pt}
	\noindent\textbf{Local Scoring.} The neighbourhood score $r(t)$ summarizes agreement \emph{around} $t$, but on its own says nothing about the comparison \emph{at} $t$. To let the two inform one another, we introduce a \textit{dampening function}
	\begin{equation}\label{eq:scoring}
		h: \mathbb{R} \times \mathbb{R} \to \mathbb{R},
	\end{equation}
	and define the local proximity score as
	\begin{equation}
		S(t) = h\!\left(d_{tt},\, r(t)\right),
	\end{equation}
	where $d_{tt}$ is the pointwise (zero-lag) entry of $D^{(t)}$. Like $\mathcal{A}$ and $f$, the function $h$ is a free design choice rather than fixed by the framework, and is specified alongside each proposal in Section~\ref{sec:method}. The identity function $h(d_{tt}, r) = r$ recovers a purely neighbourhood-based score with no reference to $d_{tt}$. The proximity measure proposed, introduced in Section~\ref{sec:method}, instead uses $h$ to let $d_{tt}$ and $r(t)$ dampen one another.
	
	\vspace{5pt}
	\noindent\textbf{Global Aggregation.} The global distance measure $\mathcal{D}(\mathbf{x}, \mathbf{y})$ is obtained by aggregating the local scores $S(t)$ over all time indices,
	\begin{equation}
		\mathcal{D}(\mathbf{x}, \mathbf{y}) = g\!\left(\left\{S(t)\right\}_{t=1}^{n}\right),
	\end{equation}
	where $g(\cdot)$ is an aggregation function. The most natural choice is the sum $g = \sum_t S(t)$, which accumulates local proximity across the full temporal extent of the series. A further option is the $p$-th root of the sum, $g = \left(\sum_t S(t)\right)^{1/p}$, matching the outer aggregation to the exponent of an $L_p$-type base so that the degenerate zero-window case reduces exactly to the corresponding $L_p$ distance rather than its $p$-th power, the construction \texttt{KAD} adopts in Section~\ref{sec:method}. Alternatively, the mean $g = \frac{1}{n}\sum_t S(t)$ produces a normalized global score that is invariant to series length, to be used when comparing proximity values across pairs of series of different lengths.
	
	\section{Properties of the CPF}\label{sec:properties}
	
	This section states the conditions under which a proximity measure built from the framework, described in Section~\ref{sec:framework}, defines a valid dissimilarity function: non-negative, zero at self-comparison, and symmetric. Each property is stated as a condition on the framework's building blocks: the cross-comparison function $d_{kq}$, the kernel $K_L$ (Equation~\ref{eq:kernel}), the aggregation operator $\mathcal{A}: (K_L^{(t)}, D^{(t)}) \mapsto \mathbb{R}$ (Equation~\ref{eq:conv}), and the dampening function $h: \mathbb{R}\times\mathbb{R}\to\mathbb{R}$ (Equation~\ref{eq:scoring}).
	
	\subsection{Non-Negativity}
	\begin{proposition}
		$\mathcal{D}(\mathbf{x},\mathbf{y}) \geq 0$ for any $\mathbf{x},\mathbf{y}$ provided (i) $d_{kq}\geq 0$ for all $k,q$, (ii) $K_L$ has non-negative entries, (iii) $\mathcal{A}$ maps non-negative inputs to a non-negative output, (iv) $h$ maps non-negative inputs to a non-negative output, and (v) $g$ maps non-negative inputs to a non-negative output.
	\end{proposition}
	Under conditions (i)-(iii), $d^{(t)}=\mathcal{A}(K_L^{(t)},D^{(t)})\geq 0$ at every $t$, since $K_L^{(t)}$ inherits the non-negativity of $K_L$, and hence, provided $f>0$, so is the normalized neighbourhood score $r(t)=d^{(t)}/f\left(K_L^{(t)}\right)$ (Section~\ref{sec:scoring}). Conditions (iv) and (v) then carry this guarantee through $S(t)=h\left(d_{tt},r(t)\right)$ and $\mathcal{D}(\mathbf{x},\mathbf{y})= g\!\left(\left\{S(t)\right\}_{t=1}^{n}\right)$. Conditions (i)-(ii) hold for any measure built on an $|x_k-y_q|^p$ base with a non-negatively weighted kernel, (iii) holds for a weighted average taken over non-negative terms, (iv) holds whenever $h$ is itself a mean of its two arguments (e.g. harmonic, arithmetic, or otherwise) since a mean of non-negative terms is non-negative. Non-negativity alone does not single out a mean, however: the arithmetic mean gives $h(0,r)=r/2>0$ and so fails the self-comparison condition of Section~\ref{sec:self-comparison}, whereas the harmonic mean does not. Section~\ref{sec:method} verifies condition (iv) for the proposed dampening function.
	
	\subsection{Self-Comparison}\label{sec:self-comparison}
	\begin{proposition}
		$\mathcal{D}(\mathbf{x},\mathbf{x}) = 0$ provided (i) $d_{tt}=0$ whenever $x_t=y_t$, (ii) the dampening function satisfies $h(0, r) = 0$ for every $r \geq 0$, and (iii) $g\!\left(\{0, \dots, 0\}\right) = 0$.
	\end{proposition}
	Condition (i) holds for any $|x_k-y_q|^p$ base, and (iii) for each choice of $g$ in Section~\ref{sec:scoring}. Condition (ii) is the one that requires care, and it must hold for every $r \geq 0$, not only at $r=0$: at $\mathbf{y}=\mathbf{x}$ the pointwise term vanishes, but the neighbourhood score $r(t)$ retains the off-diagonal terms $|x_{t+i}-x_{t+j}|^p$, $i \neq j$, and therefore vanishes only if the series is locally constant within the window. A dampening function that returns zero whenever its pointwise argument is zero, irrespective of the neighbourhood, satisfies the proposition regardless of local smoothness. An explicit convention is then needed only at the indeterminate point $d_{tt}=r(t)=0$, should $h$ be undefined there.

	\vspace{5pt}
	The converse condition, $\mathcal{D}(\mathbf{x},\mathbf{y}) = 0 \Rightarrow \mathbf{x}=\mathbf{y}$, requires substantially more: it fails whenever the operator can produce $S(t)=0$ at every $t$ for some $\mathbf{x}\neq\mathbf{y}$, which is generic behaviour for any operator that dampens the pointwise distance based on nearby agreement rather than requiring exact pointwise equality. A framework instance satisfying non-negativity and self-comparison but not this converse is therefore a dissimilarity rather than a strict distance in the identity-of-indiscernibles sense.
	
	\subsection{Symmetry}
	\begin{proposition}
		$\mathcal{D}(\mathbf{x},\mathbf{y}) = \mathcal{D}(\mathbf{y},\mathbf{x})$ if (i) $d_{kq}$ is symmetric under exchange of series roles, (ii) $K_L$ is symmetric under $(i,j)\mapsto(j,i)$, and (iii) $\mathcal{A}$ is invariant under the joint transpose of $K_L$ and $D^{(t)}$.
	\end{proposition}
	Conditions (i)-(iii) already make both $d_{tt}$ and $r(t)$ individually invariant under exchanging $\mathbf{x}$ and $\mathbf{y}$: (i) leaves $d_{tt}$ unchanged under the swap directly, e.g.\ $|x_t-y_t|^p=|y_t-x_t|^p$, and (ii)-(iii) give the same invariance to $r(t)=\mathcal{A}\left(K_L^{(t)},D^{(t)}\right)/f\left(K_L^{(t)}\right)$. No further condition on $h$ is required as \emph{any} choice of dampening function inherits symmetry once its two arguments do. These conditions hold, for instance, whenever the base is $|x_k-y_q|^p$, which is symmetric in $k,q$ by construction, combined with a kernel $K_L$ built from a symmetric $\phi$ and the unweighted-inner-product operator $\mathcal{A}_\Sigma$. Section~\ref{sec:method} verifies that the proposed measure satisfies exactly this combination.
	
	\subsection{Triangle Inequality}
	No general condition on $d_{kq}$, $K_L$, or $\mathcal{A}$ within this framework guarantees the triangle inequality, as any nonlinear dampening mechanism applied to $r(t)$ and $d_{tt}$ risks breaking subadditivity, and this cannot be resolved by choice of kernel or window size alone. An instance of this framework satisfying non-negativity, self-comparison, and symmetry but not the triangle inequality is therefore a dissimilarity, not a metric. This limitation is shared with other flexible time series measures whose alignment or matching step is itself non-metric, such as \texttt{DTW} \citep{Muller2007, KeoghRatanamahatana2005}, \texttt{LCSS} \citep{Vlachos2002} and \texttt{EDR} \citep{Chen2005}.
	
	\section{Computational Complexity of the CPF}\label{sec:complexity}
	
	\begin{proposition}
		Any proximity measure arising from the proposed convolutional framework can be evaluated in $O\!\left(n\,|\mathcal{D}_L|\right)$ time, i.e.\ the computational complexity is linear in $n$.
	\end{proposition}
	For each reference index $t$, the framework aggregates pairwise discrepancies only over the lag pairs $(i,j)\in\mathcal{D}_L$ admitted by the kernel support, so at most $|\mathcal{D}_L|$ evaluations of $d_{kq}$ are required at each $t$. Repeating this over all $n$ reference indices gives a total cost of $O\!\left(n\,|\mathcal{D}_L|\right)$.
	
	\vspace{5pt}
	For the defined diamond support $\mathcal{D}_L = \{(i,j) : |i|+|j| \leq L\}$, $|\mathcal{D}_L| = 2L^2+2L+1$, so the framework runs in $O(nL^2)$. For the cross support $\mathcal{D}_L = \{(i,j) : i=0 \text{ or } j=0\}$ (Figure~\ref{fig:kernel_matrix_cumulative}b), $|\mathcal{D}_L| = 4L+1$, and the complexity drops to $O(nL)$, linear in both $n$ and $L$.
	
	\section{Kernel Attraction Distance}\label{sec:method}\label{sec:kad}
	
	\texttt{KAD} (Kernel Attraction Distance) operates directly on the magnitude of pairwise differences and dampens the pointwise distance between the two series at each time index by how well they agree, on average, nearby. A large discrepancy at $t$ contributes less to the overall distance if the two series are in close agreement throughout the surrounding window, reflecting the intuition that the discrepancy may be transient rather than structural. A minimal requirement for any distance measure is self-comparison, $\mathcal{D}(\mathbf{x},\mathbf{x}) = 0$, i.e., two identical series should be recognized as identical. Preserving it is therefore a design constraint on the construction below.
	
	\vspace{5pt}
	Geometrically, the cross-comparison matrix $D$ is a surface over the $(k,q)$ index grid, with \emph{height} $d_{kq}$ recording the local divergence between $x_k$ and $y_q$, the main diagonal of this surface corresponds to strict pointwise alignment, and $d_{tt}$ is simply its height directly above $(t,t)$. The diamond-shaped support $\mathcal{D}_L$ carves out a small patch of this surface centred on $(t,t)$, a genuinely two-dimensional neighbourhood in index space, not just a stretch of the diagonal. \texttt{KAD}'s guiding idea is that the \emph{height} of $D$ exactly on the diagonal is, by itself, unreliable evidence of local divergence, for instance, a spike in $d_{tt}$ sitting inside an otherwise low-lying patch of the surface is more plausibly transient than structural, and should be read in that context rather than in isolation. \texttt{KAD} reads off the kernel-weighted average \emph{elevation} of the whole patch, i.e. the neighbourhood score $r(t)$, so a spike at $t$ is dampened only if the surrounding terrain is broadly low, not because some single nearby point happens to be close. This distinction mirrors a standard one in the time series outlier literature: a point outlier is \emph{global} when judged against the entire series and \emph{local} when judged only against a surrounding window \citep{Blazquez2021}. A lock-step measure such as \texttt{ED} compares $x_t$ and $y_t$ with no notion of context at all, which is equivalent to treating every discrepancy as global. \texttt{KAD}, by construction, judges $d_{tt}$ only against its local window $\mathcal{D}_L$, so it treats a discrepancy as a local phenomenon rather than a global one.
	
	\vspace{5pt}
	\noindent\textbf{Construction.} \texttt{KAD} uses the $L_p$ cross-comparison matrix $d_{kq} = |x_k - y_q|^p$ for $p\in\{1,2\}$ -- the absolute base ($p=1$) and the squared base ($p=2$) -- with the kernel matrix $K_L$ defined over the diamond-shaped support $\mathcal{D}_L = \{(i,j) : |i|+|j| \leq L\}$ using any kernel of Table~\ref{tab:kernels}, which weights the pairs of the window by their distance in time from the reference index $t$. Throughout, $d_{tt} = |x_t-y_t|^p$ denotes the pointwise term at either option.
	
	\vspace{5pt}
	\noindent\textbf{Local Distance Score.} \texttt{KAD} instantiates the dampening function $h$ as the harmonic mean of $d_{tt}$ and $r(t)$, the normalized neighbourhood score of Section~\ref{sec:scoring}. Since $r(t)$ is a kernel-weighted average of $|x-y|^p$ distances within the window, it lies on the same scale as $d_{tt}$ for either choice of $p$. The local score is
	\begin{equation*}
		S(t) = h_{\texttt{KAD}}\bigl(d_{tt}, r(t)\bigr) =
		\begin{cases}
			d_{tt}\, \rho(t), & \text{if } d_{tt} + r(t) > 0, \\
			0, & \text{if } d_{tt} = r(t) = 0,
		\end{cases}
		\qquad \rho(t) = \frac{2\, r(t)}{d_{tt} + r(t)}.
	\end{equation*}
	
	\vspace{5pt}
	$S(t)$ is dominated by whichever of $d_{tt}$ and $r(t)$ is smaller, which is exactly the intended dampening behaviour. Whenever $d_{tt}=0$ and $r(t) > 0$, the first branch already gives $S(t)=0$. The second branch resolves the otherwise indeterminate point $d_{tt}=r(t)=0$. Together, $h_{\texttt{KAD}}(0,r)=0$ for every $r \geq 0$, as required by condition (ii) of Section~\ref{sec:self-comparison}.
	
	\vspace{5pt}
	When $r(t)$ is small relative to $d_{tt}$, the neighbourhood is in close agreement on average and $S(t)$ is pulled strongly toward zero, reflecting strong local attraction. When the neighbourhood average is \emph{worse} than the zero-lag pair, i.e.\ $r(t) > d_{tt}$, or equivalently $\rho(t) > 1$, $S(t)$ exceeds the raw pointwise term, though it remains bounded above by $2\,d_{tt}$ as $r(t) \to \infty$. This ceiling is what limits the reach of an isolated outlier: at every index near a lone spike the pointwise term $d_{tt}$ stays clean while $r(t)$ is inflated, so $S(t)$ is capped at twice its clean value there regardless of the spike's magnitude (Proposition~\ref{prop:resistance}).
	
	\vspace{5pt}
	The kernel choice modulates this behaviour: under the Equal kernel, every pair within the window contributes equally to $r(t)$. Under the Linear or Gaussian kernels, temporally proximate pairs contribute strongly, making the local fit more selective and tunable to the expected lag structure of the application.
	
	\vspace{5pt}
	\noindent\textbf{Global Distance Score.} Summing the local scores and taking the $p$-th root, so that the outer aggregation matches the $L_p$ base, gives
	\begin{equation*}
		\mathcal{D}_{\texttt{KAD}_p}(\mathbf{x}, \mathbf{y}) = \left(\sum_{t=1}^{n} S(t)\right)^{1/p} \geq 0,
	\end{equation*}
	so that the degenerate $L=0$ case reproduces the corresponding $L_p$ distance exactly (Section~\ref{sec:ed-relation}).
	
	\subsection{Relationship to \texttt{ED} and the Manhattan distance}\label{sec:ed-relation}
	
	\texttt{KAD} contains a lock-step $L_p$ distance as a special case, recovered at the degenerate window $L=0$, the Euclidean distance for $p=2$, the Manhattan distance for $p=1$. At $L=0$, the diamond support collapses to the single index pair $\mathcal{D}_0 = \{(0,0)\}$, so $D^{(t)}$ has only its centre entry $d_{tt}$ and $K_L$ only its centre weight $\kappa_L(0)$, hence, the weighted-sum operator gives $r(t) = \mathcal{A}_\Sigma(K_L^{(t)}, D^{(t)})/f(K_L^{(t)}) = d_{tt}$, regardless of the choice of $h$ or support shape.
	
	\vspace{5pt}
	What happens next is specific to $h_{\texttt{KAD}}$, not a guarantee of the framework: substituting $r(t)=d_{tt}$ gives $\rho(t) = 2d_{tt}/(d_{tt}+d_{tt}) = 1$ and $S(t) = d_{tt} = |x_t-y_t|^p$ for either base, so the matching outer root recovers
	\begin{equation*}
		\mathcal{D}_{\texttt{KAD}_p}(\mathbf{x}, \mathbf{y})\Big|_{L=0} = \left(\sum_{t=1}^n |x_t-y_t|^p\right)^{1/p} = \begin{cases} \mathcal{D}_{\texttt{ED}}(\mathbf{x}, \mathbf{y}), & p=2, \\ \mathcal{D}_{\texttt{Manhattan}}(\mathbf{x}, \mathbf{y}), & p=1. \end{cases}
	\end{equation*}
	Matching the outer root to $p$ matters: keeping the square root for $p=1$ instead would give $\bigl(\sum_t |x_t-y_t|\bigr)^{1/2}$, order-equivalent to the Manhattan distance for ranking or nearest-neighbour use, but not the Manhattan distance itself.
	
	\subsection{Resistance to an Isolated Outlier}\label{sec:resistance-prop}
	The propositions of Section~\ref{sec:properties} concern validity as a dissimilarity, while the following concerns the property the framework was built for, and holds for both instances. Consider a clean pair $\mathbf{x},\mathbf{y}$ and a single additive spike of magnitude $M$ injected into one series at index $t_0$ (by the symmetry of Section~\ref{sec:properties}, which series is immaterial; the proof in Appendix~\ref{app:propb} takes $\mathbf{x}$, the experiments of Section~\ref{sec:resistance} take $\mathbf{y}$), with no other disturbance within $L$ of $t_0$. Write $S^\ast(t)$ for the local scores after the injection and $S(t)$ for the clean ones, and take the weighted-sum operator $\mathcal{A}_\Sigma$ with the equal kernel on the diamond support, the $|x_k-y_q|^p$ base for either $p\in\{1,2\}$, and $h_{\texttt{KAD}}$ as defined previously.
	
	\begin{proposition}\label{prop:resistance}
		As $M\to\infty$, with the setup above, for either $p\in\{1,2\}$:
		\begin{enumerate}
			\item[(a)] \textbf{Neighbour cap.} For every $t$ with $0<|t-t_0|\le L$, the local score stays bounded independently of $M$: $S^\ast(t)\to 2\,d_{tt}$, where $d_{tt}=|x_t-y_t|^p$ is the clean pointwise term at $t$ (unaffected by the spike).
			\item[(b)] \textbf{Spike attenuation.} At $t_0$ itself, $S^\ast(t_0) \approx \dfrac{2\,\gamma_L}{\gamma_L + 1}\,M^p = \dfrac{2L + 1}{(L+1)^2}\,M^p$, where $\gamma_L = \dfrac{2L+1}{2L^2+2L+1}$ is the fraction of the diamond window that the spike affects.
		\end{enumerate}
		Hence, writing $c_L := \dfrac{2L+1}{(L+1)^2}$ for the attenuation factor, the spike inflates $\sum_t S(t)$ by $c_L\,M^p + O(L\,\overline{d_{tt}})$, against $M^p$ for the corresponding lock-step $L_p$ measure, an attenuation by a factor $c_L = \Theta(1/L)$, of order $L$.
	\end{proposition}
	
	Since $\mathcal{D}_{\texttt{KAD}_p}$ is the $p$-th root of $\sum_t S(t)$, the slope of the distance against $M$ is, for large $M$, $c_L$ for $p=1$ and $\sqrt{c_L}$ for $p=2$, against $1$ for the lock-step measures. At $L=7$ these are $c_7 \approx 0.23$ and $\sqrt{c_7} \approx 0.48$.
	
	For (a), at a neighbouring reference $t\neq t_0$ the spike still falls inside that window, since $|t-t_0|\le L$, but strictly off-diagonal, meaning $d_{tt}$ stays clean while $r(t)$, which averages in the spiked cell, diverges. The harmonic mean of a fixed value against something diverging converges to twice the fixed value, $2\,d_{tt}\,r(t)/(d_{tt}+r(t))\to 2\,d_{tt}$.
	
	For (b), each of the $2L+1$ affected cells is $\approx M^p$ as $M\to\infty$, the spike swamps whatever finite value it is compared against so, under the Equal kernel, which simply averages over the window, $r(t_0)\approx \gamma_L M^p$ and since the diagonal cell is itself one of the affected ones, $d_{t_0t_0}\approx M^p$ too. Substituting both into $h_{\texttt{KAD}}$ gives the stated form. The remaining band of $O(L)$ neighbours contributes only the bounded amounts of (a), summing to $O(L\,\overline{d_{tt}})$ with $\overline{d_{tt}}$ the mean clean pointwise term. Proposition~\ref{prop:resistance}(b) is proved in full in Appendix~\ref{app:propb}.
	
	\section{Quantifying Resistance to Transient Outliers}\label{sec:resistance}

	We evaluate resistance to outliers on all $128$ datasets of the UCR Time Series Classification Archive \citep{UCRArchive2018, Dau2019}, in three controlled scenarios (Sections~\ref{sec:scenario-single}--\ref{sec:scenario-nn}) and through their effect on 1-NN classification (Section~\ref{sec:ucr-1nn}). Section~\ref{sec:strawman} asks whether smoothing the series before a lock-step comparison achieves the same, and Section~\ref{sec:sensitivity} checks the classification results under other contamination types and on series that are not z-normalised. The per-dataset results of every experiment are deposited with a persistent identifier \citep{BritoResults2026}. The authors used a large language model, Claude (Anthropic), to help write the code and draft parts of the text; this use is described in the Declarations.

	\vspace{5pt}
	\noindent\textbf{Data.} The UCR archive \citep{Dau2019} contains $128$ univariate datasets, each organised into a labelled training split and a labelled test split, and we use all of them, from the official 2018 release. For the $15$ datasets with series of unequal length or with missing values we use the adjusted versions distributed with the archive, in which shorter series are padded at the end with low-amplitude noise and missing values are filled. On these datasets the normalisation, the outlier positions and the sampling of pairs and triplets also cover the padding. The series have between $15$ and $2844$ points (median $344$), the test splits between $20$ and $16{,}800$ series (median $316$), and the datasets comprise $2$ to $60$ classes ($42$ are binary). They cover image outlines, human motion, sensor readings, spectrographs, electrocardiograms and simulated data. In the three scenarios, pairs and triplets are drawn from the test split of each dataset, the training split being used only to tune the measures, and the series are z-normalised ($90$ of the $128$ datasets are distributed already z-normalised). The class label takes the role of the generating process: two series of the same class play the part of two noisy draws from one process, and a series of another class the part of a different process.

	\vspace{5pt}
	\noindent\textbf{Measures.} The proposed measure enters in two bases, the squared-base \texttt{KAD$_2$} and the absolute-base \texttt{KAD$_1$}, and in two versions of each. In the first, the diamond support, equal kernel and window $L=7$ are fixed, the setting of Proposition~\ref{prop:resistance} (capped at $\lfloor n/4 \rfloor$ for the four datasets shorter than $30$ points). In the second, the diamond support and the equal kernel are fixed and only the window $L$ is tuned for each dataset (Section~\ref{sec:ucr-1nn}). These four versions are compared with eight baselines covering the taxonomy of Section~\ref{sec:introduction} and with two smoothing baselines:

	\begin{itemize}
		\item \textbf{Lock-step:} \texttt{ED} and Manhattan ($L_1$).
		\item \textbf{Elastic:} \texttt{DTW} with a tuned window; constrained \texttt{DTW} (\texttt{cDTW}) with a Sakoe--Chiba band \citep{Sakoe1978} of $\pm 7$ points in the scenarios, matching the window of \texttt{KAD}, and tuned in classification; \texttt{MSM} \citep{Stefan2013}; and \texttt{ERP} \citep{ChenNg2004}.
		\item \textbf{Threshold-based:} \texttt{LCSS} \citep{Vlachos2002}; and \texttt{EDR} \citep{Chen2005}.
		\item \textbf{Smoothing:} \texttt{Straw-med} and \texttt{Straw-mean}, the Euclidean distance between the two series after a centred moving median or moving mean over $2L+1$ points, the same $\pm L$ neighbourhood as \texttt{KAD}, with the window shrinking at the ends of the series. They test whether the resistance of \texttt{KAD} amounts to more than smoothing the series and then comparing them in lock-step, and their window $L$ is tuned like that of \texttt{KAD}.
	\end{itemize}
	All elastic and threshold-based baselines use the implementations of the \texttt{aeon} library \citep{aeon}. \texttt{DTW} and \texttt{cDTW} are reported as the square root of \texttt{aeon}'s accumulated squared cost, so they are on the scale of \texttt{ED}. The free parameters of \texttt{DTW}, \texttt{MSM}, \texttt{ERP}, \texttt{LCSS}, \texttt{EDR} and of the smoothing baselines are set, for each dataset, to the values selected by leave-one-out tuning (Section~\ref{sec:ucr-1nn}). Time Warp Edit distance \citep{Marteau2009} was removed after a timing pilot due to its cost on the full archive as it would have accounted for about $70\%$ of the computing cost, about ten times that of the other elastic measures.

\begin{figure*}[!ht]
		\centering
		\includegraphics[width=\linewidth]{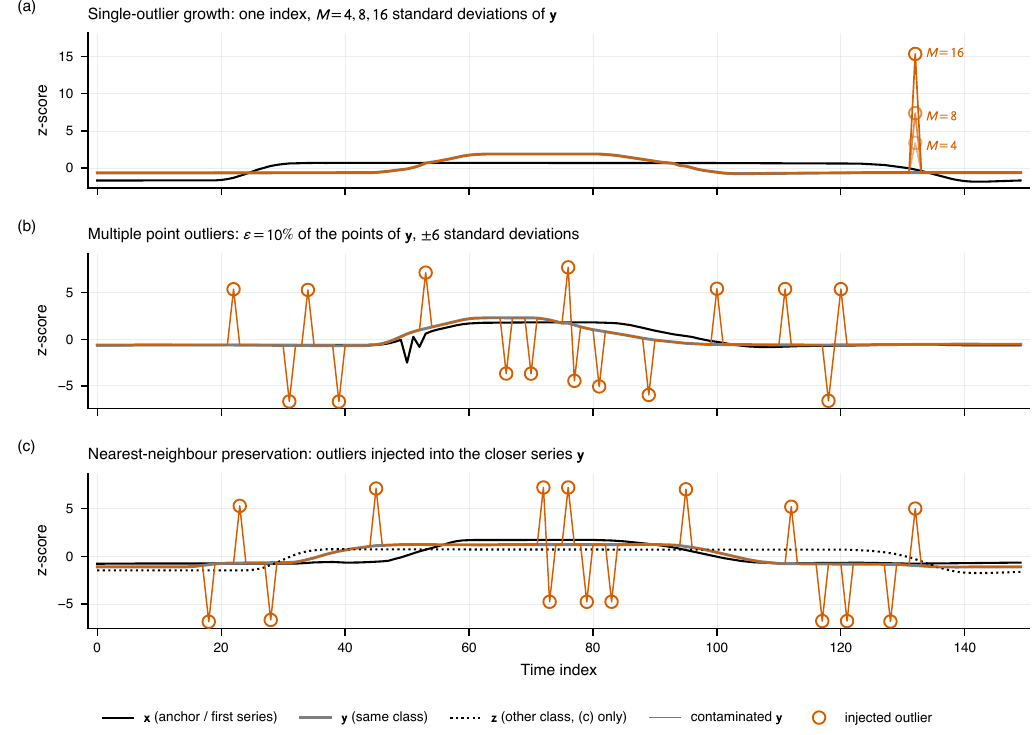}
		\caption{Instantiation of each scenario on series of the GunPoint test split (z-normalised): one same-class pair in the first two panels and one triplet in the third. Top to bottom: single-outlier growth, multiple point outliers, nearest-neighbour preservation. Circles mark injected outlier positions.}
		\label{fig:probes_example}
	\end{figure*}

	\vspace{5pt}
	\noindent\textbf{Scenarios.} Three controlled scenarios were considered:
	\begin{itemize}
		\item \textbf{Single-outlier growth.} A single outlier of growing magnitude $M$ (up to $16$ standard deviations of the series) is injected into one series $\mathbf{y}$ at one interior index, giving $\mathbf{y}_M$.
		\item \textbf{Multiple point outliers.} A fraction $\varepsilon$ of the points of $\mathbf{y}$ (up to $0.20$) receives outliers of $6$ standard deviations.
		\item \textbf{Nearest-neighbour preservation.} For a triplet $(\mathbf{x}, \mathbf{y}, \mathbf{z})$ with $\mathbf{y}$ from $\mathbf{x}$'s class and $\mathbf{z}$ from another class, outliers are injected into the \emph{closer} series $\mathbf{y}$.
	\end{itemize}
	For each dataset we draw $40$ same-class pairs for the first two scenarios and $40$ triplets for the third. Outliers have random signs and are placed at interior positions at least $\min(7, \lfloor (m-1)/4 \rfloor)$ points from either end. Figure~\ref{fig:probes_example} shows what each scenario does.

	\vspace{5pt}
	\noindent\textbf{Statistics.} Datasets are the unit of analysis \citep{Demsar2006}, as is standard in time series classification benchmarks \citep{Bagnall2017, IsmailFawaz2019, Middlehurst2024}. Each dataset contributes one value per measure and outcome: the median over its pairs for the single-outlier slope and relative inflation, the mean over its pairs or triplets for the other scenario outcomes, and the accuracy averaged over the $5$ contaminations (and the relative drop computed from it) for classification. We report the median and interquartile range (IQR) of these values across the $128$ datasets for the scenarios and their mean for classification. Differences among the $14$ measures are tested with the Friedman test \citep{Friedman1937}, and \texttt{KAD$_1$} ($L=7$) is compared with each other measure by a two-sided Wilcoxon signed-rank test \citep{Wilcoxon1945} with Holm's correction for the $13$ comparisons \citep{Holm1979}, at $\alpha = 0.05$. The Wilcoxon signed-rank test compares the two measures within each dataset and uses the ranks of the differences, so it accounts for their size, unlike the sign test, without assuming normality or letting a few extreme datasets dominate, unlike the paired $t$-test \citep{Demsar2006}. Unlike post-hoc tests on mean ranks, it also depends only on the two measures it compares, so its result does not change with the other measures included in the study \citep{Benavoli2016}. The comparisons of \texttt{KAD$_1$} ($L=7$) with each measure on every outcome, and the per-dataset values, are in the Supplementary Material.

	\subsection{Single-Outlier Growth}\label{sec:scenario-single}
	For a same-class pair $(\mathbf{x}, \mathbf{y})$, let $\mathbf{y}_M$ denote the series obtained when a single interior index and sign are fixed and an outlier of magnitude $M$, expressed in standard deviations of $\mathbf{y}$, is injected at that index. We record the distance inflation $\Delta\mathcal{D} = \mathcal{D}(\mathbf{x},\mathbf{y}_M) - \mathcal{D}(\mathbf{x},\mathbf{y})$, both in absolute terms and relative to $\mathcal{D}(\mathbf{x},\mathbf{y})$. Resistance to a single gross error is summarised by the \emph{asymptotic slope} of $\Delta\mathcal{D}$ against $M$, the marginal increase in distance per unit of outlier magnitude, in the spirit of a bounded-influence analysis \citep{Hampel1986}. For the lock-step measures this slope is $1$, and Proposition~\ref{prop:resistance} implies that the window reduces it for \texttt{KAD}.

	For each pair, $20$ magnitudes are drawn uniformly from $(0, 16)$, and the slope is estimated by least-squares regression of $\Delta\mathcal{D}$ on $M$, restricted to $M \geq 8$, where the constant contribution of the clean distance and of the neighbouring indices no longer dominates. The relative inflation is recorded separately on the grid $M \in \{4, 8, 16\}$. Each dataset contributes the median over its $40$ pairs. Table~\ref{tab:scenario-single-ratio} reports the median (IQR) of these values across the $128$ datasets, with measures sorted in increasing order of slope (lower is more resistant), and Figure~\ref{fig:scenarios} (top row) shows the full response.

	\begin{table*}[!ht]
	\centering
	\caption{Median values (IQR in square brackets) for asymptotic slope of $\Delta\mathcal{D}$ against $M$ (estimated over $M \geq 8$), and relative distance inflation $\Delta\mathcal{D}/\mathcal{D}(\mathbf{x},\mathbf{y})$ at outlier magnitude $M=4$, $8$, $16$ standard deviations. Values computed over $40$ pairs drawn from the test split across single-outlier growth on $128$ UCR datasets (z-normalised series).\label{tab:scenario-single-ratio}}
	\small\setlength{\tabcolsep}{4pt}
	\begin{tabular}{lcccc}
	\toprule
	 &  & \multicolumn{3}{c}{Outlier magnitude} \\
	\cmidrule{3-5}
	Measure & Slope & $M=4$ & $M=8$ & $M=16$ \\
	\midrule
	\texttt{LCSS} & 0.00 [0.00, 0.00] & 0.00 [0.00, 0.00] & 0.00 [0.00, 0.00] & 0.00 [0.00, 0.00] \\
	\texttt{EDR} & 0.00 [0.00, 0.00] & 0.00 [0.00, 0.01] & 0.00 [0.00, 0.01] & 0.00 [0.00, 0.01] \\
	\texttt{Straw-med} & 0.00 [0.00, 0.00] & 0.00 [0.00, 0.00] & 0.00 [0.00, 0.00] & 0.00 [0.00, 0.00] \\
	\texttt{Straw-mean} & 0.10 [0.03, 0.27] & 0.01 [0.00, 0.10] & 0.03 [0.01, 0.35] & 0.12 [0.02, 1.06] \\
	\texttt{KAD$_2$} (tuned) & 0.20 [0.11, 0.39] & 0.02 [0.00, 0.10] & 0.06 [0.02, 0.31] & 0.18 [0.05, 0.97] \\
	\texttt{KAD$_2$} ($L{=}7$) & 0.22 [0.12, 0.32] & 0.02 [0.00, 0.06] & 0.07 [0.02, 0.18] & 0.20 [0.05, 0.59] \\
	\texttt{KAD$_1$} ($L{=}7$) & 0.33 [0.28, 0.38] & 0.01 [0.00, 0.04] & 0.02 [0.01, 0.07] & 0.04 [0.02, 0.12] \\
	\texttt{KAD$_1$} (tuned) & 0.38 [0.30, 0.57] & 0.01 [0.01, 0.04] & 0.03 [0.01, 0.06] & 0.04 [0.02, 0.12] \\
	\texttt{ED} & 0.67 [0.40, 0.88] & 0.05 [0.01, 0.18] & 0.17 [0.04, 0.61] & 0.59 [0.15, 1.71] \\
	\texttt{cDTW} & 0.75 [0.47, 0.94] & 0.07 [0.01, 0.42] & 0.26 [0.06, 1.41] & 0.86 [0.22, 3.78] \\
	\texttt{DTW} & 0.80 [0.60, 0.95] & 0.10 [0.03, 0.42] & 0.34 [0.12, 1.30] & 1.08 [0.45, 3.34] \\
	\texttt{ERP} & 1.00 [1.00, 1.00] & 0.03 [0.01, 0.09] & 0.07 [0.03, 0.19] & 0.14 [0.06, 0.39] \\
	Manhattan ($L_1$) & 1.00 [1.00, 1.00] & 0.02 [0.01, 0.07] & 0.05 [0.02, 0.14] & 0.10 [0.04, 0.28] \\
	\texttt{MSM} & 1.00 [1.00, 1.00] & 0.06 [0.02, 0.18] & 0.13 [0.04, 0.37] & 0.26 [0.08, 0.75] \\
	\bottomrule
	\end{tabular}
	\end{table*}

	Every measure that accumulates differences grows linearly in $M$ once the outlier dominates, so these measures are distinguished by their slope rather than by the order of their growth. Among them, and apart from \texttt{Straw-mean} (Section~\ref{sec:strawman}), the \texttt{KAD} measures have the smallest slopes: $0.22$ and $0.33$ in the median dataset for \texttt{KAD$_2$} and \texttt{KAD$_1$} with $L=7$, and $0.20$ and $0.38$ for the tuned versions (Friedman $p < 10^{-280}$ for both the slope and the relative inflation). \texttt{KAD$_1$} ($L=7$) has a smaller slope than \texttt{ED} on $101$ of the $128$ datasets and than every other lock-step and elastic baseline on at least $109$ ($p_{\text{Holm}} < 10^{-16}$), and \texttt{KAD$_2$} ($L=7$) has a smaller slope than all of them on all $128$ while its slope is also smaller than that of \texttt{KAD$_1$} ($L=7$), on $92$ datasets ($p_{\text{Holm}} < 10^{-6}$). In relative terms, an outlier of $16$ standard deviations inflates \texttt{KAD$_1$} ($L=7$) by a median $4\%$ of the clean distance, against $10\%$ for Manhattan, $14\%$ for \texttt{ERP}, $26\%$ for \texttt{MSM}, $59\%$ for \texttt{ED}, and $0.86$ and $1.08$ times the clean distance for \texttt{cDTW} and \texttt{DTW}.

	Section~\ref{sec:resistance-prop} gives the limits of these slopes as $M\to\infty$: $c_L \approx 0.23$ for \texttt{KAD$_1$} and $\sqrt{c_L} \approx 0.48$ for \texttt{KAD$_2$} at $L=7$, and $1$ for the lock-step measures. Over the finite range $M \in [8, 16]$ the estimates depart from these limits in the directions derived in the Supplementary Material. For the squared base the distance is the square root of a sum, so its slope approaches the limit from below, the more slowly the larger the clean distance: hence the median slope of $0.67$ for \texttt{ED}, and a slope of \texttt{KAD$_2$} ($L=7$) at or below $\sqrt{c_L}$ in every dataset. For \texttt{KAD$_1$}, the scores of the neighbouring indices are still rising towards their cap (Proposition~\ref{prop:resistance}(a)), so its slope is at or above $c_L$ in every dataset, by a median factor of $1.41$, and closest to it on smooth series. The Manhattan distance, \texttt{MSM} and \texttt{ERP} reach their limit of $1$ exactly, since a spike enters them linearly once it exceeds the local difference.

	The elastic measures do not absorb the outlier. \texttt{MSM} and \texttt{ERP} have a slope of exactly $1$ in every dataset, as the Manhattan distance does: the contaminated point must still be matched, or paid for as an insertion or deletion, so it contributes its full deviation. \texttt{DTW} and \texttt{cDTW} behave like \texttt{ED}, the lock-step measure with the same squared local cost: their slopes approach $1$ from below, through a $\sqrt{C+M^2}$ regime that also inflates their relative distance most.

	\texttt{LCSS} and \texttt{EDR} are the exception among the baselines: once the outlier exceeds the tolerance $\tau$, it counts as a single mismatch whatever its size, so their slope is $0$ in every dataset. Their influence is bounded, not merely reduced. The price is a tolerance that has to be set relative to the scale of the data, and a distance that cannot distinguish a deviation just above $\tau$ from one a hundred times larger, whether that deviation is an outlier or a genuine difference between the series. The moving median of \texttt{Straw-med} removes an isolated outlier altogether, so its slope is also $0$ in the median dataset. We return to the smoothing baselines in Section~\ref{sec:strawman}.

	\subsection{Multiple Point Outliers}\label{sec:scenario-multipoint}
	Let $\mathbf{y}_\varepsilon$ denote the series obtained when a fraction $\varepsilon \in \{0.01, 0.02, 0.05, 0.10, 0.20\}$ of the points of $\mathbf{y}$, and at least one, receive outliers of magnitude $6$, expressed in standard deviations of $\mathbf{y}$, at random interior positions and with random signs. We compute $\mathcal{D} = \mathcal{D}(\mathbf{x},\mathbf{y})$ and $\mathcal{D}_{\varepsilon} = \mathcal{D}(\mathbf{x},\mathbf{y}_\varepsilon)$ and record the relative inflation $(\mathcal{D}_{\varepsilon} - \mathcal{D})/\mathcal{D}$, averaged over the $40$ pairs of each dataset. This reveals how much the distance inflates as more of the series carries an outlier, rather than a single index. Table~\ref{tab:scenario-multipoint} reports the median (IQR) of the relative inflation at $\varepsilon \in \{0.05, 0.10, 0.20\}$ across the $128$ datasets, sorted in increasing order of the median at $\varepsilon = 0.05$ (lower is more resistant), and Figure~\ref{fig:scenarios} (middle row) shows the full sweep.

	\begin{table*}[!ht]
	\centering
	\caption{Median values (IQR between square brackets) of the relative distance inflation $(\mathcal{D}_{\varepsilon}-\mathcal{D})/\mathcal{D}$ for outlier fraction $\varepsilon \in \{0.05, 0.10, 0.20\}$. Values computed over $40$ pairs drawn from the test split across outlier fractions on $128$ UCR datasets (z-normalised series).\label{tab:scenario-multipoint}}
	\small\setlength{\tabcolsep}{4pt}
	\begin{tabular}{lccc}
	\toprule
	 & \multicolumn{3}{c}{Outlier fraction} \\
	\cmidrule{2-4}
	Measure & $\varepsilon=0.05$ & $\varepsilon=0.10$ & $\varepsilon=0.20$ \\
	\midrule
	\texttt{Straw-med} & 0.02 [0.00, 0.21] & 0.04 [0.00, 0.44] & 0.18 [0.02, 1.16] \\
	\texttt{EDR} & 0.13 [0.05, 0.39] & 0.27 [0.10, 0.80] & 0.57 [0.22, 1.69] \\
	\texttt{LCSS} & 0.17 [0.05, 0.43] & 0.35 [0.12, 0.92] & 0.79 [0.27, 2.01] \\
	\texttt{KAD$_1$} ($L{=}7$) & 0.33 [0.23, 0.59] & 0.69 [0.48, 1.29] & 1.60 [1.07, 3.09] \\
	\texttt{KAD$_1$} (tuned) & 0.34 [0.25, 0.70] & 0.71 [0.53, 1.49] & 1.63 [1.17, 3.58] \\
	\texttt{Straw-mean} & 0.47 [0.12, 1.65] & 0.77 [0.22, 2.56] & 1.23 [0.42, 4.04] \\
	\texttt{KAD$_2$} ($L{=}7$) & 0.59 [0.37, 1.80] & 1.09 [0.70, 3.08] & 2.07 [1.33, 5.68] \\
	Manhattan ($L_1$) & 0.63 [0.40, 1.45] & 1.22 [0.77, 2.90] & 2.47 [1.53, 5.92] \\
	\texttt{KAD$_2$} (tuned) & 0.68 [0.37, 2.14] & 1.22 [0.69, 3.70] & 2.18 [1.34, 6.34] \\
	\texttt{ERP} & 0.85 [0.56, 1.92] & 1.66 [1.13, 3.81] & 3.32 [2.27, 7.68] \\
	\texttt{ED} & 1.17 [0.61, 4.09] & 1.90 [1.03, 6.05] & 2.98 [1.70, 8.89] \\
	\texttt{MSM} & 1.45 [0.70, 3.82] & 2.75 [1.38, 7.33] & 5.22 [2.61, 13.50] \\
	\texttt{cDTW} & 2.16 [0.94, 8.71] & 3.36 [1.57, 12.71] & 5.08 [2.51, 18.36] \\
	\texttt{DTW} & 2.52 [1.31, 6.97] & 3.92 [2.07, 10.19] & 5.84 [3.25, 14.80] \\
	\bottomrule
	\end{tabular}
	\end{table*}

	The measures differ significantly at every outlier fraction (Friedman $p < 10^{-237}$). Among the measures that accumulate differences, \texttt{KAD$_1$} ($L=7$) inflates least at every fraction, except that \texttt{Straw-mean} inflates less at $\varepsilon = 0.20$ ($1.23$ against $1.60$). Against each of Manhattan, \texttt{ERP}, \texttt{MSM}, \texttt{ED}, \texttt{DTW}, \texttt{cDTW} and \texttt{KAD$_2$} ($L=7$) it inflates less on at least $115$ of the $128$ datasets at every $\varepsilon$ ($p_{\text{Holm}} < 10^{-17}$). In the median dataset its inflation at $\varepsilon = 0.10$ is a little over half that of Manhattan and two fifths of that of \texttt{ERP} ($0.69$ against $1.22$ and $1.66$), a quarter of that of \texttt{MSM}, and about a fifth of that of \texttt{DTW} and \texttt{cDTW}. The tuned \texttt{KAD$_1$} behaves almost identically ($0.71$ at $\varepsilon = 0.10$). \texttt{KAD$_2$} sits between the squared-base and the absolute-base measures, and its inflation grows with $\varepsilon$ more slowly than that of Manhattan: with $L=7$ it is lower than Manhattan's on $48$, $70$ and $96$ of the $128$ datasets at $\varepsilon = 0.05$, $0.10$ and $0.20$. The bounded influence of \texttt{LCSS} and \texttt{EDR} keeps their inflation lower still, on most datasets: \texttt{EDR} inflates less than \texttt{KAD$_1$} ($L=7$) on $102$ datasets and \texttt{LCSS} on $97$ at $\varepsilon = 0.10$ ($p_{\text{Holm}} < 10^{-4}$), since each outlier adds at most one mismatch, whereas in \texttt{KAD$_1$} it still adds a fraction $c_L$ of its size. \texttt{Straw-med} inflates least of all ($0.04$ at $\varepsilon = 0.10$), and \texttt{Straw-mean} about as much as \texttt{KAD$_1$} ($0.77$).

	\subsection{Nearest-Neighbour Preservation}\label{sec:scenario-nn}

	The previous two scenarios measure how much a distance changes. This scenario asks whether the change impacts a decision. A nearest-neighbour classifier or a clustering step does not use the value of a distance, only which of two candidates is closer, so outliers matter only when they reverse such an ordering. The test is built on triplets of series in four steps.

	\begin{enumerate}
		\item \textbf{Triplet construction.} Each triplet $(\mathbf{x}, \mathbf{y}, \mathbf{z})$ consists of an anchor $\mathbf{x}$, a positive $\mathbf{y}$ from the same class as $\mathbf{x}$, and a negative $\mathbf{z}$ from a different class, drawn at random from the test series of the dataset.
		\item \textbf{Clean ordering.} A triplet is kept only if the clean ordering $\mathcal{D}(\mathbf{x},\mathbf{y}) < \mathcal{D}(\mathbf{x},\mathbf{z})$ holds for \emph{every} measure, otherwise it is discarded and a new one is drawn, up to $800$ draws. All measures are therefore evaluated on the same triplets, each of which every measure ranks correctly before contamination. $126$ of the $128$ datasets reached $40$ triplets, after a median of $88$ draws. The other two, \textit{ShapeletSim} and \textit{SmallKitchenAppliances}, contribute the $39$ and $37$ triplets found within the draw limit.
		\item \textbf{Contamination of the positive.} A fraction $\varepsilon \in \{0.01, 0.02, 0.05, 0.10, 0.20\}$ of the points of $\mathbf{y}$ receives outliers of $6$ standard deviations, giving $\mathbf{y}_\varepsilon$, while $\mathbf{x}$ and $\mathbf{z}$ stay clean. Contaminating the \emph{closer} series is the adversarial choice: every outlier pushes $\mathbf{y}$ away from $\mathbf{x}$, so the clean margin $\mathcal{D}(\mathbf{x},\mathbf{z}) - \mathcal{D}(\mathbf{x},\mathbf{y})$ is the budget the contamination has to exhaust before the ordering flips.
		\item \textbf{Outcome.} For each triplet and each $\varepsilon$ we record whether the ordering survives, $\mathbb{I}\{\mathcal{D}(\mathbf{x},\mathbf{y}_\varepsilon) < \mathcal{D}(\mathbf{x},\mathbf{z})\}$. The \emph{preservation rate} of a dataset is the mean of this indicator over its triplets, and the area under the preservation curve (AUC) summarises the whole sweep in one number. It is the average preservation rate over $\varepsilon \in [0, 0.20]$, computed by the trapezoid rule on the contamination levels $0, 0.01, 0.02, 0.05, 0.10, 0.20$, with the rate at $\varepsilon = 0$ equal to $1$ if no ordering is ever reversed and $0$ if all are reversed immediately.
	\end{enumerate}

\begin{figure*}[!ht]
		\centering
		\includegraphics[width=\linewidth]{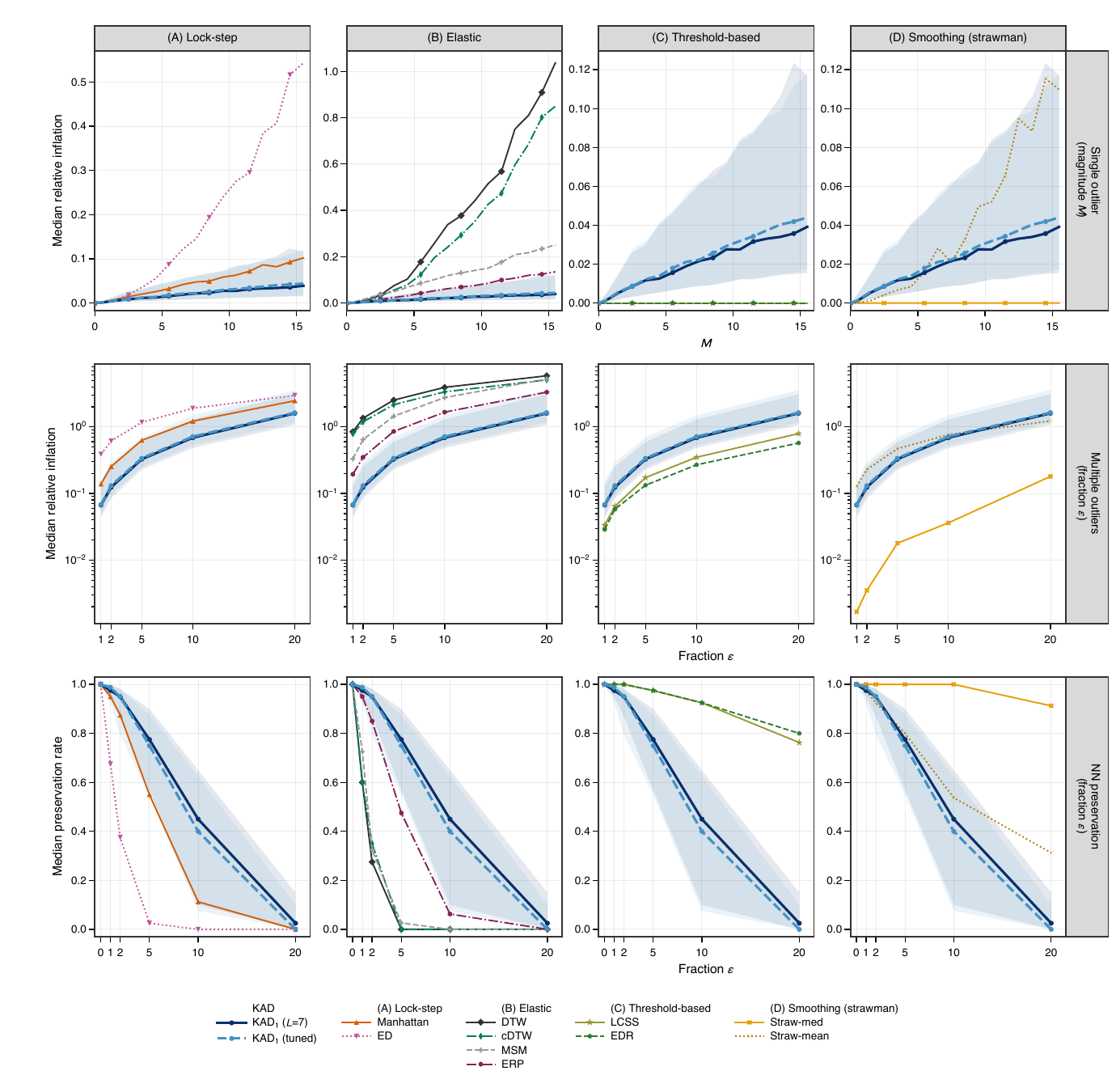}
		\caption{Median relative inflation (top and middle rows [logarithmic $y$ axis in the middle row]) and median preservation rate (bottom row) across datasets, as a function of the outlier magnitude $M$ (top row) or of the outlier fraction $\varepsilon$ (middle and bottom rows), for (A) lock-step, (B) elastic, (C) threshold-based and (D) smoothing measures. The $y$ scale of the top row is set independently in each panel. Shaded band is a interquartile range across datasets of \texttt{KAD$_1$} with $L=7$.}
		\label{fig:scenarios}
	\end{figure*}

	A measure preserves the ordering when the inflation caused by the outliers stays small relative to the clean margin, so this scenario combines the inflation of Section~\ref{sec:scenario-multipoint} with a measure's ability to separate the classes in the first place. The joint filter of step 2 favours triplets that are easy for every measure. As a check, we also apply the filter separately to each measure, so that each one is evaluated on the triplets it orders correctly when clean. This gives lower rates for every measure (median AUC of \texttt{KAD$_1$} ($L=7$) $0.40$ instead of $0.50$, of \texttt{EDR} $0.85$ instead of $0.91$; the Supplementary Material). Table~\ref{tab:scenario-nn} reports the preservation rate at $\varepsilon = 0.05$, $0.10$, $0.20$ and the AUC across the $128$ datasets, with measures sorted in decreasing order of AUC (higher is more resistant), and Figure~\ref{fig:scenarios} (bottom row) traces the full preservation curve.

	\begin{table*}[!ht]
	\centering
	\caption{Median values (IQR between square brackets) of the per-dataset mean preservation rate over $40$ triplets for outlier fraction $\varepsilon \in \{0.05, 0.10, 0.20\}$, and area under the preservation curve (AUC), on $128$ UCR datasets (z-normalised series).\label{tab:scenario-nn}}
	\small\setlength{\tabcolsep}{4pt}
	\begin{tabular}{lcccc}
	\toprule
	 & \multicolumn{3}{c}{Outlier fraction} &  \\
	\cmidrule{2-4}
	Measure & $\varepsilon=0.05$ & $\varepsilon=0.10$ & $\varepsilon=0.20$ & AUC \\
	\midrule
	\texttt{Straw-med} & 1.00 [0.93, 1.00] & 1.00 [0.80, 1.00] & 0.91 [0.35, 1.00] & 0.97 [0.74, 1.00] \\
	\texttt{EDR} & 0.97 [0.93, 1.00] & 0.93 [0.82, 0.97] & 0.80 [0.57, 0.90] & 0.91 [0.81, 0.96] \\
	\texttt{LCSS} & 0.97 [0.93, 1.00] & 0.93 [0.77, 0.97] & 0.76 [0.44, 0.90] & 0.90 [0.77, 0.96] \\
	\texttt{Straw-mean} & 0.80 [0.07, 0.97] & 0.54 [0.00, 0.93] & 0.31 [0.00, 0.82] & 0.60 [0.12, 0.92] \\
	\texttt{KAD$_1$} ($L{=}7$) & 0.78 [0.57, 0.90] & 0.45 [0.10, 0.65] & 0.03 [0.00, 0.15] & 0.50 [0.30, 0.63] \\
	\texttt{KAD$_1$} (tuned) & 0.75 [0.55, 0.88] & 0.40 [0.07, 0.62] & 0.00 [0.00, 0.10] & 0.47 [0.29, 0.61] \\
	Manhattan ($L_1$) & 0.55 [0.17, 0.75] & 0.11 [0.00, 0.31] & 0.00 [0.00, 0.00] & 0.31 [0.17, 0.42] \\
	\texttt{ERP} & 0.47 [0.09, 0.72] & 0.06 [0.00, 0.30] & 0.00 [0.00, 0.00] & 0.28 [0.14, 0.43] \\
	\texttt{KAD$_2$} ($L{=}7$) & 0.33 [0.05, 0.60] & 0.03 [0.00, 0.18] & 0.00 [0.00, 0.00] & 0.22 [0.10, 0.35] \\
	\texttt{KAD$_2$} (tuned) & 0.30 [0.03, 0.61] & 0.00 [0.00, 0.08] & 0.00 [0.00, 0.00] & 0.20 [0.07, 0.32] \\
	\texttt{MSM} & 0.03 [0.00, 0.45] & 0.00 [0.00, 0.03] & 0.00 [0.00, 0.00] & 0.10 [0.04, 0.26] \\
	\texttt{ED} & 0.03 [0.00, 0.13] & 0.00 [0.00, 0.00] & 0.00 [0.00, 0.00] & 0.10 [0.04, 0.15] \\
	\texttt{cDTW} & 0.00 [0.00, 0.15] & 0.00 [0.00, 0.00] & 0.00 [0.00, 0.00] & 0.10 [0.03, 0.16] \\
	\texttt{DTW} & 0.00 [0.00, 0.07] & 0.00 [0.00, 0.00] & 0.00 [0.00, 0.00] & 0.09 [0.04, 0.15] \\
	\bottomrule
	\end{tabular}
	\end{table*}

	The measures differ in preservation at every fraction and in AUC (Friedman $p < 10^{-250}$). \texttt{KAD$_1$} ($L=7$) keeps a median of $78\%$ of the orderings at $\varepsilon=0.05$ and $45\%$ at $\varepsilon=0.10$, where Manhattan keeps $11\%$, \texttt{ERP} $6\%$, \texttt{KAD$_2$} ($L=7$) $3\%$, and \texttt{MSM}, \texttt{ED}, \texttt{DTW} and \texttt{cDTW} none. The tuned \texttt{KAD$_1$} keeps $40\%$. Its preservation AUC is higher than that of Manhattan, \texttt{ERP}, \texttt{MSM}, \texttt{ED}, \texttt{DTW}, \texttt{cDTW} and both versions of \texttt{KAD$_2$} on at least $126$ of the $128$ datasets ($p_{\text{Holm}} < 10^{-20}$), and higher than that of the tuned \texttt{KAD$_1$} on $57$ datasets and lower on $50$ ($p_{\text{Holm}} = 0.003$). By $\varepsilon = 0.20$ every accumulating measure except \texttt{Straw-mean}, \texttt{KAD$_1$} included, has lost nearly all orderings in the median dataset: real classes are close to one another, so the clean margin is small and a few outliers exhaust it. \texttt{DTW}, \texttt{cDTW} and \texttt{MSM} fail at least as early as \texttt{ED}: the outliers inflate their distances more than they inflate \texttt{ED} (Table~\ref{tab:scenario-multipoint}), and warping may narrow the clean margin as well, since the alignment that brings $\mathbf{x}$ close to the positive can bring it close to the negative too. \texttt{LCSS} and \texttt{EDR} keep most orderings throughout, with AUCs of $0.90$ and $0.91$, higher than that of \texttt{KAD$_1$} ($L=7$) on $124$ and $122$ datasets ($p_{\text{Holm}} < 10^{-20}$), in line with their bounded inflation, and \texttt{Straw-med} keeps more still (AUC $0.97$).

	Figure~\ref{fig:scenarios} shows how the relative inflation and the nearest-neighbour preservation rate vary with the outlier magnitude $M$ and with the outlier fraction $\varepsilon$, grouped by measure family. The top row shows median relative inflation $\Delta\mathcal{D}/\mathcal{D}(\mathbf{x},\mathbf{y})$ against the magnitude $M$ of a single outlier. Middle row: relative inflation against the fraction $\varepsilon$ of outlying points (logarithmic axis). Bottom row: preservation rate, the fraction of triplets whose clean nearest-neighbour ordering survives, against $\varepsilon$. The two versions of \texttt{KAD$_1$} (window $L=7$ and tuned) are repeated in every column. Lines are medians across datasets and the shaded band is the interquartile range across datasets of \texttt{KAD$_1$} with $L=7$. To keep the focus on \texttt{KAD$_1$} and to make the panels easier to read, \texttt{KAD$_2$} is omitted from the figure.

	\subsection{Nearest-Neighbour Classification under Contamination}\label{sec:ucr-1nn}

	The scenarios above measure distances. In practice a measure is judged by what a method built on it decides. We therefore evaluate 1-NN classification on the same $128$ UCR datasets, using their standard training and test splits, with clean training data and contaminated test series. This corresponds to a clean reference set against which newly observed, possibly corrupted, series are classified.

	\vspace{5pt}
	\noindent\textbf{Design.} All series are z-normalised. The parameters of every measure, here and for the tuned versions in Sections~\ref{sec:scenario-single}--\ref{sec:scenario-nn}, are selected by leave-one-out 1-NN accuracy on the \emph{clean} training split:
	\begin{itemize}
		\item \texttt{DTW}: the window, over $0$--$20\%$ of the length.
		\item \texttt{KAD$_1$} and \texttt{KAD$_2$} (tuned), \texttt{Straw-med} and \texttt{Straw-mean}: the window $L$, over $\{0, 1, 2, 3, 5, 7\}$ and $2\%$, $5\%$ and $10\%$ of the series length, capped at $15$ and at $\lfloor n/4 \rfloor$. For \texttt{KAD}, with the equal kernel and the diamond support fixed.
		\item \texttt{cDTW}: the band, over the same grid of $L$.
		\item \texttt{MSM}, \texttt{ERP}, \texttt{LCSS} and \texttt{EDR}: their parameters over standard grids.
	\end{itemize}
	\texttt{KAD$_1$} and \texttt{KAD$_2$} with $L=7$, which have no parameters to tune, are evaluated on the same contaminated sets. The grids and the selected values for every dataset are in the Supplementary Material.

	Different configurations can reach the same highest leave-one-out accuracy. Among them we choose, for \texttt{KAD}, \texttt{cDTW} and the smoothing baselines, the largest window, and, for the other measures, the first setting of the grid (for \texttt{DTW}, the smallest window). The rule for \texttt{KAD} follows from the purpose of the experiment, which is to test the framework: the window is the neighbourhood over which \texttt{KAD} averages, and by Proposition~\ref{prop:resistance} its attenuation of an outlier, $c_L = \Theta(1/L)$, strengthens as the window grows, so among configurations that are equally accurate on the clean training data the largest window is the one that relies most on the neighbourhood averaging the framework proposes. The same rule is applied to the other windowed measures, \texttt{cDTW} and the smoothing baselines, so that each also receives the widest neighbourhood consistent with its best clean accuracy. The rule was fixed before the experiments were run, and it does not affect \texttt{KAD$_1$} and \texttt{KAD$_2$} with $L=7$, which have no window to tune. For each $\varepsilon \in \{0.05, 0.10, 0.20\}$, a fraction $\varepsilon$ of the points of every test series receives $\pm 6$ standard deviations, and the experiment is repeated with $5$ independent contaminations whose accuracies are averaged. Every measure sees the same contaminated test sets. The primary outcome is the relative accuracy drop $(\mathrm{acc}_0 - \mathrm{acc}_\varepsilon)/\mathrm{acc}_0$, which isolates resistance from clean accuracy. The statistics are as in the scenarios, with datasets as the unit of analysis. Table~\ref{tab:ucr-1nn} reports the clean 1-NN accuracy and its relative drop under contamination across the datasets, with measures sorted in increasing order of relative drop (lower is more resistant).

	\begin{table}[!ht]
	\centering
	\caption{Mean test accuracy and mean relative accuracy drop (\%) at $\varepsilon = 0.05$, $0.10$, $0.20$ for 1-NN classification on 128 UCR datasets (z-normalised series).\label{tab:ucr-1nn}}
	\small
	\begin{tabular}{lcccc}
	\toprule
	 &  & \multicolumn{3}{c}{Outlier fraction} \\
	\cmidrule{3-5}
	Measure & Accuracy & $\varepsilon = 0.05$ & $\varepsilon = 0.10$ & $\varepsilon = 0.20$ \\
	\midrule
	\texttt{KAD$_1$} ($L{=}7$) & 0.700 & -0.1 & 0.0 & 0.0 \\
	\texttt{EDR} & 0.741 & 0.0 & 0.1 & 0.4 \\
	\texttt{KAD$_1$} (tuned) & 0.704 & 0.1 & 0.2 & 0.5 \\
	Manhattan ($L_1$) & 0.702 & 0.1 & 0.4 & 1.0 \\
	\texttt{LCSS} & 0.739 & 0.8 & 2.3 & 4.6 \\
	\texttt{MSM} & 0.757 & 1.3 & 2.3 & 5.5 \\
	\texttt{KAD$_2$} ($L{=}7$) & 0.689 & 1.3 & 2.8 & 5.5 \\
	\texttt{ERP} & 0.752 & 0.6 & 1.9 & 6.4 \\
	\texttt{KAD$_2$} (tuned) & 0.694 & 3.7 & 5.9 & 9.2 \\
	\texttt{Straw-med} & 0.704 & 5.1 & 7.1 & 10.6 \\
	\texttt{ED} & 0.686 & 11.7 & 16.3 & 21.4 \\
	\texttt{Straw-mean} & 0.708 & 13.5 & 18.5 & 24.2 \\
	\texttt{cDTW} & 0.744 & 19.9 & 28.3 & 36.2 \\
	\texttt{DTW} & 0.748 & 21.0 & 30.2 & 38.7 \\
	\bottomrule
	\end{tabular}
	\end{table}

	\noindent\textbf{Results.} \texttt{KAD$_1$} ($L=7$) has the smallest mean relative drop at every $\varepsilon$, with drops of $-0.1\%$, $0.0\%$ and $0.0\%$ at $\varepsilon = 0.05$, $0.10$ and $0.20$, so contamination does not lower its accuracy on average, and it has the best mean rank of the drop at every $\varepsilon$. The negative drop, i.e., a slightly higher accuracy on contaminated series, is small and we do not interpret it. The Holm-adjusted Wilcoxon tests of \texttt{KAD$_1$} ($L=7$) against the other measures, listed in Table~\ref{tab:ucr-kad1-tests}, separate five groups:
	\begin{itemize}
		\item Against \texttt{DTW}, \texttt{cDTW}, \texttt{ED}, both versions of \texttt{KAD$_2$} and both smoothing baselines, it has a significantly smaller drop at every $\varepsilon$ ($p_{\text{Holm}} \le 0.004$). \texttt{DTW} and \texttt{cDTW} lose $28$--$30\%$ of their accuracy at $\varepsilon = 0.10$.
		\item Against \texttt{ERP} and \texttt{LCSS} the difference is not significant at $\varepsilon = 0.05$ and becomes significant at $\varepsilon = 0.10$ ($p_{\text{Holm}} \le 0.030$) and $\varepsilon = 0.20$ ($p_{\text{Holm}} < 0.001$).
		\item Against Manhattan and \texttt{MSM} it is significant only at $\varepsilon = 0.20$ ($p_{\text{Holm}} < 0.001$).
		\item Against the tuned \texttt{KAD$_1$}, whose drop is $0.1\%$, $0.2\%$ and $0.5\%$, it is significant only at $\varepsilon = 0.20$ ($p_{\text{Holm}} = 0.039$).
		\item Against \texttt{EDR} it is never significant ($p_{\text{Holm}} \ge 0.080$).
	\end{itemize}

	On clean data \texttt{KAD$_1$} ($L=7$) is as accurate as the Manhattan distance ($0.700$ against $0.702$, $p_{\text{Holm}} = 0.12$) and the smoothing baselines ($0.704$ and $0.708$, $p_{\text{Holm}} = 0.83$), and more accurate than \texttt{ED} ($0.686$, $p_{\text{Holm}} = 0.038$) and \texttt{KAD$_2$} with $L=7$ ($0.689$, $p_{\text{Holm}} = 0.047$). It is less accurate than the tuned \texttt{KAD$_1$} ($0.704$, $p_{\text{Holm}} = 0.002$), the elastic measures ($0.744$--$0.757$) and the threshold-based measures ($0.739$ and $0.741$) ($p_{\text{Holm}} < 0.001$). Leave-one-out tuning of \texttt{KAD$_1$} ended in a tie in $69$ of the $128$ datasets. The tie-breaking rule resolved these towards the largest window, the most resistant configuration according to Proposition~\ref{prop:resistance}, so in these datasets the tuned version reflects this choice more than the training data; we therefore report the fixed window $L=7$ as the primary version.

	\begin{table*}[!ht]
	\centering
	\caption{Wins ($a$), ties ($b$) and losses ($c$) of \texttt{KAD$_1$} ($L=7$) against each other measure in 1-NN classification on $128$ UCR datasets (z-normalised series), for accuracy and for the relative accuracy drop at each $\varepsilon$. Each cell gives $a$--$b$--$c$ ($p$), the number of datasets on which \texttt{KAD$_1$} ($L=7$) is better (higher accuracy, or smaller drop), equal, or worse, and the Holm-adjusted $p$-value of a two-sided Wilcoxon signed-rank test over the $13$ rows of the column.\label{tab:ucr-kad1-tests}}
	\footnotesize\setlength{\tabcolsep}{3pt}
	\begin{tabular}{lrrrr}
	\toprule
	 &  & \multicolumn{3}{c}{Outlier fraction} \\
	\cmidrule{3-5}
	Measure & Accuracy & $\varepsilon = 0.05$ & $\varepsilon = 0.10$ & $\varepsilon = 0.20$ \\
	\midrule
	\texttt{EDR} & 39--4--85 ($<0.001$) & 71--2--55 (0.28) & 64--3--61 (0.61) & 74--3--51 (0.080) \\
	\texttt{KAD$_1$} (tuned) & 26--43--59 (0.002) & 63--22--43 (0.23) & 57--28--43 (0.27) & 61--26--41 (0.039) \\
	Manhattan ($L_1$) & 38--30--60 (0.12) & 63--10--55 (0.28) & 77--5--46 (0.066) & 80--3--45 ($<0.001$) \\
	\texttt{LCSS} & 38--3--87 ($<0.001$) & 72--0--56 (0.22) & 75--1--52 (0.030) & 91--1--36 ($<0.001$) \\
	\texttt{MSM} & 20--12--96 ($<0.001$) & 72--2--54 (0.23) & 69--1--58 (0.18) & 84--0--44 ($<0.001$) \\
	\texttt{KAD$_2$} ($L{=}7$) & 72--8--48 (0.047) & 82--2--44 (0.004) & 85--1--42 ($<0.001$) & 100--0--28 ($<0.001$) \\
	\texttt{ERP} & 24--6--98 ($<0.001$) & 73--2--53 (0.23) & 80--2--46 (0.003) & 101--0--27 ($<0.001$) \\
	\texttt{KAD$_2$} (tuned) & 72--6--50 (0.10) & 83--2--43 ($<0.001$) & 79--2--47 ($<0.001$) & 99--1--28 ($<0.001$) \\
	\texttt{Straw-med} & 69--3--56 (0.83) & 82--2--44 ($<0.001$) & 91--1--36 ($<0.001$) & 102--1--25 ($<0.001$) \\
	\texttt{ED} & 72--6--50 (0.038) & 114--1--13 ($<0.001$) & 118--0--10 ($<0.001$) & 122--0--6 ($<0.001$) \\
	\texttt{Straw-mean} & 60--14--54 (0.83) & 116--0--12 ($<0.001$) & 116--0--12 ($<0.001$) & 120--0--8 ($<0.001$) \\
	\texttt{cDTW} & 25--6--97 ($<0.001$) & 118--0--10 ($<0.001$) & 120--1--7 ($<0.001$) & 126--0--2 ($<0.001$) \\
	\texttt{DTW} & 24--3--101 ($<0.001$) & 119--0--9 ($<0.001$) & 123--0--5 ($<0.001$) & 126--0--2 ($<0.001$) \\
	\bottomrule
	\end{tabular}
	\end{table*}

	\subsection{Smoothing before Comparing}\label{sec:strawman}

	A natural objection to \texttt{KAD} is that a resistant distance could be obtained more simply, by removing outliers with a moving median or mean and then comparing the smoothed series in lock-step. The smoothing baselines test this, with the same neighbourhood as \texttt{KAD} and their window tuned in the same way, and the answer differs between the scenarios and classification.

	In the scenarios, \texttt{Straw-med} is the most resistant measure of the study. A moving median removes an isolated outlier altogether, so its slope is $0$ and its inflation at $\varepsilon = 0.10$ is $0.04$ in the median dataset, and it keeps the nearest-neighbour ordering in nearly every triplet (AUC $0.97$). It does better than \texttt{KAD$_1$} ($L=7$) on $113$ datasets in slope, $109$ in inflation at $\varepsilon = 0.10$ and $110$ in AUC ($p_{\text{Holm}} < 10^{-6}$). The moving mean only spreads an outlier over the window: \texttt{Straw-mean} inflates about as much as \texttt{KAD$_1$} and preserves the ordering somewhat more often (AUC $0.60$ against $0.50$).

	In classification the order reverses. \texttt{Straw-med} loses $5.1\%$, $7.1\%$ and $10.6\%$ of its accuracy at $\varepsilon = 0.05$, $0.10$ and $0.20$ and \texttt{Straw-mean} $13.5\%$, $18.5\%$ and $24.2\%$, and \texttt{KAD$_1$} ($L=7$) has a smaller drop than both at every $\varepsilon$, on between $82$ and $120$ of the $128$ datasets ($p_{\text{Holm}} < 0.001$), at the same clean accuracy (Table~\ref{tab:ucr-kad1-tests}). Our experiments do not fully explain why the two settings disagree. Part of the difference comes from tuning: the window of the smoothing baselines is selected on clean training series, where smoothing has nothing to remove, and in $17$ datasets the selected window of \texttt{Straw-med} is $L = 0$, i.e.\ plain \texttt{ED}. Under bursts of consecutive outliers, which a moving median cannot remove, the gap widens further (Section~\ref{sec:sensitivity}). \texttt{KAD} depends on no such choice: its attenuation of an outlier is set by the window alone (Proposition~\ref{prop:resistance}), whatever the training data contain. Smoothing before comparing is therefore a strong defence against isolated spikes when the distance itself is the object of interest, but it did not carry over to classification, where \texttt{KAD$_1$} was the more resistant of the two.

	\subsection{Other Contamination Types and Raw Series}\label{sec:sensitivity}
	
	We repeated the classification experiment under three other contamination types on all $128$ datasets (spikes of $3$ standard deviations, bursts of $5$ consecutive points, and spikes in both the training and the test series) and on the series as distributed for the $38$ datasets that are not distributed z-normalised (Supplementary Material, Sections~S5 and~S6). Under the three contamination types the ordering of the measures changed little (Spearman correlation between $0.82$ and $0.99$ with that of Table~\ref{tab:ucr-1nn}, on raw series the ordering by drop was less stable, $0.39$ to $0.71$), and \texttt{KAD$_1$} ($L=7$) kept the smallest or a statistically indistinguishable drop in every setting but one: when the training series are contaminated too, \texttt{EDR} and \texttt{LCSS} have a smaller drop at $\varepsilon \ge 0.10$ ($p_{\text{Holm}} < 0.001$). Under bursts, \texttt{Straw-med} lost $18.6\%$ of its accuracy at $\varepsilon = 0.10$, against $0.5\%$ for \texttt{KAD$_1$} ($L=7$).
	
	\section{Discussion}\label{sec:discussion}

	On the $128$ datasets of the UCR archive, the three scenarios and the classification experiment agree on the ordering of the lock-step, elastic and \texttt{KAD} measures. Among the lock-step, elastic and \texttt{KAD} measures, which accumulate differences and so respond continuously to the size of a deviation, \texttt{KAD} has the smallest single-outlier slopes and \texttt{KAD$_1$} ($L=7$) is the most resistant on every other outcome: its response to a single outlier grows at about a third of the Manhattan distance's rate, it keeps the nearest-neighbour ordering far more often than the lock-step and elastic measures, and its 1-NN accuracy does not fall under contamination (Tables~\ref{tab:scenario-single-ratio}--\ref{tab:ucr-1nn}).

	Comparing the rows of Table~\ref{tab:scenario-single-ratio} in pairs separates two sources of this resistance. Between the two lock-step rows, \texttt{ED} to Manhattan, the median inflation caused by a single outlier of $16$ standard deviations falls from $0.59$ to $0.10$ times the clean distance: absolute differences let a gross deviation enter the sum linearly rather than quadratically. Holding the base fixed and moving from lock-step to windowed, i.e.\ \texttt{ED} to \texttt{KAD$_2$} and Manhattan to \texttt{KAD$_1$}, cuts the same inflation from $0.59$ to $0.20$ and from $0.10$ to $0.04$, and the slope from $0.67$ to $0.22$ and from $1$ to $0.33$. Resistance is therefore \emph{two-fold}: the base-norm exponent $p$ sets the order in which a lone deviation enters the score ($M^p$), while the neighbourhood average reduces its coefficient by $c_L = \Theta(1/L)$. \texttt{KAD$_2$} pulls only the second lever, while \texttt{KAD$_1$} pulls both.

	The second lever depends on how the neighbourhood is used, not only on reading one. The elastic measures also look beyond the reference pair, but they \emph{select} an alignment through the neighbourhood, whereas \texttt{KAD} \emph{averages} it under fixed kernel weights. Selection does not remove an outlier, which must still be matched: \texttt{MSM} and \texttt{ERP} respond to it as the Manhattan distance does, and \texttt{DTW} and \texttt{cDTW} respond as \texttt{ED} does. Selection may also narrow the margin between series of different classes, which would explain why \texttt{DTW} and \texttt{cDTW} keep almost no nearest-neighbour orderings beyond $\varepsilon = 0.05$ (Table~\ref{tab:scenario-nn}) and lose $28$--$30\%$ of their 1-NN accuracy at $\varepsilon = 0.10$ (Table~\ref{tab:ucr-1nn}). This is the elastic issue described geometrically in Section~\ref{sec:kad}: searching the neighbourhood for its lowest point lets one coincidental match mask real divergence.

	Even so, \texttt{KAD} is not the most resistant measure in this study. Two kinds of measure did better in part of it, each by discarding information that \texttt{KAD} keeps. The threshold-based \texttt{LCSS} and \texttt{EDR} are more resistant at the level of the distance, because once an outlier exceeds their tolerance $\tau$ it counts as a single mismatch whatever its size: their influence is bounded rather than reduced, their slope is $0$ in every dataset, and their preservation AUC is $0.90$ and $0.91$ against $0.50$ for \texttt{KAD$_1$} ($L=7$). In classification, \texttt{EDR} does not differ significantly from \texttt{KAD$_1$} ($L=7$) in the accuracy drop at any $\varepsilon$ (Table~\ref{tab:ucr-kad1-tests}) and is more accurate on clean data, and both threshold-based measures are clearly more resistant when the training series are contaminated too (Section~\ref{sec:sensitivity}). This resistance rests on a tolerance that has to be set in the units of the data, and it comes from discarding the magnitude of every deviation larger than $\tau$, outlier or not.

	Smoothing the series before comparing them discards information in another way. A moving median removes an isolated outlier altogether, together with any other short feature of the series, and in the three scenarios \texttt{Straw-med} is more resistant than every other measure, \texttt{KAD$_1$} included (Section~\ref{sec:strawman}). This advantage did not carry over to classification: \texttt{Straw-med} lost $7\%$ of its accuracy at $\varepsilon = 0.10$ with isolated spikes and $19\%$ with bursts, against none and $0.5\%$ for \texttt{KAD$_1$} ($L=7$). Its resistance depends on the outliers being isolated and on a window chosen on clean data, without seeing the outliers it is meant to remove.

	\texttt{KAD$_1$} needs neither a threshold nor a separate smoothing step. It keeps the magnitude information of the Manhattan distance, which it reproduces at $L=0$, attenuates outliers at a rate that Proposition~\ref{prop:resistance} gives in closed form, and in our experiments kept that resistance whether the outliers were isolated or came in bursts.

	The price of this resistance seems to be clean accuracy. \texttt{KAD$_1$} ($L=7$) is as accurate as the Manhattan distance, which it generalises ($0.700$ against $0.702$), but less accurate than the elastic measures ($0.744$--$0.757$) and the threshold-based ones ($0.739$ and $0.741$) on the 128 UCR datasets. Tuning the window by leave-one-out accuracy raises its accuracy only slightly ($0.704$) and does not improve resistance (median inflation at $\varepsilon = 0.10$ of $0.71$ against $0.69$), so the accuracy cost does not look like an artefact of the fixed window. Proposition~\ref{prop:resistance} implies that larger windows buy more resistance, since $c_L = \Theta(1/L)$, at a computational cost of $O(nL^2)$ (Section~\ref{sec:complexity}), the same trade-off that motivates banded and approximate variants of \texttt{DTW} \citep{Sakoe1978, Salvador2007}. However, we did not test this trade-off separately: Section~\ref{sec:resistance} fixes $L=7$, and the tuned versions, whose window exceeds $7$ on $57$ (\texttt{KAD$_1$}) and $63$ (\texttt{KAD$_2$}) of the $128$ datasets, are not more resistant than $L=7$ in the median.

	These results suggest where \texttt{KAD} is the appropriate choice. It suits comparisons in which the series are roughly aligned, occasional gross errors are expected in the series being compared, and the magnitude of genuine differences matters, so that a threshold-based measure would discard information and an elastic one would let outliers or coincidental alignments dominate. Typical cases are sensor or surveillance series compared against a reference or a model trajectory that they track closely but not perfectly in phase, where readings can be corrupted or missing and no tolerance can be fixed in advance. When the scale of the data is known and the magnitude of large deviations is irrelevant, or when the reference series are as contaminated as the new ones, \texttt{LCSS} or \texttt{EDR} are more resistant, while when the series are clean and differ mainly by phase, the elastic measures are more accurate. Because \texttt{KAD} reduces to the Manhattan distance and \texttt{ED} at $L=0$, it can also replace them wherever they are already used, with the window $L$ controlling how much resistance is added.

	The experiments test one instance of the framework, and the framework is deliberately more general. \texttt{KAD$_1$} and \texttt{KAD$_2$} use the symmetric diamond support with the equal kernel because it admits the closed-form guarantee of Proposition~\ref{prop:resistance} and recovers \texttt{ED} and Manhattan at $L=0$. Other choices are open: the misalignment mapping $\phi$ and its domain $\mathcal{D}_L$ (Table~\ref{tab:phi_mappings}) fix which lags are admissible, so a user can impose a causal structure, through the retrospective or unilateral mappings, when a leading or lagging relationship is known, and the kernel $\kappa_L$ (Table~\ref{tab:kernels}) independently controls how steeply admissible lags are down-weighted. The same admissibility rule handles missing data natively: an absent observation is excluded from $D^{(t)}$ and from its normalisation exactly like an out-of-range one, with no imputation step (Section~\ref{sec:conv}). The construction also yields a by-product. When two series are compared, the dampening ratio $\rho(t)=2r(t)/(d_{tt}+r(t))$ driving $S(t)$ (Section~\ref{sec:method}) is a candidate flag for a transient discrepancy, with no distributional assumptions: $\rho(t)<1$ marks an index whose difference the neighbourhood explains away, $\rho(t)\geq 1$ one it cannot. It needs no separate search, since it falls out of the distance already being computed. Whether it is a useful detector, compared with distance-based discord detectors \citep{Keogh2005, Yeh2016} and local-outlier methods \citep{Breunig2000, Blazquez2021}, remains to be tested.

	The evidence has limits. The outliers are injected into otherwise clean series, at known positions and with fixed sizes, so the experiments measure resistance to a known contamination rather than the effect of outliers that occur naturally. The class label stands in for the generating process, which is an approximation, since two series of one class can still differ in phase and shape. The classification experiment covers isolated spikes of two sizes and bursts in the test series, and spikes in both splits, while level shifts and other sustained departures were not studied. The orderings of the measures are stable to normalisation in the scenarios, and less so in the classification drop, although this check is informative only for the $38$ datasets that are not distributed z-normalised. Finally, the framework assumes both series to have the same length $n$ (Section~\ref{sec:framework}), unlike elastic measures such as \texttt{DTW}, which handle unequal lengths natively through their warping path. Series recorded at different sampling rates are therefore outside its scope as defined here, and incomplete datasets of the archive were used only through its adjusted versions, padded to equal length.

	\section{Conclusion}\label{sec:conclusions}

	This paper introduced the Convolutional Proximity Framework (CPF), a general construction for time series proximity measures that slides a lag-dependent kernel along the main diagonal of the cross-comparison matrix, scoring each time index by the agreement of its temporal neighbourhood rather than by a single pointwise comparison or a single optimal alignment. Its building blocks, the misalignment mapping $\phi$, the kernel $\kappa_L$, the aggregation operator $\mathcal{A}$, and the dampening function $h$, are free design choices, and we stated the conditions on each under which the resulting measure is a valid, symmetric dissimilarity computable in time linear in the series length. Boundary effects and missing observations are handled by the same admissibility rule, without padding or imputation.

	We instantiated CPF as the Kernel Attraction Distance (\texttt{KAD}), which dampens the pointwise term by the harmonic mean with its neighbourhood average and recovers the Euclidean and Manhattan distances exactly at $L=0$. For an isolated spike, \texttt{KAD} caps the contribution of every neighbouring index and attenuates the spike itself by a factor of order $L$ relative to the corresponding lock-step measure (Proposition~\ref{prop:resistance}). Experiments on all $128$ UCR datasets, with outliers injected into the series, confirmed this behaviour. Among the lock-step, elastic and \texttt{KAD} measures, \texttt{KAD$_1$} with window $L=7$ was the most resistant on every outcome but the single-outlier slope, where \texttt{KAD$_2$} ($0.22$) was lower: the slope of its response to a single gross error is a median $0.33$ against $1$ for Manhattan, its median inflation under a $0.10$ outlier fraction is a little over half that of Manhattan, it keeps $45\%$ of the nearest-neighbour orderings at a $0.10$ outlier fraction where \texttt{ED}, \texttt{DTW}, \texttt{cDTW} and \texttt{MSM} keep none, and its 1-NN accuracy does not fall under contamination, where \texttt{DTW} loses $30\%$ at the same level. \texttt{LCSS} and \texttt{EDR}, whose influence is bounded, are more resistant at the level of the distance and when the reference series are contaminated too, and \texttt{EDR} matches \texttt{KAD$_1$} in classification otherwise. Smoothing the series with a moving median before comparing them is more resistant still to isolated spikes, but it was not in classification, and least of all under bursts. \texttt{KAD$_1$} pays for its resistance with a clean accuracy equal to that of Manhattan and below that of the elastic and threshold-based measures. These results show that resistance arises from two separable sources: the base norm, which sets the order at which a deviation enters the distance, and the neighbourhood average, which dilutes it. Averaging the neighbourhood, rather than searching it for a best alignment as elastic measures do, is what prevents outliers from masking genuine divergence.

	\texttt{KAD} is one instance of the framework, chosen because it admits a closed-form resistance guarantee and contains the two most widely used lock-step distances, and the experiments test that instance, not the framework as a whole. We therefore offer CPF as a framework to be tested and extended. Each of its building blocks can be replaced while the conditions of Section~\ref{sec:properties} keep the result a valid, symmetric dissimilarity: other dampening functions $h$ could trade resistance against clean accuracy differently, decaying kernels and the causal or unilateral mappings could encode a known lag structure, and other aggregation operators could target disturbances other than transient outliers. The implementation, the results and the evaluation protocol released with this paper are meant to serve as a common test bed for such instances.
	
	Several directions also remain open for \texttt{KAD} itself. The resistance guarantee is proved only for the equal kernel on the diamond support, and extending it to decaying kernels and causal supports would broaden its reach. The empirical evaluation injects outliers into the series, and validation on naturally occurring outliers, such as comparing epidemiological model trajectories against surveillance observations, is the natural next step, together with a data-driven choice of the window $L$ that trades resistance against clean accuracy. Finally, the framework currently assumes series of equal length and sampling rate, and the dampening ratio $\rho(t)$ suggests a by-product outlier score whose detection performance remains to be assessed.
	\backmatter
	
	\bmhead{Acknowledgements}
	We thank the curators of the UCR Time Series Classification Archive \citep{UCRArchive2018, Dau2019}, Hoang Anh Dau, Eamonn Keogh and their colleagues, for assembling, documenting and maintaining it, and the many researchers who contributed its individual datasets. We are also grateful to the handling editor for detailed comments at a pre-review stage, which led to the evaluation on the full archive, the smoothing baselines and a substantially improved presentation.
	This work is funded by national funds through the FCT -- Funda\c{c}\~ao para a Ci\^encia e a Tecnologia, I.P., under the scope of the projects UID/00297/2025 (\url{https://doi.org/10.54499/UID/00297/2025}), UID/PRR/00297/2025 (\url{https://doi.org/10.54499/UID/PRR/00297/2025}), UID/PRR2/00297/2025 (\url{https://doi.org/10.54499/UID/PRR2/00297/2025}) (Center for Mathematics and Applications -- NOVA Math), and by the PhD scholarship 2024.00664.BDANA with DOI identifier \url{https://doi.org/10.54499/2024.00664.BDANA}. 
	
	\section*{Declarations}
	
	\begin{itemize}
		\item \textbf{Funding:} See Acknowledgements.
		\item \textbf{Conflict of interest/Competing interests:} The authors declare no conflicts of interest.
		\item \textbf{Ethics approval and consent to participate:} Not applicable.
		\item \textbf{Consent for publication:} Not applicable.
		\item \textbf{Data availability:} All datasets used in this study are from the UCR Time Series Classification Archive \citep{UCRArchive2018, Dau2019}, which is publicly available at \url{https://www.cs.ucr.edu/~eamonn/time_series_data_2018/}. The results of every experiment (per-dataset outputs of all measures), from which every table, figure and number of Section~\ref{sec:resistance} and of the Supplementary Material can be rebuilt, are deposited on Zenodo \citep{BritoResults2026}.
		\item \textbf{Materials availability:} Not applicable.
		\item \textbf{Use of generative AI:} Throughout this study, the authors used Claude Code (Anthropic), a large language model, to help write and review the code, the experiment pipelines and the scripts that produce the tables and figures, and to help edit parts of the text. All the code and text was reviewed and revised by the authors, who take full responsibility for the content of this article.
		\item \textbf{Code availability:} The implementation of CPF and \texttt{KAD}, and the code reproducing every experiment, table and figure of this paper, are available at \url{https://github.com/andrebrito0/kad-cpf-dev} (release \texttt{v2.0.1}), together with the analysis protocol, fixed before the experiments, and the dated record of the changes made while they ran.
		\item \textbf{Author contribution:} A.M.B.: conceptualisation, methodology, software, formal analysis, investigation, visualisation, writing original draft. N.K.: methodology, computational complexity assessment, writing-review and editing. P.P.: conceptualisation, methodology, supervision, writing-review and editing. R.B.: conceptualisation, methodology, supervision, writing-review and editing. All authors read and approved the final manuscript.
	\end{itemize}
	
	\bibliography{references}
	
	\newpage
	\begin{appendices}
		\section{Proof of Proposition~\ref{prop:resistance}(b): Spike Attenuation}\label{app:propb}
		
		\textbf{Setup.} Let $\mathbf{x},\mathbf{y}$ be a clean pair with no disturbance within $L$ of $t_0$, and inject a single additive spike of magnitude $M$ into $\mathbf{x}$ at $t_0$ alone, so that $x^\ast_{t_0} = x_{t_0}+M$ and $x^\ast_k = x_k$ for $k\neq t_0$. Take the weighted-sum operator $\mathcal{A}_\Sigma$ with the equal kernel on the diamond support $\mathcal{D}_L = \{(i,j):|i|+|j|\le L\}$, the base $d_{kq}=|x_k-y_q|^p$, and the dampening function $h_{\texttt{KAD}}(a,b) = \dfrac{2ab}{a+b}$. Write $S^\ast(t)$ for the local scores after injection.
		
		\vspace{5pt}
		\textbf{Step 1: Affected cells.} At reference index $t_0$, the local submatrix entries are $d^\ast_{t_0+i,\,t_0+j} = |x^\ast_{t_0+i}-y_{t_0+j}|^p$ for $(i,j)\in\mathcal{D}_L$. This entry involves the spiked observation $x^\ast_{t_0}$ when $i =0$. Since the spike is confined to $\mathbf{x}$ at a single index, no other row is affected. Within the diamond, row $i=0$ admits every $j$ with $|j|\le L$, so this row consists of $2L+1$ cells.
		
		\vspace{5pt}
		\textbf{Step 2: The normalisation constant.} With the equal diamond kernel, every admissible cell in $\mathcal{D}_L$ carries weight $1$, so $f\bigl(K_L^{(t_0)}\bigr) = \|K_L^{(t_0)}\|_1 = |\mathcal{D}_L|$, the number of admissible cells. For a fixed row offset $i$ with $|i|\le L$, the diamond condition $|i|+|j|\le L$ restricts $j$ to $|j|\le L-|i|$, giving $2(L-|i|)+1$ admissible columns. Summing this triangular taper over $i=-L,\dots,L$ gives
		\begin{equation*}
			|\mathcal{D}_L| = \sum_{i=-L}^{L}\bigl[2(L-|i|)+1\bigr] = (2L+1)^2 - 2L(L+1) = 2L^2+2L+1,
		\end{equation*}
		so $f\bigl(K_L^{(t_0)}\bigr) = 2L^2+2L+1$ (assuming $t_0$ is far enough from the series boundary that no truncation occurs).
		Geometrically, the rows taper symmetrically from width $2L+1$ at $i=0$ to width $1$ at $i=\pm L$. Summing this triangular taper gives the quadratic $2L^2+2L+1$, in contrast to the $(2L+1)^2$ cardinality of the full square window $\{-L,\dots,L\}^2$.
		
		\vspace{5pt}
		\textbf{Step 3: The neighbourhood score $r(t_0)$.} By definition,
		\begin{align*}
			r(t_0) &= \frac{1}{|\mathcal{D}_L|}\sum_{(i,j)\in\mathcal{D}_L} d^\ast_{t_0+i,\,t_0+j} \\
			&= \frac{1}{2L^2+2L+1}\left[\sum_{j=-L}^{L} |x_{t_0}+M-y_{t_0+j}|^p \;+\; \sum_{\substack{(i,j)\in\mathcal{D}_L \\ i\neq 0}} d_{t_0+i,\,t_0+j}\right].
		\end{align*}
		The first sum has $2L+1$ terms, each of the form $|M + (x_{t_0}-y_{t_0+j})|^p$. As $M\to\infty$ every such term is $M^p(1+o(1))$, so the first sum is $(2L+1)\,M^p\,(1+o(1))$. The second sum has $|\mathcal{D}_L|-(2L+1) = 2L^2$ terms, none depending on $M$, so it is a fixed $O(1)$ quantity that becomes negligible relative to $M^p$ as $M\to\infty$. Thus,
		\begin{equation*}
			r(t_0) = \frac{(2L+1)\,M^p}{2L^2+2L+1}\,(1+o(1)) = \gamma_L\,M^p\,(1+o(1)), \qquad \gamma_L := \frac{2L+1}{2L^2+2L+1}.
		\end{equation*}
		
		\vspace{5pt}
		\textbf{Step 4: The pointwise term $d_{t_0t_0}$.} By the same substitution,
		\begin{equation*}
			d^\ast_{t_0t_0} = |x_{t_0}+M-y_{t_0}|^p = M^p\,(1+o(1)) \quad \text{as } M\to\infty.
		\end{equation*}
		
		\vspace{5pt}
		\textbf{Step 5: Apply the dampening function.} With $S^\ast(t_0) = h_{\texttt{KAD}}\bigl(d^\ast_{t_0t_0}, r(t_0)\bigr)$,
		\begin{equation*}
			S^\ast(t_0) = \frac{2\,d^\ast_{t_0t_0}\,r(t_0)}{d^\ast_{t_0t_0}+r(t_0)} = \frac{2\,\bigl(M^p(1+o(1))\bigr)\bigl(\gamma_L M^p(1+o(1))\bigr)}{M^p(1+o(1))+\gamma_L M^p(1+o(1))}.
		\end{equation*}
		Factoring out $M^p(1+o(1))$ from numerator and denominator,
		\begin{equation*}
			S^\ast(t_0) = \frac{2\gamma_L}{1+\gamma_L}\,M^p\,(1+o(1)).
		\end{equation*}
		
		\vspace{5pt}
		\textbf{Step 6: Simplify the coefficient.}
		\begin{align*}
			\frac{2\gamma_L}{1+\gamma_L} &= \frac{2(2L+1)}{(2L^2+2L+1)+(2L+1)} = \frac{2(2L+1)}{2L^2+4L+2} = \frac{2(2L+1)}{2(L+1)^2} = \frac{2L+1}{(L+1)^2}.
		\end{align*}
		
		\vspace{5pt}
		\textbf{Conclusion.} 
		\begin{equation*}
			S^\ast(t_0) = \frac{2L+1}{(L+1)^2}\,M^p\,(1+o(1)) \qquad \text{as } M\to\infty,
		\end{equation*}
		which is the statement of Proposition~\ref{prop:resistance}(b). The attenuation relative to the corresponding lock-step measure, whose response to the same spike grows as $M^p$ with coefficient $1$, is therefore a factor of $\dfrac{2L+1}{(L+1)^2} = \Theta(1/L)$: attenuation of order $L$. $\blacksquare$
		
	\end{appendices}
	
	\clearpage
	\appendix
	\renewcommand{\thesection}{S\arabic{section}}
	\renewcommand{\thetable}{S\arabic{table}}
	\renewcommand{\thefigure}{S\arabic{figure}}
	\renewcommand{\theequation}{S\arabic{equation}}
	\setcounter{section}{0}
	\setcounter{table}{0}
	\setcounter{figure}{0}
	\setcounter{equation}{0}
	\setcounter{theorem}{0}
	\renewcommand{\thetheorem}{S\arabic{theorem}}
	\ifdefined\theHsection
		\renewcommand{\theHsection}{S\arabic{section}}
		\renewcommand{\theHtable}{S\arabic{table}}
		\renewcommand{\theHfigure}{S\arabic{figure}}
		\renewcommand{\theHequation}{S\arabic{equation}}
		\renewcommand{\theHtheorem}{S\arabic{theorem}}
	\fi
	
	\section*{Supplementary Material}
	\addcontentsline{toc}{section}{Supplementary Material}
	
	\input{supp-body}

\end{document}

%% file: supp-body.tex
\noindent Sections, equations, tables and figures of this document carry the prefix ``S''. References without the prefix point to the main manuscript. All experimental results are from the $128$ UCR datasets of Section~\ref{sec:resistance}, with pairs and triplets drawn from the test split. Section~\ref{sec:S-variants} reports the classification experiment under the other contamination types, and Section~\ref{sec:S-raw} the experiments on series that are not z-normalised. The code, the results deposit from which every table and figure here can be rebuilt, and the analysis protocol are listed in Section~\ref{sec:S-repro}.

\section{Notation and measures}\label{sec:S-notation}

Table~\ref{tab:S-measures} lists the $14$ measures compared in Section~\ref{sec:resistance}. Throughout, $n$ is the series length, $L$ the window, $M$ the magnitude of a single outlier in standard deviations of the contaminated series, and $\varepsilon$ the fraction of points that receive an outlier.

\begin{table}[!ht]
	\centering
	\caption{The $14$ measures compared.}\label{tab:S-measures}
	\small\setlength{\tabcolsep}{4pt}
	\begin{tabular}{lll}
		\toprule
		Measure & Family & Parameters \\
		\midrule
		\texttt{KAD$_1$} ($L=7$) & Proposed, absolute base & $L=7$, equal kernel, diamond (none tuned) \\
		\texttt{KAD$_2$} ($L=7$) & Proposed, squared base & $L=7$, equal kernel, diamond (none tuned) \\
		\texttt{KAD$_1$} (tuned) & Proposed, absolute base & $L$ (equal kernel, diamond) \\
		\texttt{KAD$_2$} (tuned) & Proposed, squared base & $L$ (equal kernel, diamond) \\
		Manhattan ($L_1$) & Lock-step & -- \\
		\texttt{ED} & Lock-step & -- \\
		\texttt{DTW} & Elastic & window \\
		\texttt{cDTW} & Elastic & band $\pm 7$ (scenarios); band $\pm L$ tuned (1-NN) \\
		\texttt{MSM} & Elastic & $c$ \\
		\texttt{ERP} & Elastic & $g$, window \\
		\texttt{LCSS} & Threshold-based & $\varepsilon$ (tolerance $\tau$), window \\
		\texttt{EDR} & Threshold-based & $\varepsilon$ (tolerance $\tau$), window \\
		\texttt{Straw-med} & Smoothing & $L$: \texttt{ED} after a centred moving median over $2L+1$ points \\
		\texttt{Straw-mean} & Smoothing & $L$: \texttt{ED} after a centred moving mean over $2L+1$ points \\
		\bottomrule
	\end{tabular}
\end{table}

\section{Theory}\label{sec:S-theory}

Proposition~\ref{prop:resistance} is stated for the equal kernel on the diamond support, the setting of every version of \KAD\ evaluated in the paper. This section proves part~(a) in full and derives the slope of the distance that Section~\ref{sec:scenario-single} estimates.

\noindent\textbf{Setting.} As in Appendix~\ref{app:propb}: a clean pair $\mathbf{x},\mathbf{y}$ of length $n$; a single additive spike of magnitude $M$ injected into $\mathbf{x}$ at $t_0$, so that $x^\ast_{t_0}=x_{t_0}+M$ and $x^\ast_k=x_k$ for $k\neq t_0$; the base $d_{kq}=|x_k-y_q|^p$, $p\in\{1,2\}$; the weighted-sum operator $\mathcal{A}_\Sigma$; and $h_{\KAD}$. The support is the diamond $\DL=\{(i,j):|i|+|j|\le L\}$ with the equal kernel, so every cell has weight $1$ and $r(t)$ is the average over $W=|\DL|=2L^2+2L+1$ cells. The index $t_0$ is at least $L$ from both ends of the series and there are no missing values, so no window near $t_0$ is truncated. Starred quantities are computed after the injection. By the symmetry of Section~\ref{sec:properties}, the results hold unchanged for a spike in $\mathbf{y}$.

\subsection{Neighbouring indices}\label{sec:S-neighbour}

\begin{proposition}[Neighbour cap]\label{prop:S-neighbour}
	Let $0<|t-t_0|\le L$. Then, for every $M$, $S^\ast(t)\le 2\,d_{tt}$, and $S^\ast(t)\to 2\,d_{tt}$ as $M\to\infty$. For $|t-t_0|>L$, $S^\ast(t)=S(t)$.
\end{proposition}

\begin{proof}
	The pointwise term at $t$ involves $x_t$ and $y_t$ only, and $t\neq t_0$, so $d^\ast_{tt}=d_{tt}$. If $d_{tt}=0$, then $S^\ast(t)=0$ by the definition of $h_{\KAD}$, and both claims hold. If $d_{tt}>0$,
	\[
	S^\ast(t)=\frac{2\,d_{tt}\,r^\ast(t)}{d_{tt}+r^\ast(t)} = 2\,d_{tt}\cdot\frac{r^\ast(t)}{d_{tt}+r^\ast(t)} < 2\,d_{tt},
	\]
	for every value of $r^\ast(t)\ge 0$, which gives the bound. The window at $t$ contains the spiked observation in the row $i_0=t_0-t\neq 0$, which includes the cell $(i_0,0)$, so
	\[
	r^\ast(t)\;\ge\;\frac{1}{W}\,\bigl|x_{t_0}+M-y_{t}\bigr|^p \;\longrightarrow\;\infty \qquad (M\to\infty),
	\]
	and $r^\ast(t)/(d_{tt}+r^\ast(t))\to 1$. For $|t-t_0|>L$ no cell of the window involves $x_{t_0}$, so nothing changes.
\end{proof}

Since the clean scores also satisfy $0\le S(t)\le 2\,d_{tt}$, the $2L$ neighbouring indices change $\sum_t S(t)$ by at most $2\sum_{0<|t-t_0|\le L} d_{tt}$, whatever the size of the spike. This is the $O(L\,\overline{d_{tt}})$ term of Proposition~\ref{prop:resistance}.

\subsection{Slope of the distance}\label{sec:S-slope}

Section~\ref{sec:scenario-single} estimates the slope of $\Delta\mathcal{D}=\mathcal{D}(\mathbf{x},\mathbf{y}_M)-\mathcal{D}(\mathbf{x},\mathbf{y})$ against $M$ by least squares over $M\in[8,16]$. Proposition~\ref{prop:S-neighbour} and Proposition~\ref{prop:resistance}(b) give its limit, with $\gamma=\gamma_L$ and $c=c_L$.

\noindent\emph{Absolute base ($p=1$).} Once $M$ exceeds $\max_{|j|\le L}|x_{t_0}-y_{t_0+j}|$, every spiked cell is linear in $M$: $r^\ast(t_0)=\gamma M+a$ and $d^\ast_{t_0t_0}=M+b$, with constants $a$, $b$. Then $S^\ast(t_0)=2(M+b)(\gamma M+a)/\bigl((1+\gamma)M+a+b\bigr)=c\,M+O(1)$, and $\Delta\mathcal{D}_{\texttt{KAD}_1}=c\,M+O(1)$: the slope tends to $c_L$.

\noindent\emph{Squared base ($p=2$).} $\sum_t S^\ast(t)=c\,M^2+O(M)$, so $\mathcal{D}_{\texttt{KAD}_2}(\mathbf{x},\mathbf{y}_M)=\sqrt{c}\,M+O(1)$: the slope tends to $\sqrt{c_L}$.

\noindent\emph{Finite magnitudes.} Over a finite range of $M$ the estimated slope departs from these limits in opposite directions for the two bases. For $p=1$, the neighbouring scores still rise towards their cap $2\,d_{tt}$. A neighbour whose window contains $k$ spiked cells has $r^\ast(t)\approx kM/W$, and its score increases at the rate
\[
\frac{\partial S^\ast(t)}{\partial M}=\frac{2\,d_{tt}^2}{\bigl(d_{tt}+r^\ast(t)\bigr)^2}\,\frac{\partial r^\ast(t)}{\partial M}\approx \frac{2\,d_{tt}^2\,W}{k\,M^2},
\]
which is positive and largest at the edge of the window, where $k=1$ and $W=113$ for $L=7$. The observed slope of \texttt{KAD$_1$} is therefore expected to exceed $c_L$ at moderate $M$. For $p=2$, the root $\sqrt{C+c\,M^2}$, with $C>0$ collecting the clean distance and the neighbours, has slope $c\,M/\sqrt{C+c\,M^2}<\sqrt{c}$, approached from below, as for \texttt{ED}, \texttt{DTW} and \texttt{cDTW} in Section~\ref{sec:scenario-single}.

\subsection{Observed against predicted slope}\label{sec:S-slope-obs}

\begin{figure}[!ht]
	\centering
	\includegraphics[width=\linewidth]{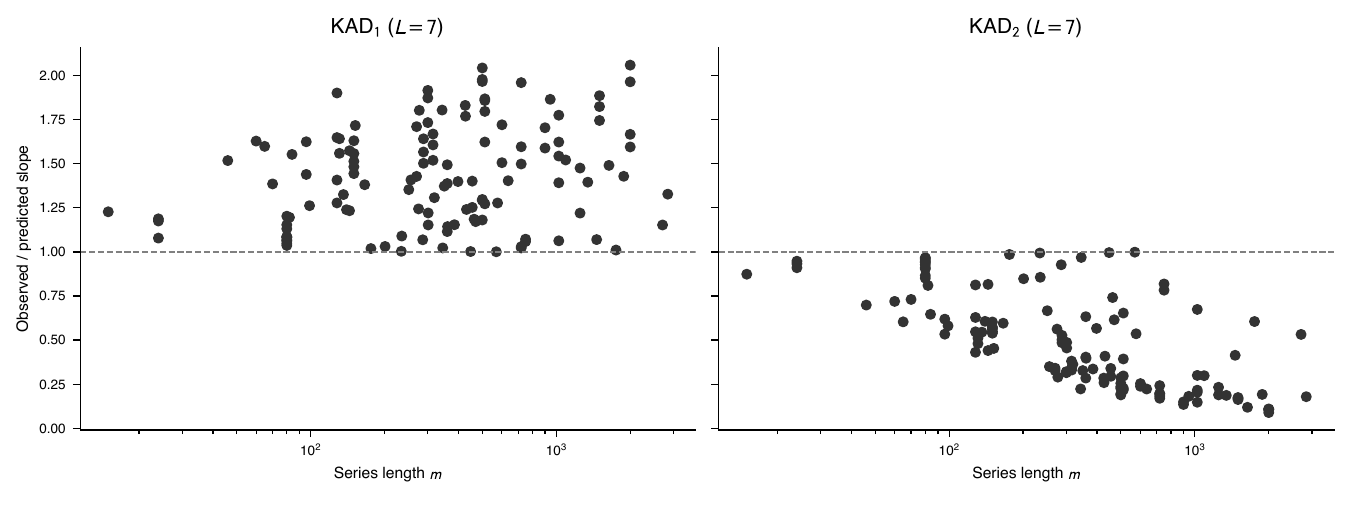}
	\caption{Ratio of the observed to the predicted slope of \texttt{KAD$_1$} and \texttt{KAD$_2$} ($L=7$) against the series length, one point per dataset (z-normalised series, test split).}\label{fig:S-slope-ratio}
\end{figure}

Table~\ref{tab:S-slope-theory} compares the slope estimated in each dataset with its limit, $c_L$ for \texttt{KAD$_1$} and $\sqrt{c_L}$ for \texttt{KAD$_2$}, and Figure~\ref{fig:S-slope-ratio} plots their ratio against the series length. As expected from the finite-magnitude argument above, the observed slope of \texttt{KAD$_1$} ($L=7$) is at or above $c_L$ in all $128$ datasets (median ratio $1.41$, range $1.00$--$2.06$), and that of \texttt{KAD$_2$} ($L=7$) at or below $\sqrt{c_L}$ in all $128$ (median ratio $0.45$, range $0.09$--$1.00$). Both ratios are close to $1$ on smooth series, such as Wine, Meat and Adiac, and furthest from it on rough ones, such as ShapeletSim, WordSynonyms and ToeSegmentation2, where the clean differences $d_{tt}$ at the neighbouring indices are large.

\input{supplement_tables/S_slope_theory}

\section{Data and experimental setup}\label{sec:S-setup}

\subsection{Datasets}\label{sec:S-datasets}

Table~\ref{tab:S-datasets} lists the $128$ datasets of the 2018 UCR archive, all of which are used, from the official release (\texttt{UCRArchive\_2018.zip}). For the $15$ datasets with series of unequal length or with missing values (AllGestureWiimoteX, Y and Z, DodgerLoopDay, DodgerLoopGame, DodgerLoopWeekend, GestureMidAirD1, D2 and D3, GesturePebbleZ1 and Z2, MelbournePedestrian, PickupGestureWiimoteZ, PLAID and ShakeGestureWiimoteZ), the adjusted versions distributed with the archive are used, in which shorter series are padded at the end with low-amplitude noise and missing values are filled. Ninety datasets are distributed already z-normalised; the other $38$ are the scope of the raw-series experiments of Section~\ref{sec:S-raw}.

\input{supplement_tables/S_datasets}

\subsection{Parameter grids and tuning}\label{sec:S-grids}

The elastic and threshold-based baselines are the implementations of \texttt{aeon}~1.1.0 \citep{aeon}; \KAD\ and the smoothing baselines are our own implementations. The parameters are selected by leave-one-out 1-NN accuracy on the clean training split, over the grids of Table~\ref{tab:S-grids}. For \KAD, \texttt{cDTW} and the smoothing baselines, ties are resolved towards the largest window. For the other measures, the first configuration of the grid is kept, which for \texttt{DTW} is the smallest window. The same parameters are used in the three scenarios and in the 1-NN experiment. Tables~\ref{tab:S-params-kad} and~\ref{tab:S-params-baselines} list the values selected in each dataset, and Table~\ref{tab:S-ties} shows how often tuning ended in a tie.

\begin{table}[!ht]
	\centering
	\caption{Tuning grids. Windows given as fractions are fractions of the series length $n$. The grid of $L$ is shared by \KAD, \texttt{cDTW} and the smoothing baselines, so that all see the same neighbourhoods.}\label{tab:S-grids}
	\small
	\begin{tabular}{ll}
		\toprule
		Measure & Grid \\
		\midrule
		\texttt{KAD$_1$}, \texttt{KAD$_2$} (tuned) & $L\in\{0,1,2,3,5,7\}\cup\{\mathrm{round}(f\,n): f=2,5,10\%\}$, capped at $15$ and $\lfloor n/4\rfloor$; \\
		& equal kernel, diamond support \\
		\texttt{cDTW} (1-NN) & Sakoe--Chiba band $\pm L$, $L$ on the grid of \KAD \\
		\texttt{Straw-med}, \texttt{Straw-mean} & $L$ on the grid of \KAD \\
		\texttt{DTW} & window $\in\{0, 0.02, 0.04, \dots, 0.20\}$ \\
		\texttt{MSM} & $c\in\{0.01, 0.1, 1, 10, 100\}$ \\
		\texttt{ERP} & $g\in\{0, 0.1, 0.25, 0.5, 1\}$, window $\in\{0.05, 0.1, 0.2\}$ \\
		\texttt{LCSS}, \texttt{EDR} & $\varepsilon\in\{0.1, 0.25, 0.5, 1\}$, window $\in\{0.05, 0.1, 0.2\}$ \\
		\bottomrule
	\end{tabular}
\end{table}

\input{supplement_tables/S_ties}
\input{supplement_tables/S_params_kad}
\input{supplement_tables/S_params_baselines}

\subsection{Contamination protocol and random numbers}\label{sec:S-protocol}

\begin{itemize}
	\item \textbf{Outliers.} Additive, with a random sign, of magnitude $M$ (single-outlier growth), $3$ (one contamination variant) or $6$ (all other experiments) standard deviations of the contaminated series. A fraction $\varepsilon$ of an $n$-point series receives $\max\{1,\mathrm{round}(\varepsilon n)\}$ outliers, at distinct positions at least $\min\{7,\lfloor (n-1)/4\rfloor\}$ points from either end.
	\item \textbf{Single-outlier growth.} Per pair, one position and sign are fixed; $20$ magnitudes are drawn uniformly from $(0,16)$ for the slope, and the relative inflation is recorded on $M\in\{4,8,16\}$.
	\item \textbf{Sampling.} Same-class pairs and triplets are drawn from the test split without repetition (a draw already made is redrawn, up to $800$ times). All $128$ datasets reached $40$ distinct pairs; $126$ reached $40$ triplets kept by the joint filter, and ShapeletSim and SmallKitchenAppliances reached $39$ and $37$ within the $800$ draws.
	\item \textbf{1-NN.} Every test series is contaminated, with $5$ independent contaminations per dataset and $\varepsilon$; all measures see the same contaminated test sets.
	\item \textbf{Contamination variants (Section~\ref{sec:S-variants}).} Spikes of $3$ standard deviations; bursts, in which the same number of points as for spikes, of $6$ standard deviations, is grouped into non-overlapping runs of $5$ consecutive indices with one sign per run (the last run shortened when needed); or spikes of $6$ standard deviations in both the training and the test series. $3$ contaminations per dataset and $\varepsilon$, and the parameters tuned on the clean training series of the main experiment.
	\item \textbf{Random numbers.} Each dataset, scenario, $\varepsilon$ and replicate has its own \texttt{numpy} \texttt{SeedSequence}, derived from a base seed of $0$, the dataset name and these indices, so every result can be reproduced independently of the order in which datasets are run.
\end{itemize}

\section{Additional results: the three scenarios}\label{sec:S-scenarios}

\subsection{Global tests}

Table~\ref{tab:S-friedman} reports the Friedman test for every outcome of Section~\ref{sec:resistance}, over the $14$ measures.

\input{supplement_tables/S_friedman}

\subsection{\texttt{KAD$_1$} ($L=7$) against each measure}

Section~\ref{sec:resistance} reports the pairwise comparisons of the scenarios in the text. Tables~\ref{tab:S-tests-u1u2} and~\ref{tab:S-tests-u3} give all of them, in the format of Table~\ref{tab:ucr-kad1-tests}.

\input{supplement_tables/S_tests_u1u2}
\input{supplement_tables/S_tests_u3}

\subsection{Per-measure triplet filter}

In Section~\ref{sec:scenario-nn} a triplet is kept only if every measure orders it correctly when clean (joint filter). Table~\ref{tab:S-u3-permeasure} repeats the scenario with each measure evaluated on its own correctly ordered triplets. Every measure has lower preservation rates than under the joint filter, since the triplets are no longer restricted to those that are easy for all measures.

\input{supplement_tables/S_u3_permeasure}

\subsection{Per-dataset values}\label{sec:S-perdataset}

Tables~\ref{tab:S-pd-slope}--\ref{tab:S-pd-drop10} give, for every dataset and measure, the single-outlier slope, the relative inflation and the preservation AUC of the scenarios, and the clean accuracy and relative drop at $\varepsilon = 10\%$ of the 1-NN experiment.

\input{supplement_tables/S-pd-slope}
\input{supplement_tables/S-pd-infl10}
\input{supplement_tables/S-pd-auc}
\input{supplement_tables/S-pd-acc}
\input{supplement_tables/S-pd-drop10}

\section{Raw against z-normalised series}\label{sec:S-raw}

The scenarios and the 1-NN experiment were repeated on the series as distributed, for the $38$ datasets that are not distributed z-normalised (on the other $90$ the two regimes coincide). In this regime, outliers are scaled by each raw series' own standard deviation, and the absolute-scale grids (\texttt{MSM} $c$, \texttt{ERP} $g$, \texttt{LCSS} and \texttt{EDR} $\varepsilon$) are multiplied by the median per-series standard deviation of the training split; the 1-NN parameters are re-tuned on raw data.

\begin{figure}[!ht]
	\centering
	\includegraphics[width=\linewidth]{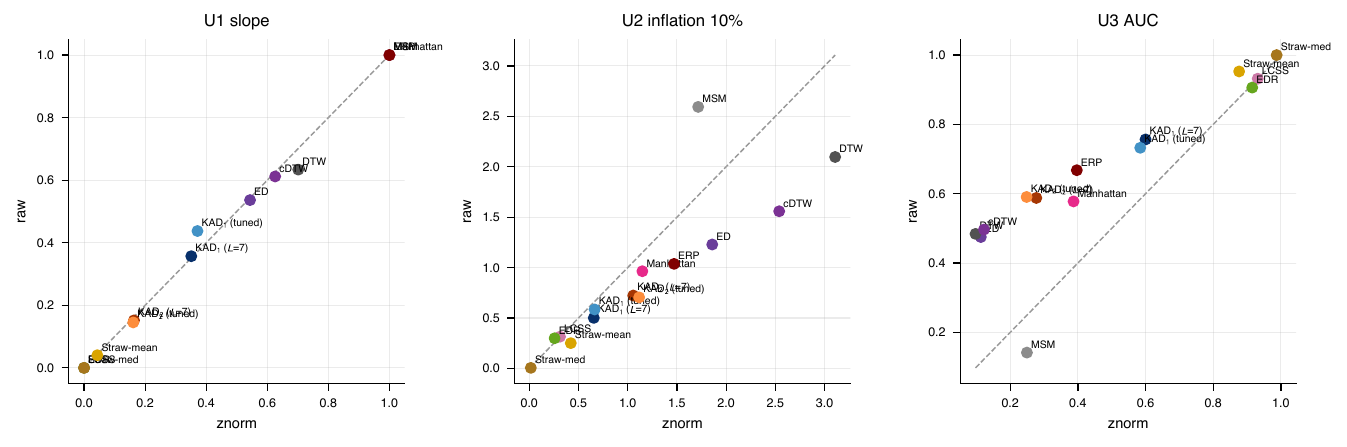}
	\includegraphics[width=\linewidth]{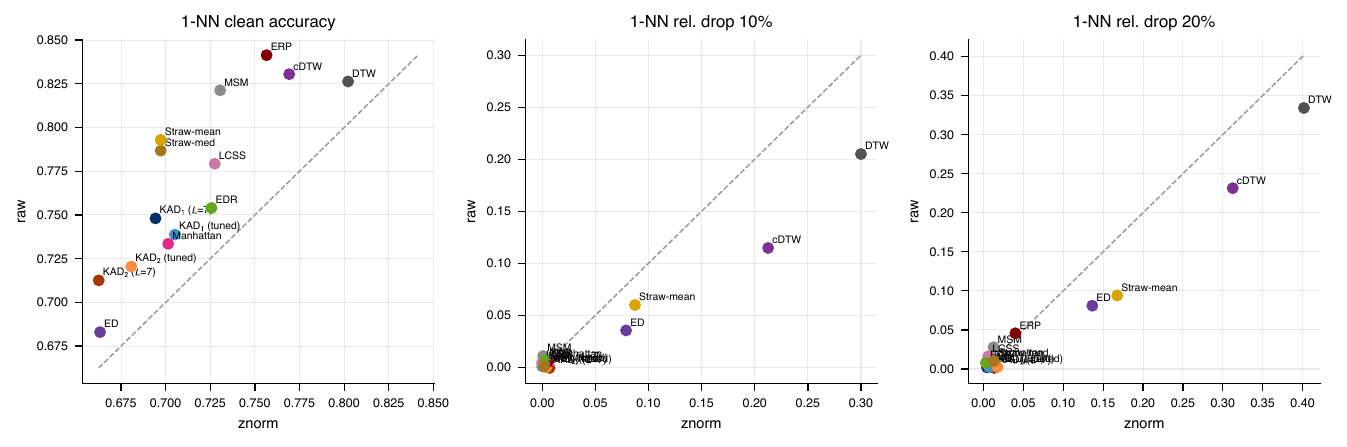}
	\caption{Raw against z-normalised series, $38$ datasets not distributed z-normalised: median of each measure in the two regimes, for the scenario outcomes (top) and the 1-NN outcomes (bottom).}\label{fig:S-raw-scatter}
\end{figure}

In the scenarios the orderings of the measures are almost unchanged (Spearman correlation with the z-normalised ordering between $0.86$ and $1.00$ across outcomes, Table~\ref{tab:S-raw-notnormalised}), and the comparisons of \texttt{KAD$_1$} ($L=7$) with Manhattan, \texttt{MSM}, \texttt{DTW}, \texttt{LCSS} and \texttt{EDR} keep their verdicts, except that its larger inflation than \texttt{EDR} at $\varepsilon=5\%$ and $10\%$ is no longer significant (Figure~\ref{fig:S-raw-scatter}). In 1-NN classification no measure differs significantly between the regimes in clean accuracy, and the ordering by relative drop is less stable (Spearman correlation $0.39$ to $0.71$). \texttt{KAD$_1$} ($L=7$) has a smaller drop than \texttt{ED}, \texttt{Straw-mean}, \texttt{DTW} and \texttt{cDTW} at every $\varepsilon$, than \texttt{MSM} from $\varepsilon=10\%$ and than \texttt{ERP} at $\varepsilon=20\%$, and does not differ significantly from the other measures (Table~\ref{tab:S-raw-1nn}). With $38$ datasets the paired tests have less power than on the full archive, so a non-significant difference means that none was detected.

The raw grid scaling multiplies \texttt{ERP}'s $g$ by the standard deviation without centring it on the series mean, so on datasets with a large raw mean $g=0$ is far from the data. The clean accuracy of \texttt{LCSS} and \texttt{EDR} on raw series also depends on this scaling.

\input{supplement_tables/S_raw_notnormalised}
\input{supplement_tables/S_raw_scenarios}
\input{supplement_tables/S_raw_1nn}

\section{Other contamination types}\label{sec:S-variants}

The 1-NN experiment of Section~\ref{sec:ucr-1nn} was repeated on all $128$ datasets under three other contamination types (Section~\ref{sec:S-protocol}), with the parameters tuned on the clean training series of the main experiment. These results are reported separately and not pooled with those of the main text. Table~\ref{tab:S-B-ranks} compares the mean rank of the drop at $\varepsilon=10\%$ with that of the main experiment: the ordering of the measures changes little (Spearman correlation $0.82$ to $0.99$). Tables~\ref{tab:S-B-both-spike-mag6}--\ref{tab:S-B-test-spike-mag3} give the clean accuracy, the mean drop and the comparisons of \texttt{KAD$_1$} ($L=7$) with each measure. The clean accuracies are those of the main experiment, since the contamination types differ only at $\varepsilon>0$.

The ordering of the measures by their drop changes little with the contamination type: the Spearman correlation of the mean ranks at $\varepsilon = 0.10$ with those of Section~\ref{sec:ucr-1nn} is $0.94$ for spikes of $3$ standard deviations, $0.99$ for bursts and $0.82$ when the training series are also contaminated. With spikes of $3$ standard deviations every drop is small, and \texttt{KAD$_1$} ($L=7$) again has the smallest. Under bursts it has the best mean rank, does not differ from \texttt{EDR} ($p_{\text{Holm}} \ge 0.80$) and has a smaller drop than every other measure at $\varepsilon = 0.20$ ($p_{\text{Holm}} \le 0.002$); \texttt{Straw-med} loses $18.6\%$ of its accuracy at $\varepsilon = 0.10$, against $0.5\%$ for \texttt{KAD$_1$} ($L=7$).

Contaminating the training series as well is the one setting in which the threshold-based measures are clearly more resistant than \texttt{KAD$_1$} ($L=7$) in classification (mean rank of the drop at $\varepsilon = 0.10$: $3.0$ for \texttt{EDR}, $3.2$ for \texttt{LCSS}, $3.7$ for \texttt{KAD$_1$}): \texttt{EDR} and \texttt{LCSS} have a smaller drop at $\varepsilon = 0.10$ and $0.20$, on $82$ to $100$ of the $128$ datasets ($p_{\text{Holm}} < 0.001$), while \texttt{KAD$_1$} ($L=7$) loses $2.6\%$, $4.9\%$ and $10.7\%$. It still has a smaller drop than Manhattan, \texttt{ERP}, \texttt{MSM}, \texttt{ED}, \texttt{DTW}, \texttt{cDTW} and both smoothing baselines at every $\varepsilon$ ($p_{\text{Holm}} \le 0.009$). When outliers also sit in the reference series, a measure that ignores deviations beyond a tolerance discards them on both sides of the comparison, whereas \texttt{KAD} only attenuates them.

\input{supplement_tables/S_B_ranks}
\input{supplement_tables/S_B_both_spike_mag6}
\input{supplement_tables/S_B_test_burst_mag6}
\input{supplement_tables/S_B_test_spike_mag3}

\clearpage
\section{Reproducibility}\label{sec:S-repro}

The implementation of CPF and \KAD, the experiment engine and the code that produces every table and figure of the paper and of this document are available at \url{https://github.com/andrebrito0/kad-cpf-dev} (release \texttt{v2.0.1}). The results of every experiment are deposited at \url{https://doi.org/10.5281/zenodo.25092442}.

\begin{itemize}
	\item \textbf{Software.} Python~3.12 with \texttt{aeon}~1.1.0, \texttt{numba}~0.61.2, \texttt{numpy}~1.26.4, \texttt{pandas}~2.2.3, \texttt{scipy}~1.15.3, \texttt{statsmodels}~0.14.6, \texttt{matplotlib}~3.10.7 and \texttt{joblib}~1.5.2. \KAD\ is compiled with \texttt{numba}; an R implementation is checked against the Python one on a reference set of series.
	\item \textbf{Rebuilding the results.} With the deposit unpacked, \texttt{KAD\_RUNS=<deposit> python -m paper.make\_all} rebuilds every table, figure and number of Section~\ref{sec:resistance} and of this document, and \texttt{pytest -m deposit} checks that they are identical to the deposited copies.
	\item \textbf{Rerunning the experiments.} \texttt{python -m experiments.engine.run}, with the configuration file of each experiment in \texttt{configs/}, runs the main experiment, the contamination variants and the raw-series experiment; the scenarios are run with \texttt{scripts/launch.sh}. The engine records the machine, the commit and the package versions of every run, and validation tests check it against a reference implementation and against the results of the first version of this study.
	\item \textbf{Protocol.} The analysis followed a protocol fixed before the experiments were run (\texttt{docs/PROTOCOL.md}); the changes made while they ran, each decided before the results it affects were examined, are listed there with their dates.
	\item \textbf{Tuned \KAD.} Only the window $L$ is tuned, with the equal kernel and the diamond support fixed; no other kernel or support is evaluated.
\end{itemize}

%% file: supplement_tables/S_slope_theory.tex
\begingroup
\footnotesize
\setlength{\tabcolsep}{3pt}
\begin{longtable}{lrrrrrrr}
\caption{Observed and predicted asymptotic slope of $\Delta\mathcal{D}$ against $M$ for \texttt{KAD$_1$} and \texttt{KAD$_2$} with $L=7$, per dataset (z-normalised series, test split). $L$ is the window actually used (capped at $\lfloor m/4\rfloor$). Predicted: $c_L$ and $\sqrt{c_L}$ (Proposition~\ref{prop:resistance}). Observed: median over $40$ pairs of the least-squares slope over $M\geq 8$. Ratio: observed/predicted.}\label{tab:S-slope-theory}\\
\toprule
Dataset & $L$ & $c_L$ & Obs. $K_1^{7}$ & Ratio & $\sqrt{c_L}$ & Obs. $K_2^{7}$ & Ratio \\
\midrule
\endfirsthead
\multicolumn{8}{l}{\emph{Table~\ref{tab:S-slope-theory}, continued}}\\
\toprule
Dataset & $L$ & $c_L$ & Obs. $K_1^{7}$ & Ratio & $\sqrt{c_L}$ & Obs. $K_2^{7}$ & Ratio \\
\midrule
\endhead
\midrule
\multicolumn{8}{r}{\emph{Continued on next page}}\\
\endfoot
\bottomrule
\endlastfoot
ACSF1 & 7 & 0.234 & 0.251 & 1.07 & 0.484 & 0.200 & 0.41 \\
Adiac & 7 & 0.234 & 0.239 & 1.02 & 0.484 & 0.477 & 0.99 \\
AllGestureWiimoteX & 7 & 0.234 & 0.304 & 1.30 & 0.484 & 0.092 & 0.19 \\
AllGestureWiimoteY & 7 & 0.234 & 0.303 & 1.29 & 0.484 & 0.094 & 0.19 \\
AllGestureWiimoteZ & 7 & 0.234 & 0.277 & 1.18 & 0.484 & 0.138 & 0.29 \\
ArrowHead & 7 & 0.234 & 0.317 & 1.35 & 0.484 & 0.323 & 0.67 \\
Beef & 7 & 0.234 & 0.275 & 1.17 & 0.484 & 0.298 & 0.61 \\
BeetleFly & 7 & 0.234 & 0.438 & 1.87 & 0.484 & 0.105 & 0.22 \\
BirdChicken & 7 & 0.234 & 0.436 & 1.86 & 0.484 & 0.110 & 0.23 \\
BME & 7 & 0.234 & 0.330 & 1.41 & 0.484 & 0.304 & 0.63 \\
Car & 7 & 0.234 & 0.299 & 1.28 & 0.484 & 0.259 & 0.54 \\
CBF & 7 & 0.234 & 0.386 & 1.65 & 0.484 & 0.265 & 0.55 \\
Chinatown & 6 & 0.265 & 0.286 & 1.08 & 0.515 & 0.488 & 0.95 \\
ChlorineConcentration & 7 & 0.234 & 0.324 & 1.38 & 0.484 & 0.288 & 0.60 \\
CinCECGTorso & 7 & 0.234 & 0.349 & 1.49 & 0.484 & 0.057 & 0.12 \\
Coffee & 7 & 0.234 & 0.250 & 1.07 & 0.484 & 0.449 & 0.93 \\
Computers & 7 & 0.234 & 0.351 & 1.50 & 0.484 & 0.088 & 0.18 \\
CricketX & 7 & 0.234 & 0.449 & 1.92 & 0.484 & 0.155 & 0.32 \\
CricketY & 7 & 0.234 & 0.406 & 1.73 & 0.484 & 0.154 & 0.32 \\
CricketZ & 7 & 0.234 & 0.439 & 1.87 & 0.484 & 0.153 & 0.32 \\
Crop & 7 & 0.234 & 0.356 & 1.52 & 0.484 & 0.338 & 0.70 \\
DiatomSizeReduction & 7 & 0.234 & 0.240 & 1.02 & 0.484 & 0.469 & 0.97 \\
DistalPhalanxOutlineAgeGroup & 7 & 0.234 & 0.265 & 1.13 & 0.484 & 0.412 & 0.85 \\
DistalPhalanxOutlineCorrect & 7 & 0.234 & 0.270 & 1.15 & 0.484 & 0.419 & 0.87 \\
DistalPhalanxTW & 7 & 0.234 & 0.250 & 1.07 & 0.484 & 0.441 & 0.91 \\
DodgerLoopDay & 7 & 0.234 & 0.367 & 1.57 & 0.484 & 0.255 & 0.53 \\
DodgerLoopGame & 7 & 0.234 & 0.385 & 1.64 & 0.484 & 0.235 & 0.49 \\
DodgerLoopWeekend & 7 & 0.234 & 0.352 & 1.50 & 0.484 & 0.243 & 0.50 \\
Earthquakes & 7 & 0.234 & 0.421 & 1.80 & 0.484 & 0.144 & 0.30 \\
ECG200 & 7 & 0.234 & 0.337 & 1.44 & 0.484 & 0.300 & 0.62 \\
ECG5000 & 7 & 0.234 & 0.290 & 1.24 & 0.484 & 0.293 & 0.61 \\
ECGFiveDays & 7 & 0.234 & 0.311 & 1.33 & 0.484 & 0.264 & 0.54 \\
ElectricDevices & 7 & 0.234 & 0.381 & 1.62 & 0.484 & 0.258 & 0.53 \\
EOGHorizontalSignal & 7 & 0.234 & 0.286 & 1.22 & 0.484 & 0.113 & 0.23 \\
EOGVerticalSignal & 7 & 0.234 & 0.346 & 1.48 & 0.484 & 0.092 & 0.19 \\
EthanolLevel & 7 & 0.234 & 0.237 & 1.01 & 0.484 & 0.293 & 0.61 \\
FaceAll & 7 & 0.234 & 0.365 & 1.56 & 0.484 & 0.247 & 0.51 \\
FaceFour & 7 & 0.234 & 0.322 & 1.37 & 0.484 & 0.158 & 0.33 \\
FacesUCR & 7 & 0.234 & 0.385 & 1.64 & 0.484 & 0.232 & 0.48 \\
FiftyWords & 7 & 0.234 & 0.335 & 1.43 & 0.484 & 0.159 & 0.33 \\
Fish & 7 & 0.234 & 0.278 & 1.19 & 0.484 & 0.359 & 0.74 \\
FordA & 7 & 0.234 & 0.479 & 2.04 & 0.484 & 0.114 & 0.24 \\
FordB & 7 & 0.234 & 0.461 & 1.97 & 0.484 & 0.109 & 0.23 \\
FreezerRegularTrain & 7 & 0.234 & 0.270 & 1.15 & 0.484 & 0.236 & 0.49 \\
FreezerSmallTrain & 7 & 0.234 & 0.286 & 1.22 & 0.484 & 0.220 & 0.46 \\
Fungi & 7 & 0.234 & 0.242 & 1.03 & 0.484 & 0.410 & 0.85 \\
GestureMidAirD1 & 7 & 0.234 & 0.325 & 1.39 & 0.484 & 0.195 & 0.40 \\
GestureMidAirD2 & 7 & 0.234 & 0.261 & 1.12 & 0.484 & 0.306 & 0.63 \\
GestureMidAirD3 & 7 & 0.234 & 0.350 & 1.49 & 0.484 & 0.138 & 0.28 \\
GesturePebbleZ1 & 7 & 0.234 & 0.328 & 1.40 & 0.484 & 0.142 & 0.29 \\
GesturePebbleZ2 & 7 & 0.234 & 0.294 & 1.25 & 0.484 & 0.164 & 0.34 \\
GunPoint & 7 & 0.234 & 0.338 & 1.44 & 0.484 & 0.292 & 0.60 \\
GunPointAgeSpan & 7 & 0.234 & 0.365 & 1.56 & 0.484 & 0.266 & 0.55 \\
GunPointMaleVersusFemale & 7 & 0.234 & 0.355 & 1.51 & 0.484 & 0.278 & 0.57 \\
GunPointOldVersusYoung & 7 & 0.234 & 0.382 & 1.63 & 0.484 & 0.261 & 0.54 \\
Ham & 7 & 0.234 & 0.291 & 1.24 & 0.484 & 0.198 & 0.41 \\
HandOutlines & 7 & 0.234 & 0.270 & 1.15 & 0.484 & 0.258 & 0.53 \\
Haptics & 7 & 0.234 & 0.357 & 1.52 & 0.484 & 0.144 & 0.30 \\
Herring & 7 & 0.234 & 0.298 & 1.27 & 0.484 & 0.316 & 0.65 \\
HouseTwenty & 7 & 0.234 & 0.374 & 1.60 & 0.484 & 0.052 & 0.11 \\
InlineSkate & 7 & 0.234 & 0.335 & 1.43 & 0.484 & 0.093 & 0.19 \\
InsectEPGRegularTrain & 7 & 0.234 & 0.353 & 1.51 & 0.484 & 0.123 & 0.25 \\
InsectEPGSmallTrain & 7 & 0.234 & 0.403 & 1.72 & 0.484 & 0.115 & 0.24 \\
InsectWingbeatSound & 7 & 0.234 & 0.330 & 1.41 & 0.484 & 0.169 & 0.35 \\
ItalyPowerDemand & 6 & 0.265 & 0.312 & 1.18 & 0.515 & 0.481 & 0.93 \\
LargeKitchenAppliances & 7 & 0.234 & 0.241 & 1.03 & 0.484 & 0.082 & 0.17 \\
Lightning2 & 7 & 0.234 & 0.329 & 1.40 & 0.484 & 0.108 & 0.22 \\
Lightning7 & 7 & 0.234 & 0.306 & 1.31 & 0.484 & 0.176 & 0.36 \\
Mallat & 7 & 0.234 & 0.249 & 1.06 & 0.484 & 0.326 & 0.67 \\
Meat & 7 & 0.234 & 0.235 & 1.00 & 0.484 & 0.482 & 1.00 \\
MedicalImages & 7 & 0.234 & 0.296 & 1.26 & 0.484 & 0.281 & 0.58 \\
MelbournePedestrian & 6 & 0.265 & 0.315 & 1.19 & 0.515 & 0.469 & 0.91 \\
MiddlePhalanxOutlineAgeGroup & 7 & 0.234 & 0.254 & 1.08 & 0.484 & 0.449 & 0.93 \\
MiddlePhalanxOutlineCorrect & 7 & 0.234 & 0.254 & 1.09 & 0.484 & 0.457 & 0.94 \\
MiddlePhalanxTW & 7 & 0.234 & 0.254 & 1.09 & 0.484 & 0.455 & 0.94 \\
MixedShapesRegularTrain & 7 & 0.234 & 0.362 & 1.54 & 0.484 & 0.099 & 0.20 \\
MixedShapesSmallTrain & 7 & 0.234 & 0.380 & 1.62 & 0.484 & 0.105 & 0.22 \\
MoteStrain & 7 & 0.234 & 0.364 & 1.55 & 0.484 & 0.313 & 0.65 \\
NonInvasiveFetalECGThorax1 & 7 & 0.234 & 0.251 & 1.07 & 0.484 & 0.379 & 0.78 \\
NonInvasiveFetalECGThorax2 & 7 & 0.234 & 0.248 & 1.06 & 0.484 & 0.396 & 0.82 \\
OliveOil & 7 & 0.234 & 0.235 & 1.00 & 0.484 & 0.483 & 1.00 \\
OSULeaf & 7 & 0.234 & 0.415 & 1.77 & 0.484 & 0.125 & 0.26 \\
PhalangesOutlinesCorrect & 7 & 0.234 & 0.282 & 1.20 & 0.484 & 0.438 & 0.90 \\
Phoneme & 7 & 0.234 & 0.416 & 1.78 & 0.484 & 0.072 & 0.15 \\
PickupGestureWiimoteZ & 7 & 0.234 & 0.268 & 1.14 & 0.484 & 0.192 & 0.40 \\
PigAirwayPressure & 7 & 0.234 & 0.391 & 1.67 & 0.484 & 0.043 & 0.09 \\
PigArtPressure & 7 & 0.234 & 0.483 & 2.06 & 0.484 & 0.053 & 0.11 \\
PigCVP & 7 & 0.234 & 0.460 & 1.96 & 0.484 & 0.051 & 0.11 \\
PLAID & 7 & 0.234 & 0.327 & 1.40 & 0.484 & 0.090 & 0.19 \\
Plane & 7 & 0.234 & 0.289 & 1.23 & 0.484 & 0.395 & 0.82 \\
PowerCons & 7 & 0.234 & 0.369 & 1.57 & 0.484 & 0.213 & 0.44 \\
ProximalPhalanxOutlineAgeGroup & 7 & 0.234 & 0.246 & 1.05 & 0.484 & 0.468 & 0.97 \\
ProximalPhalanxOutlineCorrect & 7 & 0.234 & 0.249 & 1.06 & 0.484 & 0.462 & 0.95 \\
ProximalPhalanxTW & 7 & 0.234 & 0.243 & 1.04 & 0.484 & 0.467 & 0.96 \\
RefrigerationDevices & 7 & 0.234 & 0.459 & 1.96 & 0.484 & 0.094 & 0.19 \\
Rock & 7 & 0.234 & 0.311 & 1.33 & 0.484 & 0.087 & 0.18 \\
ScreenType & 7 & 0.234 & 0.374 & 1.60 & 0.484 & 0.096 & 0.20 \\
SemgHandGenderCh2 & 7 & 0.234 & 0.427 & 1.82 & 0.484 & 0.079 & 0.16 \\
SemgHandMovementCh2 & 7 & 0.234 & 0.409 & 1.75 & 0.484 & 0.082 & 0.17 \\
SemgHandSubjectCh2 & 7 & 0.234 & 0.442 & 1.89 & 0.484 & 0.084 & 0.17 \\
ShakeGestureWiimoteZ & 7 & 0.234 & 0.270 & 1.15 & 0.484 & 0.163 & 0.34 \\
ShapeletSim & 7 & 0.234 & 0.463 & 1.98 & 0.484 & 0.123 & 0.25 \\
ShapesAll & 7 & 0.234 & 0.380 & 1.62 & 0.484 & 0.190 & 0.39 \\
SmallKitchenAppliances & 7 & 0.234 & 0.240 & 1.02 & 0.484 & 0.117 & 0.24 \\
SmoothSubspace & 3 & 0.438 & 0.537 & 1.23 & 0.661 & 0.578 & 0.87 \\
SonyAIBORobotSurface1 & 7 & 0.234 & 0.325 & 1.39 & 0.484 & 0.354 & 0.73 \\
SonyAIBORobotSurface2 & 7 & 0.234 & 0.375 & 1.60 & 0.484 & 0.292 & 0.60 \\
StarLightCurves & 7 & 0.234 & 0.326 & 1.39 & 0.484 & 0.145 & 0.30 \\
Strawberry & 7 & 0.234 & 0.255 & 1.09 & 0.484 & 0.414 & 0.86 \\
SwedishLeaf & 7 & 0.234 & 0.299 & 1.28 & 0.484 & 0.393 & 0.81 \\
Symbols & 7 & 0.234 & 0.328 & 1.40 & 0.484 & 0.274 & 0.57 \\
SyntheticControl & 7 & 0.234 & 0.382 & 1.63 & 0.484 & 0.348 & 0.72 \\
ToeSegmentation1 & 7 & 0.234 & 0.422 & 1.80 & 0.484 & 0.140 & 0.29 \\
ToeSegmentation2 & 7 & 0.234 & 0.423 & 1.80 & 0.484 & 0.108 & 0.22 \\
Trace & 7 & 0.234 & 0.292 & 1.24 & 0.484 & 0.272 & 0.56 \\
TwoLeadECG & 7 & 0.234 & 0.280 & 1.20 & 0.484 & 0.392 & 0.81 \\
TwoPatterns & 7 & 0.234 & 0.446 & 1.90 & 0.484 & 0.208 & 0.43 \\
UMD & 7 & 0.234 & 0.347 & 1.48 & 0.484 & 0.273 & 0.56 \\
UWaveGestureLibraryAll & 7 & 0.234 & 0.437 & 1.86 & 0.484 & 0.088 & 0.18 \\
UWaveGestureLibraryX & 7 & 0.234 & 0.377 & 1.61 & 0.484 & 0.160 & 0.33 \\
UWaveGestureLibraryY & 7 & 0.234 & 0.391 & 1.67 & 0.484 & 0.184 & 0.38 \\
UWaveGestureLibraryZ & 7 & 0.234 & 0.356 & 1.52 & 0.484 & 0.165 & 0.34 \\
Wafer & 7 & 0.234 & 0.402 & 1.72 & 0.484 & 0.219 & 0.45 \\
Wine & 7 & 0.234 & 0.235 & 1.00 & 0.484 & 0.481 & 0.99 \\
WordSynonyms & 7 & 0.234 & 0.401 & 1.71 & 0.484 & 0.165 & 0.34 \\
Worms & 7 & 0.234 & 0.399 & 1.70 & 0.484 & 0.065 & 0.13 \\
WormsTwoClass & 7 & 0.234 & 0.372 & 1.59 & 0.484 & 0.072 & 0.15 \\
Yoga & 7 & 0.234 & 0.429 & 1.83 & 0.484 & 0.138 & 0.28 \\
\midrule
Median &  &  & 0.330 & 1.41 &  & 0.216 & 0.45 \\
Minimum &  &  & 0.235 & 1.00 &  & 0.043 & 0.09 \\
Maximum &  &  & 0.537 & 2.06 &  & 0.578 & 1.00 \\
\end{longtable}
\endgroup

%% file: supplement_tables/S_datasets.tex
\begingroup
\footnotesize
\setlength{\tabcolsep}{3pt}
\begin{longtable}{lrrrrrcr}
\caption{The $128$ UCR datasets \citep{Dau2019} (all univariate datasets of the 2018 archive; adjusted versions for the variable-length and missing-value datasets). Train, Test: number of series in each split; $m$: series length; Classes: number of classes; $L$: window of \texttt{KAD$_1$} and \texttt{KAD$_2$} in the $L=7$ setting (capped at $\lfloor m/4\rfloor$); z-norm.: series distributed already z-normalised (every series with $|\text{mean}|<0.01$ and $|\text{sd}-1|<0.01$, sample sd); Draws: triplets drawn to obtain $40$ that every measure orders correctly (Section~\ref{sec:scenario-nn}). $^{\dagger}$Simulated dataset.}\label{tab:S-datasets}\\
\toprule
Dataset & Train & Test & $m$ & Classes & $L$ & z-norm. & Draws \\
\midrule
\endfirsthead
\multicolumn{8}{l}{\emph{Table~\ref{tab:S-datasets}, continued}}\\
\toprule
Dataset & Train & Test & $m$ & Classes & $L$ & z-norm. & Draws \\
\midrule
\endhead
\midrule
\multicolumn{8}{r}{\emph{Continued on next page}}\\
\endfoot
\bottomrule
\endlastfoot
ACSF1 & 100 & 100 & 1460 & 10 & 7 & yes & 118 \\
Adiac & 390 & 391 & 176 & 37 & 7 & yes & 53 \\
AllGestureWiimoteX & 300 & 700 & 500 & 10 & 7 & no & 204 \\
AllGestureWiimoteY & 300 & 700 & 500 & 10 & 7 & no & 130 \\
AllGestureWiimoteZ & 300 & 700 & 500 & 10 & 7 & no & 115 \\
ArrowHead & 36 & 175 & 251 & 3 & 7 & yes & 76 \\
Beef & 30 & 30 & 470 & 5 & 7 & yes & 85 \\
BeetleFly & 20 & 20 & 512 & 2 & 7 & yes & 102 \\
BirdChicken & 20 & 20 & 512 & 2 & 7 & yes & 141 \\
BME$^{\dagger}$ & 30 & 150 & 128 & 3 & 7 & no & 64 \\
Car & 60 & 60 & 577 & 4 & 7 & yes & 89 \\
CBF$^{\dagger}$ & 30 & 900 & 128 & 3 & 7 & yes & 79 \\
Chinatown & 20 & 343 & 24 & 2 & 6 & no & 72 \\
ChlorineConcentration & 467 & 3840 & 166 & 3 & 7 & yes & 103 \\
CinCECGTorso & 40 & 1380 & 1639 & 4 & 7 & yes & 99 \\
Coffee & 28 & 28 & 286 & 2 & 7 & yes & 50 \\
Computers & 250 & 250 & 720 & 2 & 7 & yes & 357 \\
CricketX & 390 & 390 & 300 & 12 & 7 & yes & 92 \\
CricketY & 390 & 390 & 300 & 12 & 7 & yes & 77 \\
CricketZ & 390 & 390 & 300 & 12 & 7 & yes & 101 \\
Crop & 7200 & 16800 & 46 & 24 & 7 & no & 56 \\
DiatomSizeReduction & 16 & 306 & 345 & 4 & 7 & yes & 49 \\
DistalPhalanxOutlineAgeGroup & 400 & 139 & 80 & 3 & 7 & yes & 83 \\
DistalPhalanxOutlineCorrect & 600 & 276 & 80 & 2 & 7 & yes & 109 \\
DistalPhalanxTW & 400 & 139 & 80 & 6 & 7 & yes & 62 \\
DodgerLoopDay & 78 & 80 & 288 & 7 & 7 & no & 81 \\
DodgerLoopGame & 20 & 138 & 288 & 2 & 7 & no & 79 \\
DodgerLoopWeekend & 20 & 138 & 288 & 2 & 7 & no & 52 \\
Earthquakes & 322 & 139 & 512 & 2 & 7 & yes & 580 \\
ECG200 & 100 & 100 & 96 & 2 & 7 & yes & 72 \\
ECG5000 & 500 & 4500 & 140 & 5 & 7 & yes & 55 \\
ECGFiveDays & 23 & 861 & 136 & 2 & 7 & yes & 140 \\
ElectricDevices & 8926 & 7711 & 96 & 7 & 7 & yes & 274 \\
EOGHorizontalSignal & 362 & 362 & 1250 & 12 & 7 & no & 55 \\
EOGVerticalSignal & 362 & 362 & 1250 & 12 & 7 & no & 67 \\
EthanolLevel & 504 & 500 & 1751 & 4 & 7 & yes & 109 \\
FaceAll & 560 & 1690 & 131 & 14 & 7 & yes & 85 \\
FaceFour & 24 & 88 & 350 & 4 & 7 & yes & 63 \\
FacesUCR & 200 & 2050 & 131 & 14 & 7 & yes & 70 \\
FiftyWords & 450 & 455 & 270 & 50 & 7 & yes & 57 \\
Fish & 175 & 175 & 463 & 7 & 7 & yes & 63 \\
FordA & 3601 & 1320 & 500 & 2 & 7 & yes & 345 \\
FordB & 3636 & 810 & 500 & 2 & 7 & yes & 286 \\
FreezerRegularTrain & 150 & 2850 & 301 & 2 & 7 & yes & 75 \\
FreezerSmallTrain & 28 & 2850 & 301 & 2 & 7 & yes & 73 \\
Fungi & 18 & 186 & 201 & 18 & 7 & no & 42 \\
GestureMidAirD1 & 208 & 130 & 360 & 26 & 7 & no & 65 \\
GestureMidAirD2 & 208 & 130 & 360 & 26 & 7 & no & 49 \\
GestureMidAirD3 & 208 & 130 & 360 & 26 & 7 & no & 87 \\
GesturePebbleZ1 & 132 & 172 & 455 & 6 & 7 & no & 86 \\
GesturePebbleZ2 & 146 & 158 & 455 & 6 & 7 & no & 54 \\
GunPoint & 50 & 150 & 150 & 2 & 7 & yes & 74 \\
GunPointAgeSpan & 135 & 316 & 150 & 2 & 7 & no & 83 \\
GunPointMaleVersusFemale & 135 & 316 & 150 & 2 & 7 & no & 108 \\
GunPointOldVersusYoung & 136 & 315 & 150 & 2 & 7 & no & 111 \\
Ham & 109 & 105 & 431 & 2 & 7 & yes & 114 \\
HandOutlines & 1000 & 370 & 2709 & 2 & 7 & yes & 98 \\
Haptics & 155 & 308 & 1092 & 5 & 7 & yes & 95 \\
Herring & 64 & 64 & 512 & 2 & 7 & yes & 260 \\
HouseTwenty & 40 & 119 & 2000 & 2 & 7 & no & 113 \\
InlineSkate & 100 & 550 & 1882 & 7 & 7 & yes & 148 \\
InsectEPGRegularTrain & 62 & 249 & 601 & 3 & 7 & no & 112 \\
InsectEPGSmallTrain & 17 & 249 & 601 & 3 & 7 & no & 108 \\
InsectWingbeatSound & 220 & 1980 & 256 & 11 & 7 & yes & 55 \\
ItalyPowerDemand & 67 & 1029 & 24 & 2 & 6 & yes & 83 \\
LargeKitchenAppliances & 375 & 375 & 720 & 3 & 7 & yes & 346 \\
Lightning2 & 60 & 61 & 637 & 2 & 7 & yes & 277 \\
Lightning7 & 70 & 73 & 319 & 7 & 7 & yes & 90 \\
Mallat & 55 & 2345 & 1024 & 8 & 7 & yes & 46 \\
Meat & 60 & 60 & 448 & 3 & 7 & yes & 55 \\
MedicalImages & 381 & 760 & 99 & 10 & 7 & yes & 117 \\
MelbournePedestrian & 1194 & 2439 & 24 & 10 & 6 & no & 62 \\
MiddlePhalanxOutlineAgeGroup & 400 & 154 & 80 & 3 & 7 & yes & 119 \\
MiddlePhalanxOutlineCorrect & 600 & 291 & 80 & 2 & 7 & yes & 115 \\
MiddlePhalanxTW & 399 & 154 & 80 & 6 & 7 & yes & 55 \\
MixedShapesRegularTrain & 500 & 2425 & 1024 & 5 & 7 & yes & 63 \\
MixedShapesSmallTrain & 100 & 2425 & 1024 & 5 & 7 & yes & 66 \\
MoteStrain & 20 & 1252 & 84 & 2 & 7 & yes & 94 \\
NonInvasiveFetalECGThorax1 & 1800 & 1965 & 750 & 42 & 7 & yes & 45 \\
NonInvasiveFetalECGThorax2 & 1800 & 1965 & 750 & 42 & 7 & yes & 45 \\
OliveOil & 30 & 30 & 570 & 4 & 7 & yes & 351 \\
OSULeaf & 200 & 242 & 427 & 6 & 7 & yes & 75 \\
PhalangesOutlinesCorrect & 1800 & 858 & 80 & 2 & 7 & yes & 110 \\
Phoneme & 214 & 1896 & 1024 & 39 & 7 & yes & 326 \\
PickupGestureWiimoteZ & 50 & 50 & 361 & 10 & 7 & no & 68 \\
PigAirwayPressure & 104 & 208 & 2000 & 52 & 7 & no & 137 \\
PigArtPressure & 104 & 208 & 2000 & 52 & 7 & no & 95 \\
PigCVP & 104 & 208 & 2000 & 52 & 7 & no & 169 \\
PLAID & 537 & 537 & 1344 & 11 & 7 & no & 110 \\
Plane & 105 & 105 & 144 & 7 & 7 & yes & 43 \\
PowerCons & 180 & 180 & 144 & 2 & 7 & no & 84 \\
ProximalPhalanxOutlineAgeGroup & 400 & 205 & 80 & 3 & 7 & yes & 50 \\
ProximalPhalanxOutlineCorrect & 600 & 291 & 80 & 2 & 7 & yes & 90 \\
ProximalPhalanxTW & 400 & 205 & 80 & 6 & 7 & yes & 59 \\
RefrigerationDevices & 375 & 375 & 720 & 3 & 7 & yes & 248 \\
Rock & 20 & 50 & 2844 & 4 & 7 & no & 62 \\
ScreenType & 375 & 375 & 720 & 3 & 7 & yes & 294 \\
SemgHandGenderCh2 & 300 & 600 & 1500 & 2 & 7 & no & 210 \\
SemgHandMovementCh2 & 450 & 450 & 1500 & 6 & 7 & no & 176 \\
SemgHandSubjectCh2 & 450 & 450 & 1500 & 5 & 7 & no & 111 \\
ShakeGestureWiimoteZ & 50 & 50 & 385 & 10 & 7 & no & 64 \\
ShapeletSim$^{\dagger}$ & 20 & 180 & 500 & 2 & 7 & yes & 800 \\
ShapesAll & 600 & 600 & 512 & 60 & 7 & yes & 50 \\
SmallKitchenAppliances & 375 & 375 & 720 & 3 & 7 & yes & 800 \\
SmoothSubspace$^{\dagger}$ & 150 & 150 & 15 & 3 & 3 & no & 113 \\
SonyAIBORobotSurface1 & 20 & 601 & 70 & 2 & 7 & yes & 98 \\
SonyAIBORobotSurface2 & 27 & 953 & 65 & 2 & 7 & yes & 141 \\
StarLightCurves & 1000 & 8236 & 1024 & 3 & 7 & yes & 52 \\
Strawberry & 613 & 370 & 235 & 2 & 7 & yes & 101 \\
SwedishLeaf & 500 & 625 & 128 & 15 & 7 & yes & 58 \\
Symbols & 25 & 995 & 398 & 6 & 7 & yes & 46 \\
SyntheticControl$^{\dagger}$ & 300 & 300 & 60 & 6 & 7 & yes & 56 \\
ToeSegmentation1 & 40 & 228 & 277 & 2 & 7 & yes & 164 \\
ToeSegmentation2 & 36 & 130 & 343 & 2 & 7 & yes & 188 \\
Trace & 100 & 100 & 275 & 4 & 7 & yes & 54 \\
TwoLeadECG & 23 & 1139 & 82 & 2 & 7 & yes & 108 \\
TwoPatterns & 1000 & 4000 & 128 & 4 & 7 & yes & 196 \\
UMD$^{\dagger}$ & 36 & 144 & 150 & 3 & 7 & no & 79 \\
UWaveGestureLibraryAll & 896 & 3582 & 945 & 8 & 7 & yes & 60 \\
UWaveGestureLibraryX & 896 & 3582 & 315 & 8 & 7 & yes & 85 \\
UWaveGestureLibraryY & 896 & 3582 & 315 & 8 & 7 & yes & 66 \\
UWaveGestureLibraryZ & 896 & 3582 & 315 & 8 & 7 & no & 66 \\
Wafer & 1000 & 6164 & 152 & 2 & 7 & yes & 139 \\
Wine & 57 & 54 & 234 & 2 & 7 & yes & 119 \\
WordSynonyms & 267 & 638 & 270 & 25 & 7 & yes & 86 \\
Worms & 181 & 77 & 900 & 5 & 7 & yes & 187 \\
WormsTwoClass & 181 & 77 & 900 & 2 & 7 & yes & 278 \\
Yoga & 300 & 3000 & 426 & 2 & 7 & yes & 165 \\
\end{longtable}
\endgroup

%% file: supplement_tables/S_ties.tex
\begin{table}[!ht]
\centering
\caption{Ties in leave-one-out tuning on the $128$ datasets: number of datasets on which more than one grid configuration reached the highest leave-one-out accuracy, and the largest number of tied configurations.}\label{tab:S-ties}
\small\setlength{\tabcolsep}{4pt}
\begin{tabular}{lrr}
\toprule
Measure & Datasets with ties & Max.\ tied \\
\midrule
\texttt{KAD$_1$} (tuned) & 69 & 9 \\
\texttt{KAD$_2$} (tuned) & 69 & 9 \\
\texttt{DTW} & 47 & 11 \\
\texttt{cDTW} & 39 & 9 \\
\texttt{MSM} & 38 & 5 \\
\texttt{ERP} & 78 & 15 \\
\texttt{LCSS} & 78 & 12 \\
\texttt{EDR} & 78 & 12 \\
\texttt{Straw-med} & 49 & 9 \\
\texttt{Straw-mean} & 52 & 9 \\
\bottomrule
\end{tabular}
\end{table}

%% file: supplement_tables/S_params_kad.tex
\begingroup
\footnotesize
\setlength{\tabcolsep}{3pt}
\begin{longtable}{lrrrr}
\caption{Configuration of the tuned \texttt{KAD$_1$} and \texttt{KAD$_2$} selected by leave-one-out 1-NN accuracy on the clean training split (z-normalised). Only the window $L$ is tuned, with the equal kernel and the diamond support. Ties: number of windows reaching the highest leave-one-out accuracy, resolved towards the largest.}\label{tab:S-params-kad}\\
\toprule
& \multicolumn{2}{c}{\texttt{KAD$_1$} (tuned)} & \multicolumn{2}{c}{\texttt{KAD$_2$} (tuned)} \\ \cmidrule(lr){2-3}\cmidrule(lr){4-5}
Dataset & $L$ & Ties & $L$ & Ties \\
\midrule
\endfirsthead
\multicolumn{5}{l}{\emph{Table~\ref{tab:S-params-kad}, continued}}\\
\toprule
& \multicolumn{2}{c}{\texttt{KAD$_1$} (tuned)} & \multicolumn{2}{c}{\texttt{KAD$_2$} (tuned)} \\ \cmidrule(lr){2-3}\cmidrule(lr){4-5}
Dataset & $L$ & Ties & $L$ & Ties \\
\midrule
\endhead
\midrule
\multicolumn{5}{r}{\emph{Continued on next page}}\\
\endfoot
\bottomrule
\endlastfoot
ACSF1 & 15 & 1 & 15 & 1 \\
Adiac & 0 & 1 & 15 & 1 \\
AllGestureWiimoteX & 7 & 3 & 10 & 2 \\
AllGestureWiimoteY & 10 & 1 & 2 & 1 \\
AllGestureWiimoteZ & 10 & 1 & 1 & 2 \\
ArrowHead & 5 & 5 & 15 & 8 \\
Beef & 2 & 2 & 0 & 1 \\
BeetleFly & 15 & 8 & 15 & 8 \\
BirdChicken & 15 & 8 & 15 & 8 \\
BME & 0 & 1 & 7 & 7 \\
Car & 7 & 2 & 15 & 1 \\
CBF & 2 & 2 & 7 & 1 \\
Chinatown & 6 & 6 & 5 & 2 \\
ChlorineConcentration & 15 & 1 & 0 & 1 \\
CinCECGTorso & 15 & 7 & 15 & 7 \\
Coffee & 15 & 9 & 15 & 9 \\
Computers & 14 & 1 & 15 & 1 \\
CricketX & 2 & 3 & 15 & 1 \\
CricketY & 15 & 1 & 1 & 1 \\
CricketZ & 0 & 1 & 15 & 1 \\
Crop & 0 & 1 & 0 & 1 \\
DiatomSizeReduction & 15 & 7 & 15 & 7 \\
DistalPhalanxOutlineAgeGroup & 2 & 3 & 3 & 3 \\
DistalPhalanxOutlineCorrect & 4 & 1 & 0 & 1 \\
DistalPhalanxTW & 4 & 1 & 3 & 2 \\
DodgerLoopDay & 14 & 1 & 15 & 1 \\
DodgerLoopGame & 15 & 5 & 14 & 5 \\
DodgerLoopWeekend & 15 & 9 & 15 & 8 \\
Earthquakes & 15 & 1 & 3 & 1 \\
ECG200 & 10 & 4 & 1 & 2 \\
ECG5000 & 1 & 1 & 1 & 2 \\
ECGFiveDays & 5 & 5 & 14 & 3 \\
ElectricDevices & 2 & 1 & 7 & 1 \\
EOGHorizontalSignal & 15 & 7 & 5 & 4 \\
EOGVerticalSignal & 5 & 4 & 15 & 7 \\
EthanolLevel & 3 & 1 & 5 & 1 \\
FaceAll & 1 & 2 & 0 & 1 \\
FaceFour & 7 & 2 & 7 & 6 \\
FacesUCR & 2 & 2 & 1 & 2 \\
FiftyWords & 7 & 3 & 5 & 1 \\
Fish & 3 & 3 & 5 & 3 \\
FordA & 15 & 1 & 15 & 1 \\
FordB & 15 & 1 & 15 & 1 \\
FreezerRegularTrain & 15 & 1 & 15 & 1 \\
FreezerSmallTrain & 15 & 4 & 15 & 8 \\
Fungi & 15 & 9 & 15 & 9 \\
GestureMidAirD1 & 0 & 1 & 15 & 5 \\
GestureMidAirD2 & 15 & 5 & 7 & 2 \\
GestureMidAirD3 & 0 & 1 & 7 & 1 \\
GesturePebbleZ1 & 15 & 8 & 15 & 2 \\
GesturePebbleZ2 & 15 & 1 & 15 & 1 \\
GunPoint & 15 & 3 & 3 & 4 \\
GunPointAgeSpan & 15 & 4 & 3 & 2 \\
GunPointMaleVersusFemale & 15 & 8 & 2 & 3 \\
GunPointOldVersusYoung & 15 & 8 & 8 & 4 \\
Ham & 5 & 5 & 2 & 1 \\
HandOutlines & 2 & 3 & 15 & 4 \\
Haptics & 15 & 6 & 3 & 3 \\
Herring & 10 & 1 & 3 & 1 \\
HouseTwenty & 15 & 7 & 15 & 1 \\
InlineSkate & 7 & 6 & 15 & 7 \\
InsectEPGRegularTrain & 1 & 2 & 15 & 1 \\
InsectEPGSmallTrain & 15 & 1 & 15 & 8 \\
InsectWingbeatSound & 7 & 2 & 15 & 2 \\
ItalyPowerDemand & 6 & 6 & 6 & 6 \\
LargeKitchenAppliances & 15 & 2 & 5 & 1 \\
Lightning2 & 15 & 5 & 15 & 2 \\
Lightning7 & 15 & 4 & 15 & 3 \\
Mallat & 15 & 3 & 15 & 7 \\
Meat & 15 & 8 & 15 & 8 \\
MedicalImages & 3 & 3 & 2 & 1 \\
MelbournePedestrian & 0 & 1 & 2 & 1 \\
MiddlePhalanxOutlineAgeGroup & 3 & 1 & 7 & 3 \\
MiddlePhalanxOutlineCorrect & 0 & 1 & 8 & 1 \\
MiddlePhalanxTW & 7 & 1 & 8 & 3 \\
MixedShapesRegularTrain & 3 & 4 & 15 & 7 \\
MixedShapesSmallTrain & 15 & 7 & 15 & 7 \\
MoteStrain & 1 & 2 & 8 & 7 \\
NonInvasiveFetalECGThorax1 & 7 & 1 & 7 & 1 \\
NonInvasiveFetalECGThorax2 & 7 & 1 & 0 & 1 \\
OliveOil & 15 & 8 & 15 & 8 \\
OSULeaf & 9 & 2 & 3 & 4 \\
PhalangesOutlinesCorrect & 0 & 1 & 0 & 1 \\
Phoneme & 3 & 2 & 15 & 1 \\
PickupGestureWiimoteZ & 0 & 1 & 7 & 2 \\
PigAirwayPressure & 15 & 7 & 2 & 1 \\
PigArtPressure & 15 & 7 & 15 & 1 \\
PigCVP & 15 & 7 & 15 & 7 \\
PLAID & 1 & 1 & 3 & 1 \\
Plane & 14 & 1 & 14 & 7 \\
PowerCons & 3 & 1 & 5 & 1 \\
ProximalPhalanxOutlineAgeGroup & 5 & 1 & 0 & 1 \\
ProximalPhalanxOutlineCorrect & 0 & 1 & 4 & 1 \\
ProximalPhalanxTW & 2 & 1 & 2 & 2 \\
RefrigerationDevices & 0 & 1 & 14 & 1 \\
Rock & 15 & 7 & 15 & 7 \\
ScreenType & 2 & 2 & 15 & 4 \\
SemgHandGenderCh2 & 5 & 1 & 2 & 1 \\
SemgHandMovementCh2 & 1 & 1 & 1 & 1 \\
SemgHandSubjectCh2 & 1 & 1 & 1 & 1 \\
ShakeGestureWiimoteZ & 3 & 4 & 5 & 4 \\
ShapeletSim & 0 & 1 & 15 & 3 \\
ShapesAll & 7 & 1 & 7 & 6 \\
SmallKitchenAppliances & 3 & 1 & 2 & 1 \\
SmoothSubspace & 1 & 1 & 2 & 1 \\
SonyAIBORobotSurface1 & 0 & 1 & 7 & 3 \\
SonyAIBORobotSurface2 & 3 & 2 & 7 & 6 \\
StarLightCurves & 7 & 1 & 15 & 1 \\
Strawberry & 7 & 1 & 15 & 2 \\
SwedishLeaf & 1 & 2 & 0 & 1 \\
Symbols & 15 & 8 & 15 & 8 \\
SyntheticControl & 1 & 1 & 1 & 1 \\
ToeSegmentation1 & 7 & 6 & 7 & 7 \\
ToeSegmentation2 & 7 & 6 & 15 & 1 \\
Trace & 7 & 7 & 1 & 2 \\
TwoLeadECG & 8 & 3 & 8 & 4 \\
TwoPatterns & 13 & 1 & 13 & 1 \\
UMD & 15 & 1 & 5 & 1 \\
UWaveGestureLibraryAll & 0 & 1 & 15 & 3 \\
UWaveGestureLibraryX & 15 & 1 & 3 & 1 \\
UWaveGestureLibraryY & 1 & 1 & 2 & 1 \\
UWaveGestureLibraryZ & 15 & 2 & 7 & 3 \\
Wafer & 7 & 2 & 15 & 1 \\
Wine & 15 & 8 & 15 & 8 \\
WordSynonyms & 15 & 1 & 14 & 1 \\
Worms & 15 & 1 & 15 & 5 \\
WormsTwoClass & 15 & 1 & 7 & 4 \\
Yoga & 9 & 3 & 9 & 1 \\
\end{longtable}
\endgroup

%% file: supplement_tables/S_params_baselines.tex
\begingroup
\footnotesize
\setlength{\tabcolsep}{3pt}
\begin{longtable}{lrrrrrrrr}
\caption{Parameters of the tuned baselines selected by leave-one-out 1-NN accuracy on the clean training split (z-normalised). \texttt{DTW}: window as a fraction of $m$; \texttt{cDTW}: Sakoe--Chiba band $\pm L$ points; \texttt{MSM}: $c$; \texttt{ERP}: $g$, window; \texttt{LCSS} and \texttt{EDR}: $\varepsilon$ (tolerance $\tau$), window; \texttt{Straw-med}, \texttt{Straw-mean}: smoothing half-width $L$ (window $2L+1$). The grids are in Table~\ref{tab:S-grids}.}\label{tab:S-params-baselines}\\
\toprule
Dataset & DTW & cDTW & MSM & ERP & LCSS & EDR & Straw-med & Straw-mean \\
\midrule
\endfirsthead
\multicolumn{9}{l}{\emph{Table~\ref{tab:S-params-baselines}, continued}}\\
\toprule
Dataset & DTW & cDTW & MSM & ERP & LCSS & EDR & Straw-med & Straw-mean \\
\midrule
\endhead
\midrule
\multicolumn{9}{r}{\emph{Continued on next page}}\\
\endfoot
\bottomrule
\endlastfoot
ACSF1 & 0.04 & 15 & 0.01 & 0, 0.1 & 0.1, 0.05 & 0.1, 0.05 & 15 & 0 \\
Adiac & 0 & 7 & 1 & 0.5, 0.05 & 0.1, 0.05 & 0.1, 0.05 & 0 & 1 \\
AllGestureWiimoteX & 0.14 & 15 & 1 & 0, 0.2 & 0.5, 0.05 & 1, 0.05 & 3 & 10 \\
AllGestureWiimoteY & 0.1 & 15 & 1 & 0, 0.05 & 1, 0.05 & 1, 0.1 & 5 & 15 \\
AllGestureWiimoteZ & 0.12 & 15 & 1 & 0.5, 0.1 & 0.25, 0.1 & 0.25, 0.1 & 5 & 15 \\
ArrowHead & 0 & 1 & 1 & 0.5, 0.05 & 0.1, 0.05 & 0.1, 0.05 & 7 & 5 \\
Beef & 0 & 5 & 0.1 & 0, 0.05 & 0.1, 0.05 & 0.1, 0.05 & 5 & 5 \\
BeetleFly & 0.08 & 15 & 0.01 & 0.1, 0.1 & 0.1, 0.1 & 0.25, 0.2 & 15 & 15 \\
BirdChicken & 0.06 & 15 & 0.01 & 1, 0.05 & 0.1, 0.1 & 0.1, 0.05 & 15 & 15 \\
BME & 0.06 & 13 & 10 & 0, 0.05 & 0.5, 0.1 & 1, 0.05 & 3 & 13 \\
Car & 0 & 7 & 0.1 & 0.5, 0.05 & 0.1, 0.05 & 0.1, 0.05 & 15 & 7 \\
CBF & 0.12 & 13 & 0.1 & 0, 0.2 & 0.25, 0.2 & 0.5, 0.1 & 13 & 7 \\
Chinatown & 0 & 0 & 0.1 & 1, 0.05 & 0.1, 0.05 & 0.1, 0.05 & 1 & 1 \\
ChlorineConcentration & 0 & 0 & 1 & 0, 0.05 & 0.25, 0.05 & 0.25, 0.05 & 2 & 0 \\
CinCECGTorso & 0.02 & 15 & 1 & 1, 0.2 & 1, 0.05 & 1, 0.05 & 15 & 15 \\
Coffee & 0 & 3 & 0.01 & 0, 0.05 & 0.1, 0.05 & 0.25, 0.05 & 7 & 7 \\
Computers & 0.12 & 15 & 0.1 & 0, 0.2 & 0.5, 0.1 & 0.25, 0.2 & 14 & 15 \\
CricketX & 0.1 & 15 & 1 & 0, 0.1 & 0.25, 0.1 & 0.5, 0.05 & 7 & 15 \\
CricketY & 0.18 & 15 & 1 & 0, 0.2 & 0.5, 0.1 & 0.5, 0.2 & 15 & 15 \\
CricketZ & 0.06 & 15 & 1 & 0.1, 0.1 & 0.5, 0.1 & 0.5, 0.05 & 15 & 15 \\
Crop & 0 & 0 & 10 & 0.1, 0.05 & 0.25, 0.05 & 0.25, 0.05 & 0 & 0 \\
DiatomSizeReduction & 0 & 15 & 0.01 & 0, 0.05 & 0.1, 0.05 & 0.1, 0.05 & 15 & 15 \\
DistalPhalanxOutlineAgeGroup & 0 & 0 & 10 & 0.5, 0.05 & 0.1, 0.05 & 0.1, 0.05 & 2 & 2 \\
DistalPhalanxOutlineCorrect & 0.02 & 1 & 0.1 & 0.25, 0.05 & 0.1, 0.05 & 0.1, 0.05 & 2 & 5 \\
DistalPhalanxTW & 0 & 0 & 1 & 1, 0.05 & 0.25, 0.05 & 0.1, 0.05 & 0 & 2 \\
DodgerLoopDay & 0.02 & 5 & 0.1 & 0.5, 0.05 & 0.25, 0.05 & 0.25, 0.1 & 7 & 15 \\
DodgerLoopGame & 0.02 & 2 & 1 & 0, 0.05 & 1, 0.05 & 0.5, 0.05 & 2 & 2 \\
DodgerLoopWeekend & 0.02 & 15 & 1 & 0, 0.05 & 0.25, 0.05 & 0.1, 0.05 & 15 & 15 \\
Earthquakes & 0.08 & 0 & 10 & 1, 0.05 & 0.25, 0.1 & 0.1, 0.1 & 2 & 0 \\
ECG200 & 0 & 0 & 1 & 1, 0.05 & 0.25, 0.05 & 0.25, 0.05 & 7 & 0 \\
ECG5000 & 0.02 & 1 & 0.1 & 0.5, 0.2 & 0.1, 0.2 & 0.1, 0.1 & 5 & 14 \\
ECGFiveDays & 0 & 1 & 1 & 0, 0.05 & 0.25, 0.05 & 0.5, 0.05 & 2 & 0 \\
ElectricDevices & 0.14 & 10 & 0.1 & 0, 0.2 & 0.5, 0.1 & 0.1, 0.05 & 0 & 5 \\
EOGHorizontalSignal & 0.02 & 15 & 1 & 0.1, 0.05 & 0.5, 0.05 & 0.25, 0.05 & 15 & 15 \\
EOGVerticalSignal & 0.02 & 15 & 1 & 0.5, 0.05 & 0.5, 0.2 & 0.5, 0.2 & 7 & 15 \\
EthanolLevel & 0.04 & 15 & 0.1 & 0, 0.05 & 0.1, 0.05 & 0.1, 0.05 & 5 & 3 \\
FaceAll & 0.04 & 7 & 1 & 0, 0.1 & 0.5, 0.05 & 0.5, 0.1 & 2 & 2 \\
FaceFour & 0.02 & 7 & 1 & 1, 0.05 & 0.1, 0.1 & 0.1, 0.05 & 15 & 15 \\
FacesUCR & 0.06 & 13 & 1 & 0, 0.1 & 0.5, 0.1 & 0.5, 0.1 & 5 & 13 \\
FiftyWords & 0.06 & 15 & 1 & 0.5, 0.05 & 0.25, 0.1 & 0.25, 0.1 & 7 & 7 \\
Fish & 0.04 & 3 & 0.1 & 1, 0.05 & 0.1, 0.05 & 0.1, 0.05 & 3 & 2 \\
FordA & 0 & 2 & 1 & 1, 0.05 & 1, 0.05 & 1, 0.05 & 5 & 5 \\
FordB & 0.02 & 3 & 1 & 1, 0.1 & 1, 0.1 & 1, 0.05 & 5 & 3 \\
FreezerRegularTrain & 0.02 & 5 & 0.1 & 0, 0.05 & 0.1, 0.05 & 0.1, 0.05 & 0 & 15 \\
FreezerSmallTrain & 0 & 7 & 0.01 & 0, 0.05 & 0.25, 0.05 & 0.25, 0.05 & 15 & 15 \\
Fungi & 0 & 15 & 0.01 & 0, 0.05 & 0.1, 0.05 & 0.1, 0.05 & 15 & 15 \\
GestureMidAirD1 & 0.06 & 15 & 1 & 1, 0.05 & 0.5, 0.1 & 0.25, 0.1 & 7 & 15 \\
GestureMidAirD2 & 0.06 & 15 & 1 & 0.25, 0.05 & 0.1, 0.2 & 0.25, 0.1 & 15 & 2 \\
GestureMidAirD3 & 0.04 & 5 & 10 & 1, 0.05 & 0.25, 0.05 & 0.5, 0.1 & 7 & 2 \\
GesturePebbleZ1 & 0.02 & 9 & 1 & 0.25, 0.05 & 0.1, 0.1 & 0.25, 0.1 & 15 & 15 \\
GesturePebbleZ2 & 0.06 & 15 & 1 & 0, 0.05 & 0.5, 0.2 & 0.25, 0.05 & 9 & 15 \\
GunPoint & 0 & 0 & 0.01 & 0.5, 0.05 & 0.25, 0.05 & 0.25, 0.05 & 0 & 1 \\
GunPointAgeSpan & 0.04 & 5 & 0.1 & 0, 0.05 & 0.1, 0.05 & 0.1, 0.2 & 8 & 3 \\
GunPointMaleVersusFemale & 0 & 15 & 0.01 & 0.5, 0.05 & 0.1, 0.1 & 0.1, 0.05 & 0 & 1 \\
GunPointOldVersusYoung & 0.04 & 8 & 0.1 & 0, 0.05 & 0.1, 0.05 & 0.1, 0.05 & 15 & 7 \\
Ham & 0 & 2 & 10 & 0, 0.05 & 0.25, 0.05 & 0.25, 0.05 & 3 & 1 \\
HandOutlines & 0 & 15 & 0.1 & 0.1, 0.1 & 0.1, 0.1 & 0.1, 0.1 & 15 & 15 \\
Haptics & 0.02 & 15 & 1 & 0.25, 0.1 & 0.5, 0.2 & 0.5, 0.2 & 0 & 0 \\
Herring & 0.06 & 5 & 0.1 & 0.5, 0.05 & 0.1, 0.05 & 1, 0.05 & 15 & 10 \\
HouseTwenty & 0.16 & 15 & 1 & 0, 0.05 & 0.1, 0.2 & 0.1, 0.2 & 15 & 15 \\
InlineSkate & 0.14 & 15 & 1 & 0, 0.1 & 0.1, 0.2 & 0.1, 0.05 & 15 & 15 \\
InsectEPGRegularTrain & 0.12 & 15 & 0.01 & 0.25, 0.1 & 0.25, 0.1 & 0.25, 0.2 & 1 & 15 \\
InsectEPGSmallTrain & 0.04 & 15 & 0.01 & 1, 0.2 & 0.1, 0.2 & 0.1, 0.2 & 15 & 15 \\
InsectWingbeatSound & 0.02 & 2 & 10 & 0.25, 0.05 & 0.25, 0.05 & 0.25, 0.05 & 7 & 7 \\
ItalyPowerDemand & 0 & 6 & 0.1 & 0, 0.05 & 0.1, 0.05 & 0.25, 0.05 & 3 & 0 \\
LargeKitchenAppliances & 0.14 & 15 & 0.1 & 0, 0.1 & 1, 0.1 & 0.25, 0.05 & 14 & 15 \\
Lightning2 & 0.06 & 15 & 0.01 & 0, 0.2 & 0.1, 0.1 & 0.1, 0.05 & 5 & 7 \\
Lightning7 & 0.06 & 15 & 1 & 0, 0.05 & 0.5, 0.05 & 0.5, 0.2 & 7 & 15 \\
Mallat & 0 & 15 & 10 & 0, 0.05 & 0.5, 0.05 & 0.5, 0.05 & 15 & 3 \\
Meat & 0 & 15 & 0.01 & 0, 0.05 & 0.1, 0.05 & 0.1, 0.05 & 15 & 15 \\
MedicalImages & 0.2 & 10 & 0.1 & 0.1, 0.2 & 0.25, 0.2 & 0.1, 0.1 & 0 & 0 \\
MelbournePedestrian & 0.06 & 1 & 1 & 0.25, 0.05 & 0.25, 0.05 & 0.25, 0.05 & 0 & 0 \\
MiddlePhalanxOutlineAgeGroup & 0 & 0 & 0.1 & 0.5, 0.05 & 0.1, 0.05 & 0.1, 0.05 & 0 & 4 \\
MiddlePhalanxOutlineCorrect & 0 & 0 & 1 & 0.25, 0.05 & 0.1, 0.1 & 0.1, 0.05 & 1 & 0 \\
MiddlePhalanxTW & 0.04 & 5 & 0.1 & 0.25, 0.05 & 0.1, 0.05 & 0.1, 0.05 & 8 & 8 \\
MixedShapesRegularTrain & 0.04 & 15 & 1 & 1, 0.05 & 0.25, 0.05 & 0.5, 0.1 & 15 & 7 \\
MixedShapesSmallTrain & 0.12 & 7 & 1 & 0.25, 0.05 & 0.5, 0.05 & 0.5, 0.2 & 15 & 7 \\
MoteStrain & 0.02 & 8 & 0.1 & 0.5, 0.2 & 0.1, 0.1 & 0.1, 0.05 & 0 & 1 \\
NonInvasiveFetalECGThorax1 & 0 & 0 & 1 & 1, 0.05 & 0.25, 0.1 & 0.25, 0.05 & 5 & 2 \\
NonInvasiveFetalECGThorax2 & 0 & 0 & 1 & 0.1, 0.05 & 0.25, 0.05 & 0.25, 0.05 & 2 & 0 \\
OliveOil & 0 & 15 & 0.01 & 0, 0.05 & 0.1, 0.05 & 0.1, 0.05 & 15 & 15 \\
OSULeaf & 0.06 & 15 & 0.1 & 1, 0.2 & 0.1, 0.2 & 0.1, 0.2 & 7 & 15 \\
PhalangesOutlinesCorrect & 0 & 0 & 10 & 0.25, 0.05 & 0.1, 0.1 & 0.1, 0.05 & 0 & 0 \\
Phoneme & 0.14 & 15 & 0.1 & 0.1, 0.05 & 0.5, 0.05 & 0.25, 0.1 & 0 & 0 \\
PickupGestureWiimoteZ & 0.18 & 15 & 10 & 0, 0.1 & 0.5, 0.1 & 0.25, 0.1 & 5 & 15 \\
PigAirwayPressure & 0.06 & 15 & 0.1 & 0, 0.05 & 0.25, 0.05 & 0.1, 0.1 & 15 & 15 \\
PigArtPressure & 0.04 & 15 & 0.1 & 0.25, 0.1 & 0.1, 0.2 & 0.1, 0.2 & 15 & 15 \\
PigCVP & 0.06 & 15 & 0.1 & 0, 0.2 & 0.1, 0.2 & 0.1, 0.2 & 7 & 15 \\
PLAID & 0.12 & 15 & 1 & 0.5, 0.1 & 0.25, 0.1 & 0.25, 0.05 & 15 & 15 \\
Plane & 0.06 & 14 & 0.01 & 0.1, 0.05 & 0.1, 0.1 & 0.1, 0.05 & 14 & 14 \\
PowerCons & 0.04 & 5 & 10 & 0.5, 0.05 & 0.25, 0.1 & 0.25, 0.05 & 14 & 14 \\
ProximalPhalanxOutlineAgeGroup & 0 & 0 & 1 & 1, 0.05 & 0.1, 0.05 & 0.1, 0.05 & 1 & 2 \\
ProximalPhalanxOutlineCorrect & 0.02 & 1 & 1 & 0.1, 0.05 & 0.1, 0.05 & 0.1, 0.05 & 0 & 0 \\
ProximalPhalanxTW & 0.04 & 8 & 0.1 & 0.25, 0.05 & 0.1, 0.05 & 0.1, 0.05 & 3 & 8 \\
RefrigerationDevices & 0.08 & 15 & 1 & 0, 0.2 & 0.1, 0.2 & 0.1, 0.1 & 0 & 0 \\
Rock & 0 & 15 & 1 & 0.25, 0.05 & 1, 0.05 & 0.5, 0.2 & 15 & 15 \\
ScreenType & 0.16 & 15 & 0.01 & 0.5, 0.1 & 0.1, 0.2 & 0.1, 0.05 & 5 & 15 \\
SemgHandGenderCh2 & 0.02 & 15 & 0.1 & 0, 0.05 & 0.1, 0.05 & 0.25, 0.2 & 15 & 15 \\
SemgHandMovementCh2 & 0.02 & 15 & 0.1 & 0.5, 0.05 & 0.1, 0.05 & 0.1, 0.05 & 15 & 15 \\
SemgHandSubjectCh2 & 0.04 & 15 & 0.1 & 0, 0.05 & 0.1, 0.1 & 0.1, 0.05 & 15 & 15 \\
ShakeGestureWiimoteZ & 0.06 & 5 & 1 & 0, 0.05 & 0.25, 0.05 & 0.5, 0.05 & 7 & 15 \\
ShapeletSim & 0.12 & 7 & 1 & 0.1, 0.1 & 0.5, 0.2 & 0.5, 0.1 & 5 & 15 \\
ShapesAll & 0.04 & 15 & 1 & 0.1, 0.05 & 0.1, 0.1 & 0.1, 0.1 & 10 & 10 \\
SmallKitchenAppliances & 0.16 & 15 & 0.01 & 0, 0.2 & 1, 0.05 & 1, 0.05 & 5 & 14 \\
SmoothSubspace & 0.08 & 1 & 10 & 0, 0.05 & 0.5, 0.1 & 0.5, 0.2 & 0 & 0 \\
SonyAIBORobotSurface1 & 0 & 0 & 1 & 0.1, 0.2 & 1, 0.05 & 0.5, 0.05 & 7 & 7 \\
SonyAIBORobotSurface2 & 0 & 1 & 0.1 & 0.5, 0.2 & 0.1, 0.1 & 0.1, 0.05 & 7 & 6 \\
StarLightCurves & 0.16 & 15 & 0.1 & 0.5, 0.2 & 0.1, 0.1 & 0.1, 0.1 & 15 & 15 \\
Strawberry & 0 & 0 & 0.1 & 0.1, 0.05 & 0.1, 0.05 & 0.1, 0.05 & 12 & 5 \\
SwedishLeaf & 0.04 & 5 & 1 & 0.25, 0.2 & 0.25, 0.1 & 0.25, 0.2 & 13 & 5 \\
Symbols & 0.08 & 15 & 0.1 & 1, 0.05 & 0.25, 0.1 & 0.25, 0.2 & 15 & 15 \\
SyntheticControl & 0.08 & 3 & 0.1 & 0, 0.1 & 1, 0.1 & 1, 0.1 & 2 & 3 \\
ToeSegmentation1 & 0.08 & 15 & 1 & 1, 0.2 & 1, 0.1 & 0.1, 0.1 & 5 & 2 \\
ToeSegmentation2 & 0.06 & 15 & 0.01 & 0.1, 0.1 & 0.1, 0.05 & 0.5, 0.2 & 7 & 7 \\
Trace & 0.04 & 15 & 0.01 & 0.5, 0.05 & 0.1, 0.05 & 0.25, 0.05 & 2 & 5 \\
TwoLeadECG & 0.06 & 8 & 0.01 & 0, 0.05 & 0.1, 0.1 & 0.1, 0.1 & 8 & 0 \\
TwoPatterns & 0.06 & 13 & 1 & 0, 0.05 & 0.25, 0.1 & 0.25, 0.1 & 7 & 7 \\
UMD & 0.06 & 15 & 0.01 & 0, 0.05 & 0.1, 0.05 & 0.1, 0.05 & 2 & 5 \\
UWaveGestureLibraryAll & 0.04 & 15 & 1 & 0.5, 0.05 & 0.25, 0.05 & 0.5, 0.05 & 15 & 15 \\
UWaveGestureLibraryX & 0.04 & 15 & 0.1 & 0.5, 0.05 & 0.5, 0.2 & 0.5, 0.2 & 6 & 6 \\
UWaveGestureLibraryY & 0.04 & 15 & 1 & 0.1, 0.05 & 0.5, 0.05 & 0.5, 0.05 & 6 & 6 \\
UWaveGestureLibraryZ & 0.04 & 15 & 1 & 0, 0.1 & 0.5, 0.1 & 0.5, 0.05 & 15 & 15 \\
Wafer & 0.02 & 2 & 1 & 1, 0.05 & 0.5, 0.05 & 0.25, 0.05 & 15 & 15 \\
Wine & 0 & 15 & 0.01 & 0, 0.05 & 0.1, 0.05 & 0.1, 0.05 & 15 & 15 \\
WordSynonyms & 0.1 & 15 & 1 & 0.1, 0.05 & 0.5, 0.2 & 0.5, 0.1 & 7 & 15 \\
Worms & 0.04 & 15 & 0.1 & 0, 0.2 & 0.1, 0.05 & 0.1, 0.2 & 15 & 15 \\
WormsTwoClass & 0.08 & 15 & 0.1 & 0.1, 0.1 & 0.1, 0.05 & 0.1, 0.2 & 15 & 15 \\
Yoga & 0.1 & 9 & 0.1 & 1, 0.1 & 0.1, 0.1 & 0.1, 0.1 & 15 & 15 \\
\end{longtable}
\endgroup

%% file: supplement_tables/S_friedman.tex
\begin{table}[!ht]
\centering
\caption{Friedman tests of the differences among the $14$ measures, with datasets as blocks (z-normalised series).}\label{tab:S-friedman}
\small\setlength{\tabcolsep}{4pt}
\begin{tabular}{llrr}
\toprule
Experiment & Outcome & Datasets & $p$ \\
\midrule
Single outlier & Slope & 128 & $5.6\times 10^{-306}$ \\
Single outlier & Relative inflation, $M=16$ & 128 & $2.5\times 10^{-289}$ \\
Multiple outliers & Relative inflation, $\varepsilon=5\%$ & 128 & $7.1\times 10^{-251}$ \\
Multiple outliers & Relative inflation, $\varepsilon=10\%$ & 128 & $1.1\times 10^{-245}$ \\
Multiple outliers & Relative inflation, $\varepsilon=20\%$ & 128 & $1.0\times 10^{-238}$ \\
NN preservation (joint) & Preservation, $\varepsilon=5\%$ & 128 & $6.4\times 10^{-262}$ \\
NN preservation (joint) & Preservation, $\varepsilon=10\%$ & 128 & $2.9\times 10^{-260}$ \\
NN preservation (joint) & Preservation, $\varepsilon=20\%$ & 128 & $7.0\times 10^{-252}$ \\
NN preservation (joint) & AUC & 128 & $2.7\times 10^{-272}$ \\
NN preservation (per measure) & AUC & 128 & $1.0\times 10^{-269}$ \\
1-NN & Clean accuracy & 128 & $3.0\times 10^{-62}$ \\
1-NN & Relative drop, $\varepsilon=5\%$ & 128 & $6.0\times 10^{-140}$ \\
1-NN & Relative drop, $\varepsilon=10\%$ & 128 & $1.0\times 10^{-156}$ \\
1-NN & Relative drop, $\varepsilon=20\%$ & 128 & $1.4\times 10^{-186}$ \\
\bottomrule
\end{tabular}
\end{table}

%% file: supplement_tables/S_tests_u1u2.tex
\begin{table}[!ht]
\centering
\caption{Single-outlier growth (slope and relative inflation at $M=16$) and multiple point outliers (relative inflation) on $128$ UCR datasets (z-normalised, test split): \texttt{KAD$_1$} ($L=7$) against each other measure. Each cell is $a$--$b$--$c$ ($p$): datasets on which \texttt{KAD$_1$} ($L=7$) is better, equal, worse, and the Holm-adjusted $p$-value of a two-sided Wilcoxon signed-rank test over the $13$ rows of the column.}\label{tab:S-tests-u1u2}
\footnotesize\setlength{\tabcolsep}{3pt}
\begin{tabular}{lrrrrr}
\toprule
& \multicolumn{2}{c}{Single outlier} & \multicolumn{3}{c}{Multiple outliers} \\ \cmidrule(lr){2-3}\cmidrule(lr){4-6}
Measure & Slope & $M=16$ & $\varepsilon=5\%$ & $\varepsilon=10\%$ & $\varepsilon=20\%$ \\
\midrule
\texttt{KAD$_2$} ($L{=}7$) & 36--0--92 ($<0.001$) & 127--0--1 ($<0.001$) & 123--0--5 ($<0.001$) & 123--0--5 ($<0.001$) & 115--0--13 ($<0.001$) \\
\texttt{KAD$_1$} (tuned) & 54--18--56 ($<0.001$) & 56--18--54 (0.005) & 56--18--54 (0.028) & 56--18--54 (0.043) & 57--18--53 (0.11) \\
\texttt{KAD$_2$} (tuned) & 46--0--82 (0.008) & 128--0--0 ($<0.001$) & 122--0--6 ($<0.001$) & 122--0--6 ($<0.001$) & 115--0--13 ($<0.001$) \\
Manhattan ($L_1$) & 128--0--0 ($<0.001$) & 128--0--0 ($<0.001$) & 128--0--0 ($<0.001$) & 128--0--0 ($<0.001$) & 126--0--2 ($<0.001$) \\
\texttt{ED} & 101--0--27 ($<0.001$) & 128--0--0 ($<0.001$) & 127--0--1 ($<0.001$) & 125--0--3 ($<0.001$) & 124--0--4 ($<0.001$) \\
\texttt{DTW} & 119--0--9 ($<0.001$) & 128--0--0 ($<0.001$) & 127--0--1 ($<0.001$) & 127--0--1 ($<0.001$) & 127--0--1 ($<0.001$) \\
\texttt{cDTW} & 109--0--19 ($<0.001$) & 128--0--0 ($<0.001$) & 126--0--2 ($<0.001$) & 126--0--2 ($<0.001$) & 126--0--2 ($<0.001$) \\
\texttt{MSM} & 128--0--0 ($<0.001$) & 128--0--0 ($<0.001$) & 128--0--0 ($<0.001$) & 128--0--0 ($<0.001$) & 127--0--1 ($<0.001$) \\
\texttt{ERP} & 128--0--0 ($<0.001$) & 128--0--0 ($<0.001$) & 128--0--0 ($<0.001$) & 128--0--0 ($<0.001$) & 128--0--0 ($<0.001$) \\
\texttt{LCSS} & 0--0--128 ($<0.001$) & 1--0--127 ($<0.001$) & 31--0--97 ($<0.001$) & 31--0--97 ($<0.001$) & 28--0--100 ($<0.001$) \\
\texttt{EDR} & 0--0--128 ($<0.001$) & 2--0--126 ($<0.001$) & 26--0--102 ($<0.001$) & 26--0--102 ($<0.001$) & 24--0--104 ($<0.001$) \\
\texttt{Straw-med} & 15--0--113 ($<0.001$) & 17--0--111 ($<0.001$) & 18--0--110 ($<0.001$) & 19--0--109 ($<0.001$) & 22--0--106 ($<0.001$) \\
\texttt{Straw-mean} & 28--0--100 ($<0.001$) & 97--0--31 ($<0.001$) & 70--0--58 ($<0.001$) & 62--0--66 (0.005) & 51--0--77 (0.77) \\
\bottomrule
\end{tabular}
\end{table}

%% file: supplement_tables/S_tests_u3.tex
\begin{table}[!ht]
\centering
\caption{Nearest-neighbour preservation (joint filter): preservation rate and AUC on $128$ UCR datasets (z-normalised, test split): \texttt{KAD$_1$} ($L=7$) against each other measure. Each cell is $a$--$b$--$c$ ($p$): datasets on which \texttt{KAD$_1$} ($L=7$) is better, equal, worse, and the Holm-adjusted $p$-value of a two-sided Wilcoxon signed-rank test over the $13$ rows of the column.}\label{tab:S-tests-u3}
\footnotesize\setlength{\tabcolsep}{3pt}
\begin{tabular}{lrrrr}
\toprule
Measure & $\varepsilon=5\%$ & $\varepsilon=10\%$ & $\varepsilon=20\%$ & AUC \\
\midrule
\texttt{KAD$_2$} ($L{=}7$) & 123--5--0 ($<0.001$) & 112--16--0 ($<0.001$) & 71--57--0 ($<0.001$) & 128--0--0 ($<0.001$) \\
\texttt{KAD$_1$} (tuned) & 47--51--30 ($<0.001$) & 43--50--35 (0.006) & 24--88--16 (0.023) & 57--21--50 (0.003) \\
\texttt{KAD$_2$} (tuned) & 123--5--0 ($<0.001$) & 112--16--0 ($<0.001$) & 71--57--0 ($<0.001$) & 128--0--0 ($<0.001$) \\
Manhattan ($L_1$) & 122--6--0 ($<0.001$) & 111--17--0 ($<0.001$) & 70--57--1 ($<0.001$) & 127--0--1 ($<0.001$) \\
\texttt{ED} & 123--5--0 ($<0.001$) & 113--15--0 ($<0.001$) & 71--57--0 ($<0.001$) & 128--0--0 ($<0.001$) \\
\texttt{DTW} & 123--5--0 ($<0.001$) & 113--15--0 ($<0.001$) & 71--57--0 ($<0.001$) & 128--0--0 ($<0.001$) \\
\texttt{cDTW} & 123--5--0 ($<0.001$) & 113--15--0 ($<0.001$) & 71--57--0 ($<0.001$) & 128--0--0 ($<0.001$) \\
\texttt{MSM} & 122--6--0 ($<0.001$) & 112--16--0 ($<0.001$) & 71--56--1 ($<0.001$) & 128--0--0 ($<0.001$) \\
\texttt{ERP} & 117--6--5 ($<0.001$) & 109--16--3 ($<0.001$) & 70--56--2 ($<0.001$) & 126--0--2 ($<0.001$) \\
\texttt{LCSS} & 5--7--116 ($<0.001$) & 3--3--122 ($<0.001$) & 0--10--118 ($<0.001$) & 4--0--124 ($<0.001$) \\
\texttt{EDR} & 6--6--116 ($<0.001$) & 4--5--119 ($<0.001$) & 0--8--120 ($<0.001$) & 5--1--122 ($<0.001$) \\
\texttt{Straw-med} & 20--3--105 ($<0.001$) & 16--4--108 ($<0.001$) & 9--13--106 ($<0.001$) & 18--0--110 ($<0.001$) \\
\texttt{Straw-mean} & 53--13--62 (0.031) & 40--11--77 ($<0.001$) & 13--33--82 ($<0.001$) & 52--0--76 (0.004) \\
\bottomrule
\end{tabular}
\end{table}

%% file: supplement_tables/S_u3_permeasure.tex
\begin{table}[!ht]
\centering
\caption{Nearest-neighbour preservation with the per-measure filter: each measure is evaluated on $40$ triplets that it orders correctly when clean (z-normalised, test split). Median [IQR] across $128$ datasets. Compare Table~\ref{tab:scenario-nn}.}\label{tab:S-u3-permeasure}
\footnotesize\setlength{\tabcolsep}{3pt}
\begin{tabular}{lrrrr}
\toprule
Measure & $\varepsilon=5\%$ & $\varepsilon=10\%$ & $\varepsilon=20\%$ & AUC \\
\midrule
\texttt{Straw-med} & 0.97 [0.90, 1.00] & 0.97 [0.72, 1.00] & 0.85 [0.28, 0.97] & 0.95 [0.72, 0.99] \\
\texttt{EDR} & 0.94 [0.85, 0.97] & 0.85 [0.69, 0.93] & 0.70 [0.41, 0.82] & 0.85 [0.70, 0.92] \\
\texttt{LCSS} & 0.95 [0.85, 0.97] & 0.85 [0.67, 0.93] & 0.66 [0.33, 0.82] & 0.83 [0.67, 0.92] \\
\texttt{Straw-mean} & 0.70 [0.07, 0.93] & 0.50 [0.00, 0.85] & 0.33 [0.00, 0.72] & 0.57 [0.11, 0.85] \\
\texttt{KAD$_1$} ($L{=}7$) & 0.62 [0.38, 0.76] & 0.29 [0.07, 0.50] & 0.03 [0.00, 0.10] & 0.40 [0.25, 0.54] \\
\texttt{KAD$_1$} (tuned) & 0.57 [0.34, 0.75] & 0.28 [0.05, 0.47] & 0.00 [0.00, 0.07] & 0.37 [0.22, 0.51] \\
Manhattan ($L_1$) & 0.38 [0.10, 0.57] & 0.05 [0.00, 0.23] & 0.00 [0.00, 0.00] & 0.24 [0.13, 0.36] \\
\texttt{ERP} & 0.35 [0.07, 0.57] & 0.05 [0.00, 0.20] & 0.00 [0.00, 0.00] & 0.21 [0.11, 0.34] \\
\texttt{KAD$_2$} ($L{=}7$) & 0.24 [0.03, 0.46] & 0.00 [0.00, 0.12] & 0.00 [0.00, 0.00] & 0.19 [0.09, 0.29] \\
\texttt{KAD$_2$} (tuned) & 0.21 [0.03, 0.48] & 0.00 [0.00, 0.07] & 0.00 [0.00, 0.00] & 0.16 [0.07, 0.28] \\
\texttt{MSM} & 0.03 [0.00, 0.33] & 0.00 [0.00, 0.03] & 0.00 [0.00, 0.00] & 0.09 [0.03, 0.21] \\
\texttt{ED} & 0.00 [0.00, 0.10] & 0.00 [0.00, 0.00] & 0.00 [0.00, 0.00] & 0.08 [0.03, 0.13] \\
\texttt{cDTW} & 0.00 [0.00, 0.10] & 0.00 [0.00, 0.00] & 0.00 [0.00, 0.00] & 0.08 [0.03, 0.14] \\
\texttt{DTW} & 0.00 [0.00, 0.05] & 0.00 [0.00, 0.00] & 0.00 [0.00, 0.00] & 0.08 [0.04, 0.12] \\
\bottomrule
\end{tabular}
\end{table}

%% file: supplement_tables/S-pd-slope.tex
\begin{landscape}
\begingroup
\scriptsize
\setlength{\tabcolsep}{2.5pt}
\begin{longtable}{lrrrrrrrrrrrrrr}
\caption{Asymptotic slope of $\Delta\mathcal{D}$ against $M$ per dataset (z-normalised, test split; median over $40$ pairs). \texttt{cDTW} has a band of $\pm 7$ points. Lower is more resistant. $K_p^{7}$: \texttt{KAD$_p$} with $L=7$; $K_p^{\ast}$: tuned \texttt{KAD$_p$}. The best value of each row is in bold.}\label{tab:S-pd-slope}\\
\toprule
Dataset & $K_1^{7}$ & $K_2^{7}$ & $K_1^{\ast}$ & $K_2^{\ast}$ & Man. & ED & DTW & cDTW & MSM & ERP & LCSS & EDR & SMed & SMean \\
\midrule
\endfirsthead
\multicolumn{15}{l}{\emph{Table~\ref{tab:S-pd-slope}, continued}}\\
\toprule
Dataset & $K_1^{7}$ & $K_2^{7}$ & $K_1^{\ast}$ & $K_2^{\ast}$ & Man. & ED & DTW & cDTW & MSM & ERP & LCSS & EDR & SMed & SMean \\
\midrule
\endhead
\midrule
\multicolumn{15}{r}{\emph{Continued on next page}}\\
\endfoot
\bottomrule
\endlastfoot
ACSF1 & 0.25 & 0.20 & 0.15 & 0.11 & 1.00 & 0.71 & 0.70 & 0.70 & 1.00 & 1.00 & \textbf{0.00} & \textbf{0.00} & \textbf{0.00} & 0.71 \\
Adiac & 0.24 & 0.48 & 1.00 & 0.33 & 1.00 & 1.00 & 1.00 & 0.99 & 1.00 & 1.00 & \textbf{0.00} & \textbf{0.00} & 1.00 & 0.58 \\
AllGestureWiimoteX & 0.30 & 0.09 & 0.30 & 0.07 & 1.00 & 0.35 & 0.61 & 0.37 & 1.00 & 1.00 & \textbf{0.00} & \textbf{0.00} & \textbf{0.00} & 0.03 \\
AllGestureWiimoteY & 0.30 & 0.09 & 0.27 & 0.21 & 1.00 & 0.35 & 0.60 & 0.38 & 1.00 & 1.00 & \textbf{0.00} & \textbf{0.00} & \textbf{0.00} & 0.02 \\
AllGestureWiimoteZ & 0.28 & 0.14 & 0.24 & 0.38 & 1.00 & 0.49 & 0.80 & 0.52 & 1.00 & 1.00 & \textbf{0.00} & \textbf{0.00} & \textbf{0.00} & 0.03 \\
ArrowHead & 0.32 & 0.32 & 0.37 & 0.19 & 1.00 & 0.88 & 0.88 & 0.94 & 1.00 & 1.00 & \textbf{0.00} & \textbf{0.00} & \textbf{0.00} & 0.18 \\
Beef & 0.27 & 0.30 & 0.57 & 0.86 & 1.00 & 0.86 & 0.86 & 0.90 & 1.00 & 1.00 & \textbf{0.00} & \textbf{0.00} & \textbf{0.00} & 0.14 \\
BeetleFly & 0.44 & 0.11 & 0.44 & 0.08 & 1.00 & 0.37 & 0.66 & 0.41 & 1.00 & 1.00 & \textbf{0.00} & \textbf{0.00} & \textbf{0.00} & 0.02 \\
\end{longtable}
\endgroup
\end{landscape}

%% file: supplement_tables/S-pd-infl10.tex
\begin{landscape}
\begingroup
\scriptsize
\setlength{\tabcolsep}{2.5pt}
\begin{longtable}{lrrrrrrrrrrrrrr}
\caption{Relative inflation $(\mathcal{D}_{\varepsilon}-\mathcal{D})/\mathcal{D}$ at $\varepsilon=10\%$ per dataset (z-normalised, test split; mean over $40$ pairs). Lower is better. $K_p^{7}$: \texttt{KAD$_p$} with $L=7$; $K_p^{\ast}$: tuned \texttt{KAD$_p$}. The best value of each row is in bold.}\label{tab:S-pd-infl10}\\
\toprule
Dataset & $K_1^{7}$ & $K_2^{7}$ & $K_1^{\ast}$ & $K_2^{\ast}$ & Man. & ED & DTW & cDTW & MSM & ERP & LCSS & EDR & SMed & SMean \\
\midrule
\endfirsthead
\multicolumn{15}{l}{\emph{Table~\ref{tab:S-pd-infl10}, continued}}\\
\toprule
Dataset & $K_1^{7}$ & $K_2^{7}$ & $K_1^{\ast}$ & $K_2^{\ast}$ & Man. & ED & DTW & cDTW & MSM & ERP & LCSS & EDR & SMed & SMean \\
\midrule
\endhead
\midrule
\multicolumn{15}{r}{\emph{Continued on next page}}\\
\endfoot
\bottomrule
\endlastfoot
ACSF1 & 2.58 & 9.04 & 2.31 & 8.30 & 8.34 & 18.64 & 15.92 & 15.96 & 6.85 & 8.17 & \textbf{0.35} & \textbf{0.35} & 0.39 & 18.64 \\
Adiac & \textbf{3.66} & 15.83 & 14.47 & 13.75 & 14.47 & 36.66 & 36.66 & 67.79 & 17.38 & 18.90 & 7.95 & 7.78 & 36.66 & 21.40 \\
AllGestureWiimoteX & 0.44 & 0.41 & 0.44 & 0.39 & 0.76 & 0.73 & 2.38 & 0.91 & 1.11 & 1.14 & 0.31 & 0.63 & \textbf{0.01} & 0.09 \\
AllGestureWiimoteY & 0.48 & 0.42 & 0.46 & 0.59 & 0.94 & 0.82 & 2.46 & 1.30 & 1.52 & 1.30 & 0.91 & 0.93 & \textbf{0.00} & 0.13 \\
AllGestureWiimoteZ & 0.68 & 0.85 & 0.64 & 1.34 & 1.39 & 1.56 & 4.02 & 2.22 & 1.70 & 1.73 & 0.34 & 0.31 & \textbf{0.00} & 0.35 \\
ArrowHead & 1.21 & 3.29 & 1.36 & 2.62 & 2.77 & 6.46 & 6.46 & 15.67 & 3.15 & 3.40 & 0.28 & 0.20 & \textbf{0.04} & 1.57 \\
Beef & 1.35 & 3.63 & 2.09 & 7.08 & 3.18 & 7.08 & 7.08 & 10.77 & 5.90 & 3.18 & 0.25 & 0.19 & \textbf{0.04} & 1.85 \\
BeetleFly & 0.33 & 0.50 & 0.33 & 0.47 & 0.50 & 0.84 & 3.87 & 1.20 & 10.56 & 1.05 & 0.13 & 0.13 & \textbf{0.00} & 0.05 \\
\end{longtable}
\endgroup
\end{landscape}

%% file: supplement_tables/S-pd-auc.tex
\begin{landscape}
\begingroup
\scriptsize
\setlength{\tabcolsep}{2.5pt}
\begin{longtable}{lrrrrrrrrrrrrrr}
\caption{Nearest-neighbour preservation AUC per dataset (z-normalised, test split, joint filter, $40$ triplets). Higher is better. $K_p^{7}$: \texttt{KAD$_p$} with $L=7$; $K_p^{\ast}$: tuned \texttt{KAD$_p$}. The best value of each row is in bold.}\label{tab:S-pd-auc}\\
\toprule
Dataset & $K_1^{7}$ & $K_2^{7}$ & $K_1^{\ast}$ & $K_2^{\ast}$ & Man. & ED & DTW & cDTW & MSM & ERP & LCSS & EDR & SMed & SMean \\
\midrule
\endfirsthead
\multicolumn{15}{l}{\emph{Table~\ref{tab:S-pd-auc}, continued}}\\
\toprule
Dataset & $K_1^{7}$ & $K_2^{7}$ & $K_1^{\ast}$ & $K_2^{\ast}$ & Man. & ED & DTW & cDTW & MSM & ERP & LCSS & EDR & SMed & SMean \\
\midrule
\endhead
\midrule
\multicolumn{15}{r}{\emph{Continued on next page}}\\
\endfoot
\bottomrule
\endlastfoot
ACSF1 & 0.54 & 0.17 & 0.56 & 0.19 & 0.27 & 0.09 & 0.06 & 0.07 & 0.23 & 0.23 & 0.95 & \textbf{0.96} & 0.76 & 0.09 \\
Adiac & 0.29 & 0.05 & 0.12 & 0.07 & 0.12 & 0.03 & 0.03 & 0.02 & 0.07 & 0.07 & 0.56 & \textbf{0.70} & 0.03 & 0.04 \\
AllGestureWiimoteX & 0.54 & 0.29 & 0.54 & 0.34 & 0.29 & 0.13 & 0.10 & 0.15 & 0.26 & 0.29 & 0.66 & 0.43 & 0.85 & \textbf{0.90} \\
AllGestureWiimoteY & 0.56 & 0.38 & 0.60 & 0.21 & 0.31 & 0.14 & 0.11 & 0.16 & 0.23 & 0.33 & 0.57 & 0.51 & \textbf{0.99} & 0.95 \\
AllGestureWiimoteZ & 0.58 & 0.28 & 0.62 & 0.14 & 0.34 & 0.11 & 0.09 & 0.13 & 0.32 & 0.37 & 0.84 & 0.80 & \textbf{0.99} & 0.92 \\
ArrowHead & 0.36 & 0.11 & 0.34 & 0.14 & 0.18 & 0.04 & 0.04 & 0.03 & 0.15 & 0.14 & 0.95 & 0.94 & \textbf{1.00} & 0.34 \\
Beef & 0.55 & 0.36 & 0.46 & 0.17 & 0.39 & 0.17 & 0.17 & 0.17 & 0.05 & 0.38 & 0.91 & 0.92 & \textbf{1.00} & 0.53 \\
BeetleFly & 0.43 & 0.23 & 0.43 & 0.25 & 0.28 & 0.13 & 0.04 & 0.11 & 0.02 & 0.24 & 0.81 & 0.79 & \textbf{1.00} & 0.94 \\
\end{longtable}
\endgroup
\end{landscape}

%% file: supplement_tables/S-pd-acc.tex
\begin{landscape}
\begingroup
\scriptsize
\setlength{\tabcolsep}{2.5pt}
\begin{longtable}{lrrrrrrrrrrrrrr}
\caption{Clean 1-NN test accuracy per dataset (z-normalised). \texttt{cDTW} has a tuned band. Higher is better. $K_p^{7}$: \texttt{KAD$_p$} with $L=7$; $K_p^{\ast}$: tuned \texttt{KAD$_p$}. The best value of each row is in bold.}\label{tab:S-pd-acc}\\
\toprule
Dataset & $K_1^{7}$ & $K_2^{7}$ & $K_1^{\ast}$ & $K_2^{\ast}$ & Man. & ED & DTW & cDTW & MSM & ERP & LCSS & EDR & SMed & SMean \\
\midrule
\endfirsthead
\multicolumn{15}{l}{\emph{Table~\ref{tab:S-pd-acc}, continued}}\\
\toprule
Dataset & $K_1^{7}$ & $K_2^{7}$ & $K_1^{\ast}$ & $K_2^{\ast}$ & Man. & ED & DTW & cDTW & MSM & ERP & LCSS & EDR & SMed & SMean \\
\midrule
\endhead
\midrule
\multicolumn{15}{r}{\emph{Continued on next page}}\\
\endfoot
\bottomrule
\endlastfoot
ACSF1 & 0.820 & 0.660 & 0.830 & 0.660 & \textbf{0.840} & 0.540 & 0.620 & 0.570 & 0.820 & 0.820 & 0.630 & 0.640 & 0.580 & 0.540 \\
Adiac & 0.591 & 0.609 & 0.598 & 0.606 & 0.598 & 0.611 & 0.611 & 0.609 & \textbf{0.616} & 0.614 & 0.448 & 0.448 & 0.611 & 0.601 \\
AllGestureWiimoteX & 0.551 & 0.529 & 0.551 & 0.526 & 0.549 & 0.516 & \textbf{0.717} & 0.686 & 0.670 & 0.700 & 0.610 & 0.647 & 0.519 & 0.551 \\
AllGestureWiimoteY & 0.591 & 0.560 & 0.584 & 0.569 & 0.584 & 0.569 & 0.724 & \textbf{0.744} & 0.699 & 0.694 & 0.697 & 0.710 & 0.569 & 0.581 \\
AllGestureWiimoteZ & 0.481 & 0.461 & 0.471 & 0.454 & 0.483 & 0.454 & \textbf{0.649} & 0.641 & 0.573 & 0.584 & 0.599 & 0.577 & 0.461 & 0.467 \\
ArrowHead & 0.794 & 0.794 & 0.800 & 0.771 & 0.794 & 0.800 & 0.800 & \textbf{0.811} & 0.794 & 0.777 & 0.771 & 0.749 & 0.800 & 0.794 \\
Beef & 0.633 & 0.633 & 0.633 & 0.667 & 0.633 & 0.667 & 0.667 & \textbf{0.700} & 0.533 & 0.600 & \textbf{0.700} & 0.633 & 0.667 & 0.667 \\
BeetleFly & 0.650 & 0.750 & 0.750 & 0.750 & 0.650 & 0.750 & 0.650 & 0.700 & 0.600 & 0.600 & \textbf{0.850} & 0.750 & \textbf{0.850} & 0.800 \\
\end{longtable}
\endgroup
\end{landscape}

%% file: supplement_tables/S-pd-drop10.tex
\begin{landscape}
\begingroup
\scriptsize
\setlength{\tabcolsep}{2.5pt}
\begin{longtable}{lrrrrrrrrrrrrrr}
\caption{Relative 1-NN accuracy drop (\%) at $\varepsilon=10\%$ per dataset (z-normalised; mean accuracy over $5$ contaminations). \texttt{cDTW} has a tuned band. Lower is better. $K_p^{7}$: \texttt{KAD$_p$} with $L=7$; $K_p^{\ast}$: tuned \texttt{KAD$_p$}. The best value of each row is in bold.}\label{tab:S-pd-drop10}\\
\toprule
Dataset & $K_1^{7}$ & $K_2^{7}$ & $K_1^{\ast}$ & $K_2^{\ast}$ & Man. & ED & DTW & cDTW & MSM & ERP & LCSS & EDR & SMed & SMean \\
\midrule
\endfirsthead
\multicolumn{15}{l}{\emph{Table~\ref{tab:S-pd-drop10}, continued}}\\
\toprule
Dataset & $K_1^{7}$ & $K_2^{7}$ & $K_1^{\ast}$ & $K_2^{\ast}$ & Man. & ED & DTW & cDTW & MSM & ERP & LCSS & EDR & SMed & SMean \\
\midrule
\endhead
\midrule
\multicolumn{15}{r}{\emph{Continued on next page}}\\
\endfoot
\bottomrule
\endlastfoot
ACSF1 & \textbf{$-$0.5} & 5.8 & 0.5 & 0.6 & 1.4 & 34.8 & 46.1 & 53.0 & 4.4 & 1.5 & $-$0.3 & 0.6 & 34.8 & 34.8 \\
Adiac & \textbf{$-$0.9} & 45.5 & $-$0.2 & 27.1 & $-$0.2 & 84.4 & 84.4 & 87.7 & 1.1 & 38.3 & 25.3 & 5.6 & 84.4 & 83.7 \\
AllGestureWiimoteX & 6.6 & 1.3 & 6.6 & 1.7 & 1.4 & 4.7 & 72.9 & 28.5 & 2.4 & 4.8 & 3.8 & $-$0.4 & \textbf{$-$0.7} & 10.7 \\
AllGestureWiimoteY & 2.1 & \textbf{$-$2.7} & 1.8 & 0.1 & $-$0.5 & 5.0 & 36.8 & 21.4 & 0.4 & $-$0.2 & 5.6 & 0.8 & 0.1 & 7.5 \\
AllGestureWiimoteZ & 0.7 & 1.1 & $-$0.4 & 5.5 & $-$0.3 & 11.7 & 73.1 & 45.9 & \textbf{$-$1.2} & 7.4 & 8.9 & 2.0 & 0.4 & 13.3 \\
ArrowHead & 0.6 & 0.1 & 1.6 & \textbf{$-$4.9} & 1.0 & 24.9 & 24.9 & 27.7 & $-$0.7 & $-$1.2 & $-$0.7 & $-$1.4 & 0.0 & 25.2 \\
Beef & 3.2 & 6.3 & 0.0 & 26.0 & 0.0 & 26.0 & 26.0 & 34.3 & \textbf{$-$6.2} & 1.1 & 1.0 & 0.0 & 5.0 & 30.0 \\
BeetleFly & $-$1.5 & 12.0 & 10.7 & 9.3 & $-$1.5 & 6.7 & \textbf{$-$21.5} & $-$12.9 & $-$3.3 & $-$3.3 & 0.0 & $-$6.7 & 0.0 & 2.5 \\
\end{longtable}
\endgroup
\end{landscape}

%% file: supplement_tables/S_raw_notnormalised.tex
\begin{table}[!ht]
\centering
\caption{Raw (not normalised) against z-normalised series, the $38$ datasets not distributed z-normalised, $14$ measures: Spearman correlation of the orderings of the measures and paired Wilcoxon tests per measure with Holm's correction over the $14$ measures.}\label{tab:S-raw-notnormalised}
\footnotesize\setlength{\tabcolsep}{4pt}
\begin{tabular}{lrrr}
\toprule
Outcome & Spearman & Measures with $p_{\mathrm{Holm}}<0.05$ & Smallest $p_{\mathrm{Holm}}$ \\
\midrule
Single outlier: slope & 1.00 & 6.0 & 0.000 \\
Single outlier: relative inflation, $M=16$ & 0.99 & 12.0 & 0.000 \\
Multiple outliers: inflation 5\% & 0.95 & 11.0 & 0.000 \\
Multiple outliers: inflation 10\% & 0.96 & 11.0 & 0.000 \\
Multiple outliers: inflation 20\% & 0.96 & 11.0 & 0.000 \\
NN preservation: preservation 5\% & 0.91 & 10.0 & 0.000 \\
NN preservation: preservation 10\% & 0.92 & 11.0 & 0.000 \\
NN preservation: preservation 20\% & 0.86 & 12.0 & 0.000 \\
NN preservation: AUC & 0.91 & 11.0 & 0.000 \\
1-NN clean accuracy & 0.84 & 0.0 & 0.108 \\
1-NN relative drop 5\% & 0.39 & 4.0 & 0.000 \\
1-NN relative drop 10\% & 0.56 & 5.0 & 0.000 \\
1-NN relative drop 20\% & 0.71 & 4.0 & 0.000 \\
\bottomrule
\end{tabular}
\end{table}

%% file: supplement_tables/S_raw_scenarios.tex
\begin{table}[!ht]
\centering
\caption{The three scenarios on raw (not normalised) series, $38$ datasets not distributed z-normalised, test split: slope of the single-outlier response, relative inflation at $\varepsilon=10\%$, and preservation AUC (joint filter). Median [IQR] across datasets. Outlier magnitudes are in standard deviations of each raw series.}\label{tab:S-raw-scenarios}
\footnotesize\setlength{\tabcolsep}{3pt}
\begin{tabular}{lrrr}
\toprule
Measure & Slope & Inflation, $\varepsilon=10\%$ & AUC \\
\midrule
\texttt{KAD$_1$} ($L{=}7$) & 0.36 [0.27, 0.47] & 0.50 [0.39, 0.69] & 0.76 [0.65, 0.88] \\
\texttt{KAD$_2$} ($L{=}7$) & 0.15 [0.08, 0.23] & 0.72 [0.49, 1.16] & 0.59 [0.42, 0.77] \\
\texttt{KAD$_1$} (tuned) & 0.44 [0.34, 0.52] & 0.58 [0.41, 0.72] & 0.73 [0.61, 0.83] \\
\texttt{KAD$_2$} (tuned) & 0.15 [0.08, 0.26] & 0.70 [0.54, 1.14] & 0.59 [0.42, 0.75] \\
Manhattan ($L_1$) & 1.00 [1.00, 1.00] & 0.96 [0.61, 1.33] & 0.58 [0.42, 0.78] \\
\texttt{ED} & 0.54 [0.26, 0.70] & 1.23 [0.76, 1.81] & 0.48 [0.20, 0.63] \\
\texttt{DTW} & 0.63 [0.36, 0.80] & 2.10 [1.19, 4.03] & 0.48 [0.18, 0.60] \\
\texttt{cDTW} & 0.61 [0.28, 0.80] & 1.56 [1.08, 3.29] & 0.50 [0.22, 0.63] \\
\texttt{MSM} & 1.00 [1.00, 1.00] & 2.59 [1.23, 6.97] & 0.14 [0.06, 0.43] \\
\texttt{ERP} & 1.00 [1.00, 1.00] & 1.04 [0.66, 1.74] & 0.67 [0.44, 0.83] \\
\texttt{LCSS} & 0.00 [0.00, 0.00] & 0.31 [0.12, 0.58] & 0.93 [0.87, 0.98] \\
\texttt{EDR} & 0.00 [0.00, 0.00] & 0.30 [0.12, 0.64] & 0.91 [0.84, 0.97] \\
\texttt{Straw-med} & 0.00 [0.00, 0.00] & 0.01 [0.00, 0.03] & 1.00 [0.98, 1.00] \\
\texttt{Straw-mean} & 0.04 [0.02, 0.08] & 0.25 [0.10, 0.45] & 0.95 [0.89, 0.98] \\
\bottomrule
\end{tabular}
\end{table}

%% file: supplement_tables/S_raw_1nn.tex
\begin{table}[!ht]
\centering
\caption{1-NN classification on raw (not normalised) series, $38$ datasets not distributed z-normalised, parameters tuned on the raw training split (absolute-scale grids multiplied by the training set's median per-series sd). First line of each measure: mean clean accuracy and mean relative drop (\%); second line: \texttt{KAD$_1$} ($L=7$) against that measure, $a$--$b$--$c$ ($p_{\mathrm{Holm}}$), as in Table~\ref{tab:ucr-kad1-tests}.}\label{tab:S-raw-1nn}
\scriptsize\setlength{\tabcolsep}{3pt}
\begin{tabular}{lrrrr}
\toprule
Measure & Clean acc. & Drop, $5\%$ & Drop, $10\%$ & Drop, $20\%$ \\
\midrule
\texttt{KAD$_1$} (tuned) & 0.701 & $-$0.1 & 0.2 & 0.5 \\
 & 10--17--11 (1.00) & 11--11--16 (1.00) & 13--12--13 (1.00) & 12--13--13 (0.89) \\
\texttt{KAD$_1$} ($L{=}7$) & 0.697 & 0.0 & 0.3 & 0.6 \\
 & -- & -- & -- & -- \\
Manhattan ($L_1$) & 0.699 & 0.1 & 0.6 & 1.8 \\
 & 12--10--16 (1.00) & 18--5--15 (1.00) & 22--5--11 (0.59) & 21--4--13 (0.12) \\
\texttt{KAD$_2$} ($L{=}7$) & 0.692 & 0.7 & 0.8 & 2.5 \\
 & 18--5--15 (1.00) & 21--4--13 (1.00) & 18--3--17 (1.00) & 22--3--13 (0.19) \\
\texttt{EDR} & 0.739 & 1.2 & 2.1 & 3.4 \\
 & 15--5--18 (0.61) & 20--4--14 (0.90) & 19--3--16 (1.00) & 22--4--12 (0.19) \\
\texttt{KAD$_2$} (tuned) & 0.695 & 1.4 & 2.3 & 4.2 \\
 & 16--7--15 (1.00) & 20--5--13 (1.00) & 19--4--15 (1.00) & 23--3--12 (0.12) \\
\texttt{LCSS} & 0.752 & 0.5 & 2.0 & 4.6 \\
 & 11--4--23 (0.043) & 18--3--17 (1.00) & 21--3--14 (0.69) & 24--3--11 (0.052) \\
\texttt{Straw-med} & 0.706 & 1.8 & 2.9 & 4.8 \\
 & 14--4--20 (1.00) & 17--4--17 (1.00) & 19--5--14 (1.00) & 24--3--11 (0.12) \\
\texttt{ERP} & 0.766 & $-$0.2 & 1.6 & 6.7 \\
 & 5--5--28 ($<0.001$) & 18--3--17 (1.00) & 21--3--14 (0.63) & 26--3--9 ($<0.001$) \\
\texttt{MSM} & 0.783 & 1.2 & 3.0 & 8.2 \\
 & 8--5--25 (0.002) & 20--3--15 (0.87) & 26--3--9 (0.008) & 25--2--11 (0.001) \\
\texttt{ED} & 0.687 & 5.6 & 8.3 & 13.0 \\
 & 16--6--16 (1.00) & 27--3--8 (0.001) & 32--2--4 ($<0.001$) & 33--2--3 ($<0.001$) \\
\texttt{Straw-mean} & 0.715 & 5.5 & 8.8 & 14.1 \\
 & 13--5--20 (1.00) & 28--3--7 ($<0.001$) & 31--2--5 ($<0.001$) & 34--2--2 ($<0.001$) \\
\texttt{cDTW} & 0.756 & 8.9 & 15.6 & 24.9 \\
 & 9--3--26 (0.003) & 31--3--4 ($<0.001$) & 31--3--4 ($<0.001$) & 32--3--3 ($<0.001$) \\
\texttt{DTW} & 0.771 & 10.4 & 19.7 & 31.7 \\
 & 7--5--26 ($<0.001$) & 32--3--3 ($<0.001$) & 34--2--2 ($<0.001$) & 35--2--1 ($<0.001$) \\
\bottomrule
\end{tabular}
\end{table}

%% file: supplement_tables/S_B_ranks.tex
\begin{table}[!ht]
\centering
\caption{Mean rank of the relative accuracy drop at $\varepsilon=10\%$ (lower is better) in the main benchmark (A) and under each contamination variant (tier B: both splits contaminated; bursts; spikes of magnitude $3$), and Spearman's correlation of each variant's ordering of the measures with A's.}\label{tab:S-B-ranks}
\footnotesize\setlength{\tabcolsep}{4pt}
\begin{tabular}{lrrrr}
\toprule
Measure & A & both & burst & mag. 3 \\
\midrule
\texttt{KAD$_1$} ($L{=}7$) & 4.8 & 3.7 & 3.6 & 5.2 \\
\texttt{EDR} & 4.9 & 3.0 & 3.7 & 5.3 \\
\texttt{KAD$_1$} (tuned) & 5.0 & 4.3 & 3.8 & 5.5 \\
Manhattan ($L_1$) & 5.3 & 6.1 & 4.6 & 6.0 \\
\texttt{MSM} & 5.8 & 9.8 & 4.7 & 6.0 \\
\texttt{LCSS} & 6.0 & 3.2 & 4.9 & 6.8 \\
\texttt{KAD$_2$} ($L{=}7$) & 6.3 & 7.9 & 8.6 & 5.9 \\
\texttt{ERP} & 6.3 & 8.2 & 6.1 & 6.6 \\
\texttt{KAD$_2$} (tuned) & 6.6 & 8.1 & 8.5 & 6.5 \\
\texttt{Straw-med} & 7.3 & 5.1 & 9.0 & 7.6 \\
\texttt{ED} & 10.8 & 11.4 & 10.8 & 10.0 \\
\texttt{Straw-mean} & 11.1 & 9.9 & 11.5 & 10.5 \\
\texttt{cDTW} & 12.2 & 12.2 & 12.5 & 11.5 \\
\texttt{DTW} & 12.5 & 12.3 & 12.7 & 11.7 \\
\midrule
Spearman $\rho$ with A & -- & 0.82 & 0.99 & 0.94 \\
\bottomrule
\end{tabular}
\end{table}

%% file: supplement_tables/S_B_both_spike_mag6.tex
\begin{table}[!ht]
\centering
\caption{1-NN classification under a contamination variant (tier B): training and test splits contaminated, isolated spikes of magnitude $6$; $128$ datasets, z-normalised, parameters from the main benchmark, $3$ contamination seeds averaged within a dataset. First line of each measure: mean clean accuracy and mean relative drop (\%); second line: \texttt{KAD$_1$} ($L=7$) against that measure, $a$--$b$--$c$ ($p_{\mathrm{Holm}}$), as in Table~\ref{tab:ucr-kad1-tests}.}\label{tab:S-B-both-spike-mag6}
\scriptsize\setlength{\tabcolsep}{3pt}
\begin{tabular}{lrrrr}
\toprule
Measure & Clean acc. & Drop, $5\%$ & Drop, $10\%$ & Drop, $20\%$ \\
\midrule
\texttt{EDR} & 0.741 & 0.2 & 1.3 & 3.6 \\
 & 39--4--85 ($<0.001$) & 55--0--73 (0.083) & 46--0--82 ($<0.001$) & 31--0--97 ($<0.001$) \\
\texttt{LCSS} & 0.739 & 0.4 & 1.8 & 3.9 \\
 & 38--3--87 ($<0.001$) & 54--2--72 (0.083) & 43--0--85 ($<0.001$) & 28--0--100 ($<0.001$) \\
\texttt{KAD$_1$} ($L{=}7$) & 0.700 & 2.6 & 4.9 & 10.7 \\
 & -- & -- & -- & -- \\
\texttt{KAD$_1$} (tuned) & 0.704 & 4.1 & 7.0 & 13.2 \\
 & 26--43--59 (0.002) & 57--27--44 (0.023) & 65--24--39 (0.002) & 61--20--47 (0.001) \\
\texttt{Straw-med} & 0.704 & 7.5 & 10.6 & 16.2 \\
 & 69--3--56 (0.83) & 77--2--49 (0.001) & 71--1--56 (0.003) & 68--0--60 (0.009) \\
Manhattan ($L_1$) & 0.702 & 8.3 & 13.4 & 23.0 \\
 & 38--30--60 (0.12) & 108--2--18 ($<0.001$) & 118--1--9 ($<0.001$) & 120--0--8 ($<0.001$) \\
\texttt{ERP} & 0.752 & 14.8 & 21.3 & 28.1 \\
 & 24--6--98 ($<0.001$) & 120--0--8 ($<0.001$) & 121--0--7 ($<0.001$) & 122--0--6 ($<0.001$) \\
\texttt{KAD$_2$} ($L{=}7$) & 0.689 & 14.3 & 20.5 & 30.6 \\
 & 72--8--48 (0.047) & 111--0--17 ($<0.001$) & 117--0--11 ($<0.001$) & 123--0--5 ($<0.001$) \\
\texttt{KAD$_2$} (tuned) & 0.694 & 16.7 & 22.6 & 31.8 \\
 & 72--6--50 (0.10) & 110--1--17 ($<0.001$) & 117--0--11 ($<0.001$) & 121--0--7 ($<0.001$) \\
\texttt{MSM} & 0.757 & 23.9 & 29.4 & 33.2 \\
 & 20--12--96 ($<0.001$) & 118--0--10 ($<0.001$) & 123--1--4 ($<0.001$) & 124--0--4 ($<0.001$) \\
\texttt{Straw-mean} & 0.708 & 22.3 & 28.5 & 35.3 \\
 & 60--14--54 (0.83) & 122--0--6 ($<0.001$) & 118--0--10 ($<0.001$) & 124--0--4 ($<0.001$) \\
\texttt{ED} & 0.686 & 28.0 & 34.9 & 42.9 \\
 & 72--6--50 (0.038) & 123--0--5 ($<0.001$) & 122--0--6 ($<0.001$) & 125--0--3 ($<0.001$) \\
\texttt{cDTW} & 0.744 & 35.4 & 39.7 & 43.0 \\
 & 25--6--97 ($<0.001$) & 124--0--4 ($<0.001$) & 123--0--5 ($<0.001$) & 125--0--3 ($<0.001$) \\
\texttt{DTW} & 0.748 & 35.6 & 39.7 & 43.1 \\
 & 24--3--101 ($<0.001$) & 124--0--4 ($<0.001$) & 124--1--3 ($<0.001$) & 123--0--5 ($<0.001$) \\
\bottomrule
\end{tabular}
\end{table}

%% file: supplement_tables/S_B_test_burst_mag6.tex
\begin{table}[!ht]
\centering
\caption{1-NN classification under a contamination variant (tier B): test split contaminated, bursts of $5$ consecutive points of magnitude $6$; $128$ datasets, z-normalised, parameters from the main benchmark, $3$ contamination seeds averaged within a dataset. First line of each measure: mean clean accuracy and mean relative drop (\%); second line: \texttt{KAD$_1$} ($L=7$) against that measure, $a$--$b$--$c$ ($p_{\mathrm{Holm}}$), as in Table~\ref{tab:ucr-kad1-tests}.}\label{tab:S-B-test-burst-mag6}
\scriptsize\setlength{\tabcolsep}{3pt}
\begin{tabular}{lrrrr}
\toprule
Measure & Clean acc. & Drop, $5\%$ & Drop, $10\%$ & Drop, $20\%$ \\
\midrule
\texttt{EDR} & 0.741 & 0.0 & 0.2 & 1.1 \\
 & 39--4--85 ($<0.001$) & 65--2--61 (1.00) & 65--2--61 (0.84) & 67--0--61 (0.80) \\
\texttt{KAD$_1$} ($L{=}7$) & 0.700 & 0.1 & 0.5 & 1.4 \\
 & -- & -- & -- & -- \\
\texttt{KAD$_1$} (tuned) & 0.704 & 0.4 & 0.9 & 2.6 \\
 & 26--43--59 (0.002) & 60--27--41 (0.13) & 54--25--49 (0.23) & 68--21--39 ($<0.001$) \\
Manhattan ($L_1$) & 0.702 & 0.7 & 1.2 & 3.3 \\
 & 38--30--60 (0.12) & 90--6--32 ($<0.001$) & 83--7--38 ($<0.001$) & 95--3--30 ($<0.001$) \\
\texttt{MSM} & 0.757 & 0.7 & 1.8 & 4.1 \\
 & 20--12--96 ($<0.001$) & 75--4--49 (0.056) & 81--0--47 (0.010) & 91--1--36 ($<0.001$) \\
\texttt{LCSS} & 0.739 & 0.8 & 2.3 & 4.2 \\
 & 38--3--87 ($<0.001$) & 75--2--51 (0.056) & 76--2--50 (0.016) & 85--0--43 (0.002) \\
\texttt{ERP} & 0.752 & 1.3 & 3.6 & 10.0 \\
 & 24--6--98 ($<0.001$) & 86--1--41 ($<0.001$) & 101--1--26 ($<0.001$) & 117--0--11 ($<0.001$) \\
\texttt{KAD$_2$} (tuned) & 0.694 & 11.3 & 18.6 & 25.2 \\
 & 72--6--50 (0.10) & 110--2--16 ($<0.001$) & 117--0--11 ($<0.001$) & 120--0--8 ($<0.001$) \\
\texttt{KAD$_2$} ($L{=}7$) & 0.689 & 10.2 & 17.4 & 25.5 \\
 & 72--8--48 (0.047) & 113--1--14 ($<0.001$) & 120--0--8 ($<0.001$) & 122--0--6 ($<0.001$) \\
\texttt{Straw-med} & 0.704 & 11.4 & 18.6 & 27.3 \\
 & 69--3--56 (0.83) & 105--0--23 ($<0.001$) & 117--1--10 ($<0.001$) & 121--0--7 ($<0.001$) \\
\texttt{ED} & 0.686 & 19.7 & 28.1 & 35.1 \\
 & 72--6--50 (0.038) & 123--0--5 ($<0.001$) & 122--0--6 ($<0.001$) & 126--0--2 ($<0.001$) \\
\texttt{Straw-mean} & 0.708 & 24.1 & 32.2 & 38.5 \\
 & 60--14--54 (0.83) & 122--1--5 ($<0.001$) & 122--0--6 ($<0.001$) & 125--0--3 ($<0.001$) \\
\texttt{cDTW} & 0.744 & 29.3 & 39.4 & 46.5 \\
 & 25--6--97 ($<0.001$) & 121--0--7 ($<0.001$) & 126--0--2 ($<0.001$) & 127--0--1 ($<0.001$) \\
\texttt{DTW} & 0.748 & 32.3 & 42.3 & 48.9 \\
 & 24--3--101 ($<0.001$) & 126--0--2 ($<0.001$) & 126--1--1 ($<0.001$) & 126--0--2 ($<0.001$) \\
\bottomrule
\end{tabular}
\end{table}

%% file: supplement_tables/S_B_test_spike_mag3.tex
\begin{table}[!ht]
\centering
\caption{1-NN classification under a contamination variant (tier B): test split contaminated, isolated spikes of magnitude $3$; $128$ datasets, z-normalised, parameters from the main benchmark, $3$ contamination seeds averaged within a dataset. First line of each measure: mean clean accuracy and mean relative drop (\%); second line: \texttt{KAD$_1$} ($L=7$) against that measure, $a$--$b$--$c$ ($p_{\mathrm{Holm}}$), as in Table~\ref{tab:ucr-kad1-tests}.}\label{tab:S-B-test-spike-mag3}
\scriptsize\setlength{\tabcolsep}{3pt}
\begin{tabular}{lrrrr}
\toprule
Measure & Clean acc. & Drop, $5\%$ & Drop, $10\%$ & Drop, $20\%$ \\
\midrule
\texttt{KAD$_1$} ($L{=}7$) & 0.700 & $-$0.1 & 0.0 & 0.0 \\
 & -- & -- & -- & -- \\
\texttt{EDR} & 0.741 & 0.0 & 0.0 & 0.5 \\
 & 39--4--85 ($<0.001$) & 69--2--57 (0.61) & 65--2--61 (0.86) & 78--1--49 (0.041) \\
\texttt{KAD$_1$} (tuned) & 0.704 & 0.1 & 0.2 & 0.5 \\
 & 26--43--59 (0.002) & 63--26--39 (0.068) & 60--26--42 (0.15) & 64--26--38 (0.025) \\
Manhattan ($L_1$) & 0.702 & 0.1 & 0.3 & 0.9 \\
 & 38--30--60 (0.12) & 73--9--46 (0.17) & 77--7--44 (0.046) & 78--4--46 (0.013) \\
\texttt{KAD$_2$} ($L{=}7$) & 0.689 & 0.6 & 1.3 & 3.2 \\
 & 72--8--48 (0.047) & 70--6--52 (0.056) & 71--3--54 (0.054) & 88--1--39 ($<0.001$) \\
\texttt{MSM} & 0.757 & 0.1 & 1.2 & 4.1 \\
 & 20--12--96 ($<0.001$) & 68--3--57 (0.61) & 69--3--56 (0.15) & 82--0--46 (0.002) \\
\texttt{KAD$_2$} (tuned) & 0.694 & 1.4 & 2.7 & 5.3 \\
 & 72--6--50 (0.10) & 74--3--51 (0.055) & 78--2--48 (0.002) & 88--1--39 ($<0.001$) \\
\texttt{LCSS} & 0.739 & 1.0 & 2.9 & 5.4 \\
 & 38--3--87 ($<0.001$) & 74--2--52 (0.056) & 77--4--47 (0.006) & 93--1--34 ($<0.001$) \\
\texttt{ERP} & 0.752 & 0.2 & 1.4 & 5.5 \\
 & 24--6--98 ($<0.001$) & 71--3--54 (0.61) & 75--2--51 (0.009) & 96--1--31 ($<0.001$) \\
\texttt{Straw-med} & 0.704 & 3.5 & 5.2 & 8.1 \\
 & 69--3--56 (0.83) & 81--1--46 ($<0.001$) & 85--2--41 ($<0.001$) & 98--1--29 ($<0.001$) \\
\texttt{ED} & 0.686 & 5.9 & 8.5 & 12.0 \\
 & 72--6--50 (0.038) & 95--2--31 ($<0.001$) & 110--0--18 ($<0.001$) & 115--0--13 ($<0.001$) \\
\texttt{Straw-mean} & 0.708 & 6.6 & 9.9 & 13.8 \\
 & 60--14--54 (0.83) & 102--0--26 ($<0.001$) & 109--0--19 ($<0.001$) & 113--0--15 ($<0.001$) \\
\texttt{cDTW} & 0.744 & 9.8 & 15.4 & 23.5 \\
 & 25--6--97 ($<0.001$) & 106--0--22 ($<0.001$) & 114--0--14 ($<0.001$) & 115--0--13 ($<0.001$) \\
\texttt{DTW} & 0.748 & 9.2 & 16.0 & 25.2 \\
 & 24--3--101 ($<0.001$) & 107--0--21 ($<0.001$) & 117--0--11 ($<0.001$) & 121--0--7 ($<0.001$) \\
\bottomrule
\end{tabular}
\end{table}